\documentclass[times]{zHenriquesLab-StyleBioRxiv}
\usepackage{newunicodechar}
\newunicodechar{₀}{$_0$}

\usepackage{booktabs}
\usepackage{graphicx}
\usepackage{listings}
\usepackage{hyperref}
\usepackage{lineno}
\usepackage{color}
\usepackage{soul}
\usepackage{float}
\floatstyle{plain}\restylefloat{table} 
\usepackage{pdflscape} 
\usepackage{adjustbox}
\usepackage{bm}
\setul{0.5ex}{0.3ex}
\usepackage{booktabs}
\usepackage{array, makecell}
\usepackage{arydshln}
\usepackage{titletoc}
\usepackage{tocloft}
\usepackage{fancyhdr}
\usepackage{ulem}
\usepackage{multirow}
\usepackage{amsmath}
\usepackage{graphicx}
\usepackage[percent]{overpic}

\definecolor{gray}{rgb}{0.4,0.4,0.4}
\definecolor{cyan}{rgb}{0.0,0.6,0.6}
\definecolor{rosa2}{rgb}{0.7,0.5,0.8}
\definecolor{berry}{rgb}{0.77,0.1,0.46}
\definecolor{paleviolet}{rgb}{0.25,0.25,0.5}
\definecolor{navyblue}{rgb}{0.0,0.0,0.5}

\usepackage{pifont}

\let\oldhref\href
\renewcommand{\href}[2]{\oldhref{#1}{\hbox{#2}}}

\definecolor{DarkGreen}{RGB}{1,50,32}

\usepackage{etoolbox}
\makeatletter
\patchcmd{\@footnotetext}{\footnotesize}{\small\sffamily}{}{}
\makeatother

\newcommand\blfootnote[1]{%
  \begingroup
  \renewcommand\thefootnote{}\footnote{#1}%
  \addtocounter{footnote}{-1}%
  \endgroup
}

\makeatletter
\patchcmd{\@footnotetext}{\footnotesize}{\footnotesize\sffamily}{}{}
\makeatother

\newcommand{\beginmethods}{%
        \setcounter{table}{0}
        \setcounter{figure}{0}
        \renewcommand{\figurename}{Extended Data Fig.}%
        \renewcommand{\tablename}{Supplementary Table}%
        \renewcommand{\lstlistingname}{Extended Data Listing}%
}

\newcommand{\beginsupplement}{%
        \setcounter{table}{0}
        \setcounter{figure}{0}
        \renewcommand{\figurename}{Supplementary Fig.}%
        \renewcommand{\tablename}{Supplementary Table}%
        \renewcommand{\lstlistingname}{Supplementary Listing}%
}

\begin{document}
\onecolumn
\shorttitle{RhoVER}

\leadauthor{Garza}
\begin{center}

\huge Learning Electron Densities for Quantum-Informed Modeling of Biological Systems
\vspace{0.32cm}

\normalsize
Alejandro J. Garza\textsuperscript{1,+}
Duccio Malinverni\textsuperscript{1,+},
Nidhin Thomas\textsuperscript{1,+},
Franco Pellegrini\textsuperscript{2,+},
Debojyoti Das\textsuperscript{1},
Ishan Nadkarni\textsuperscript{4},
Mario Geiger\textsuperscript{2},
Mohammad Ghazi-Vakili\textsuperscript{3},
Roman Zubatyuk\textsuperscript{2},
Darcie Miller\textsuperscript{1},
M. Madan Babu\textsuperscript{1},
Emine Kucukbenli\textsuperscript{2,*},
Christoph Gorgulla\textsuperscript{1,*}
\\[0.3cm]
\end{center}

\blfootnote{\sffamily\scriptsize
\textsuperscript{1}Department of Structural Biology, St. Jude Children's Research Hospital, Memphis, Tennessee, USA.
\textsuperscript{2}NVIDIA, Santa Clara, USA.
\textsuperscript{3}QC Ware, Palo Alto, USA.
\textsuperscript{4}University of Texas, Austin, USA.

\scalebox{1}{+}These authors contributed equally.

\scalebox{1.3}{*}email: ekucukbenli@nvidia.com, christoph.gorgulla@stjude.org}

\begin{abstract}
All ground-state properties of a molecular system are encoded in its electron density. 
However, accurately predicting these properties requires the precision of computationally expensive \textit{ab initio} methods to calculate the density, restricting simulations to small systems and short timescales.
Machine learning offers a faster route to electron densities, but its ability to reproduce experimental observables and generalize to large systems remains largely unexplored.
Here we introduce RhoVER (Rho Via Equivariant Representations), a machine-learning framework for accurate and efficient prediction of electron densities of small molecules and proteins directly from atomic coordinates.
RhoVER enables rapid prediction of molecular properties with \textit{ab initio}-level accuracy, quantum-informed experimental structure refinement, and electron-density calculations for systems containing billions of atoms.
Predicted observables match reference \textit{ab initio} calculations:
single-step electronic-structure energies achieve chemical accuracy for over 99\% of equilibrium structures, while an orbital-free approach based on the virial theorem enables 
linear-scaling, millisecond-scale energy evaluations with approximate pseudopotentials.
RhoVER also reproduces the noncovalent interactions that \textit{ab initio} methods find where the antiviral drug lenacapavir binds the capsid of human immunodeficiency virus, which superposed atomic densities do not.
In X-ray crystallography, RhoVER densities reproduce the improvements of explicit quantum calculations over conventional spherical-atom models, while in electron diffraction they reveal a hydrogen bond absent from a previously deposited structure.
These results establish electron-density learning as a physics-based framework for efficiently predicting observables relevant to diverse applications without property-specific training.
 By making electronic structure information accessible at biological scales, this approach offers new opportunities to study biomolecular systems at the quantum level.
\end{abstract}


\section{Introduction}

Molecular function is ultimately determined by the distribution and interactions of electrons. Chemical bonds, molecular recognition, enzymatic catalysis, charge transfer, and intermolecular interactions are all  governed by the underlying electronic structure. Despite important advances in structural biology and molecular simulation, accurate quantum-mechanical descriptions of biological processes remain limited to small systems and short timescales.
Approximate electronic structure methods scale poorly with system size ($\approx \mathcal{O}(N^3)$ to $\mathcal{O}(N^7)$ or higher depending on the level of theory), making quantum simulation 
of large molecular assemblies prohibitive. 
Experimental methods such as diffraction and microscopy provide essential structural information, but do not yield sufficient information about the quantum state to evaluate electronic properties for arbitrary molecular configurations.
As a result, many of the systems most relevant to biology and medicine remain beyond the practical reach of electronic structure theory~\cite{cole2016applications}. 

The electron density offers a particularly attractive description of electronic structure.
In contrast with the quantum-mechanical wavefunction which is a 3$N$-dimensional object
in an abstract Hilbert space and whose interpretation is still a matter of philosophical debate~\cite{freire2022oxford}, the electron density is a 3-dimensional function in real space 
corresponding to an observable with an unambiguous interpretation as the probability distribution of electrons in space~\cite{kohn1999nobel}. 
Unlike scalar observables such as energies, the electron density is a representation of the quantum state from which additional physical properties can be calculated \textit{ab initio}:  electrostatic potentials, charge distributions, diffraction observables, as well as the energy and (in principle) all of the ground-state properties of a molecular system~\cite{koch2024analysis}. This is a consequence of the celebrated Hohenberg--Kohn theorems~\cite{hohenberg1964inhomogeneous}, which lie at the 
heart of density functional theory (DFT) and that have transformed computational science by providing an efficient framework for predicting the electronic structure of matter~\cite{van2014top,van2025top,burke2012perspective}.
Access to accurate electron densities therefore provides a general route to quantum-mechanical modeling across a broad range of scientific problems, allowing for the determination of multiple observables from a single, compact electronic state representation.

Kohn--Sham density functional theory (KS-DFT) is the \textit{de facto} framework 
for electronic structure calculations~\cite{burke2012perspective}. Over 30\% of the compute 
at the US National Energy Research Scientific Computing Center~\cite{camps2025quantum} and more than 40\% of the software usage at the UK National Supercomputing  Service~\cite{turner2022archer2} are dedicated to KS-DFT calculations. 
The success of KS-DFT is attributed to its balance between efficiency and accuracy; 
by introducing an effective potential mimicking
all interelectronic interactions, a simplified (noninteracting) wavefunction can be used 
to compute the density and the electronic kinetic energy (whose computation from purely local functions like the density remains an open problem in the field). 
Although KS-DFT has become the workhorse of modern electronic structure modeling (and despite its relative efficiency compared to other alternatives), its computational cost and formal $\mathcal{O}(N^3)$ scaling restrict routine applications to systems that are substantially smaller than the biomolecular assemblies routinely studied in modern structural biology~\cite{cole2016applications}. Bridging this gap requires fundamentally new approaches capable of delivering quantum-quality electron densities without performing expensive self-consistent electronic structure calculations.

Recent advances in machine learning (ML) have emerged as a promising route to overcome the limitations of traditional quantum chemistry simulations. While most atomistic ML models target specific observables such as energies or forces, recent approaches have sought to learn quantum state representations~\cite{schutt2019unifying,barrett2022autoregressive,schatzle2023deepqmc,hermann2023ab}, including the electron density~\cite{brockherde2017bypassing,GPWNO2024, deephartree2026, ideepdft, charge3net2024, escn2024,electra2024,cheng2025highly,klockow2026function}. Here, we introduce \textbf{RhoVER} (Rho Via Equivariant Representations), which provides a machine-learned approximation to the Hohenberg--Kohn map~\cite{brockherde2017bypassing,moreno2020deep}, directly mapping molecular structure to the real-space electron density. 
This bypasses the self-consistent electronic-structure calculation while retaining a  three-dimensional representation of electronic structure.
RhoVER achieves density errors that are 2-15 times lower than previous ML architectures
while maintaining chemical transferability, generalizability to larger systems, and favorable scaling, enabling electronic-structure modeling from small molecules to systems containing hundreds of millions of atoms. We show that the predicted densities accurately reproduce density-derived observables and can be used for orbital-free energy evaluation (via the virial theorem), quantum structure refinement, and DFT-level analysis of non-covalent interactions. Finally, we demonstrate the scalability of RhoVER with calculations on viral complexes comprised of up to one billion atoms using modest computational resources.

\section{RhoVER: Direct Prediction of Continuous Electron Density}

Three main challenges arise when adapting neural-network architectures for the prediction of electron densities. First, atom-centered chemical environments must be mapped onto a continuous spatial field while preserving rotational and translational symmetry. Second, electronic densities span a wide range of magnitudes, from extremely large values near atomic cores to extremely small values in the density tails, hindering efficient representation by neural networks. Finally, the volume of data that must be processed is substantially larger than in other atomistic learning (e.g., energy, forces) tasks; a three-dimensional density for a single molecule on a standard grid can contain tens to hundreds of thousands, or more, spatial points~\cite{manzhos2023machine}. In this section, we discuss these challenges and describe how RhoVER addresses each of them.

\begin{figure*}[t]
\centering
\includegraphics[width=\textwidth]{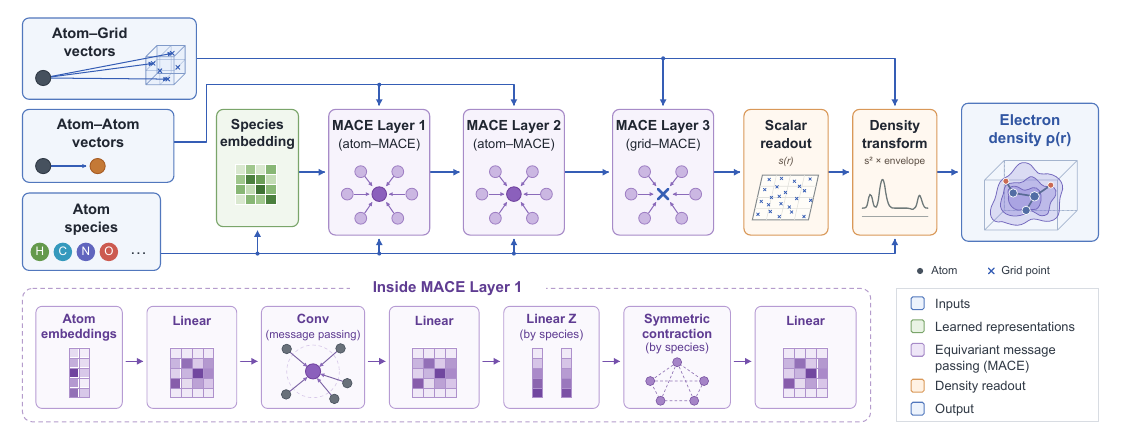}
\caption{\textbf{Overview of the RhoVER architecture}. Molecular structure is represented through atomic species and coordinates (encoded as atom-atom vectors), which are processed by an SE(3)-equivariant graph neural network. Local chemical environments are encoded by two-layer neural-network built upon atom–atom interactions and subsequently transferred to spatial probe coordinates through a single-layer neural-network incorporating atom–probe vectors, enabling evaluation of the electron density at arbitrary locations in space. The resulting probe representations are projected onto a continuous density field and transformed through a physically motivated density envelope to produce the final electron density.}
\label{fig:rhover_overview}
\end{figure*}

To connect atom-centered chemical environments with a continuous spatial field, RhoVER employs 
a two-stage representation: local atomic environments are encoded into equivariant atomic representations, which are then transferred to arbitrary spatial coordinates to evaluate the density throughout the molecular volume (Fig.~\ref{fig:rhover_overview}).
To enforce rotational and translational symmetry, RhoVER is built on the MACE architecture \cite{batiata22}, an SE(3)-equivariant graph neural network that has demonstrated strong performance across a range of atomistic learning tasks \cite{2508.19118,2603.14700,Zhang2026,2312.15211}. Molecular information is processed using two coupled graphs: an atom–atom graph that captures local chemical environments through message passing, and an atom–probe graph that transfers these learned representations to the spatial coordinates at which the density is evaluated. Probe coordinates act as query points where the electron density is evaluated, enabling information learned from discrete atomic environments to be transferred to arbitrary locations in space.
By representing the target as a spatially resolved field rather than as a set of atom-centered quantities, the model can distinguish electronic structures that may be indistinguishable under incomplete atom-centered representations~\cite{pozdnyakov2020incompleteness}. Furthermore, this continuous field formulation allows for precise training of the density gradients $\nabla \rho(\mathbf{r})$, which are a key ingredient in modern density functionals~\cite{perdew1996generalized}.

To address the large dynamic range of electron densities, RhoVER avoids predicting the density directly from the neural network. Instead, the neural network provides a modulation of a physically motivated atomic-density envelope (transform step in Fig.~\ref{fig:rhover_overview}), from which the electron density is reconstructed. Specifically, RhoVER generalizes the envelope approach of
Cheng et al.~\cite{cheng2025highly} so that the network outputs spatial scaling coefficients that modulate a sum of Slater-type atomic functions as 
\begin{equation}
\rho^\text{VER}(\mathbf{r}) = \tilde{\rho}^2(\mathbf{r}) 
\sum_{a}^{\text{atoms}} \sum_s^{\text{shells}} n_{as}^{\text{occ}} \frac{\zeta_{as}^{3}}{\pi}
\exp\!\left(-2\,\zeta_{as}\,\|\mathbf{r} - \mathbf{R}_{a}\|\right)
\label{eq:slater}
\end{equation}
where $\tilde{\rho}(\mathbf r)$ is the scalar network output, $n_{as}^{occ}$ denotes shell occupations, and $\zeta_{as}$ are learnable effective Slater exponents (see Methods for details).
This construction analytically incorporates known properties of electron densities, including non-negativity and exponential asymptotic decay, without restricting the representation to a finite basis-set expansion which may limit accuracy. It also allows the neural network to focus on learning environment-dependent deviations from the atomic reference densities, while reducing the dynamic range that must be represented by the model and thereby improving training and numerical conditioning.
Although we do not explicitly enforce the electron-number constraint on the predicted densities (i.e., that the density integrates to the desired number of electrons), we found such enforcement to be unnecessary in most applications.
The integrated electron-number error of RhoVER densities was typically at the level of numerical grid noise. An explicit constraint (enforced through renormalization) was found to be necessary only in specific applications related to quantum X-ray structure refinement.

During training, RhoVER is optimized to reproduce the electron density as well as its spatial gradients. Specifically, we build a loss function that incorporates both errors terms on $\rho(\mathbf r)$ and $\nabla \rho(\mathbf r)$, encouraging smooth and physically consistent density fields (see Methods). Incorporating gradient information substantially improves the representation of local density variations and leads to improved accuracy for downstream quantities that depend explicitly on density derivatives, such as energies calculated with gradient-dependent exchange-correlation energy functionals (see below).
However, including density gradients further increases the volume of spatial data that must be processed for each molecule, which is already a problem for training density (or any continuous field) models on large datasets~\cite{manzhos2023machine}.
We tackle this issue by training on coarse atom-centered, Becke-type grids informed by molecular structure~\cite{becke1988multicenter,stratmann1996achieving}. Compared with the regular grids commonly used in previous density-learning approaches, this reduces the number of spatial points by over a tenfold factor, making it practical to train the density and its gradients on chemically diverse, aggregated datasets.

We trained two separate models representing distinct levels of theory and application domains. The first model, RhoVER-VE, was trained on valence-electron\footnote{We use the term ``valence electron density'' for convenience. Strictly, these are pseudo-valence densities that reproduce the all-electron wavefunctions outside the pseudopotential core regions. }densities computed using the Perdew--Burke--Ernzerhof~\cite{perdew1996generalized} (PBE) level and norm-conserving pseudopotentials~\cite{goedecker1996separable},
as commonly employed in large-scale and \textit{ab initio} molecular dynamics simulations~\cite{kuhne2020cp2k}. Training was performed in two stages. A base model was first trained on approximately 450,000 structures derived from the QM9~\cite{Ramakrishnan2014-ro}, SPICE~\cite{Eastman2023-qg}, and AI2BMD~\cite{Wang2024-cl} molecular datasets, spanning a diverse range of organic molecules, conformations, and non-equilibrium geometries. The model was subsequently fine-tuned using a dataset containing approximately 51,000 protein-derived fragments (including charged residues) together with a similarly sized random sample from the pretraining datasets (see Methods). This combination of datasets spans a wide variety of chemical structures and length scales: QM9 represents small molecules at equilibrium, AI2BMD protein subunits from molecular dynamics simulations, SPICE small to medium systems with non-equilibrium geometries, and the fine-tuning dataset extends coverage to substantially larger biomolecular environments.
The smooth, pseudopotential-based, electron densities predicted by RhoVER-VE are particularly well suited to applications prioritizing computational efficiency and scalability, as they can be accurately represented on much coarser grids as compared to all-electron densities which contain sharp nuclear features.
This property also makes them attractive for density-based electrostatics, molecular interactions, and energy calculations (e.g., methods that employ FFT-based Poisson solvers). 

The second model, RhoVER-AE, was trained on all-electron densities computed using the $\omega$B97M-V~\cite{mardirossian2016omegab97m} hybrid density functional. Its training dataset was derived from the biomolecules and community subsets of the OMol25~\cite{openmol25} electronic-density database and contains  $\sim$890'000 molecular structures. Because it explicitly resolves near-nuclear charge distributions, RhoVER-AE is intended for applications that demand all-electron densities, such as cryo-EM and X-ray crystallographic refinement. Unless otherwise stated, the results presented in the main text correspond to RhoVER-VE; all-electron benchmarks for RhoVER-AE are reported in the Extended Data and Supplementary Information.

\section{Molecular Properties and Accuracy of Predicted Electron Densities}
\label{sec:density-accuracy}

\begin{figure}
\centering
\includegraphics[width=\textwidth]{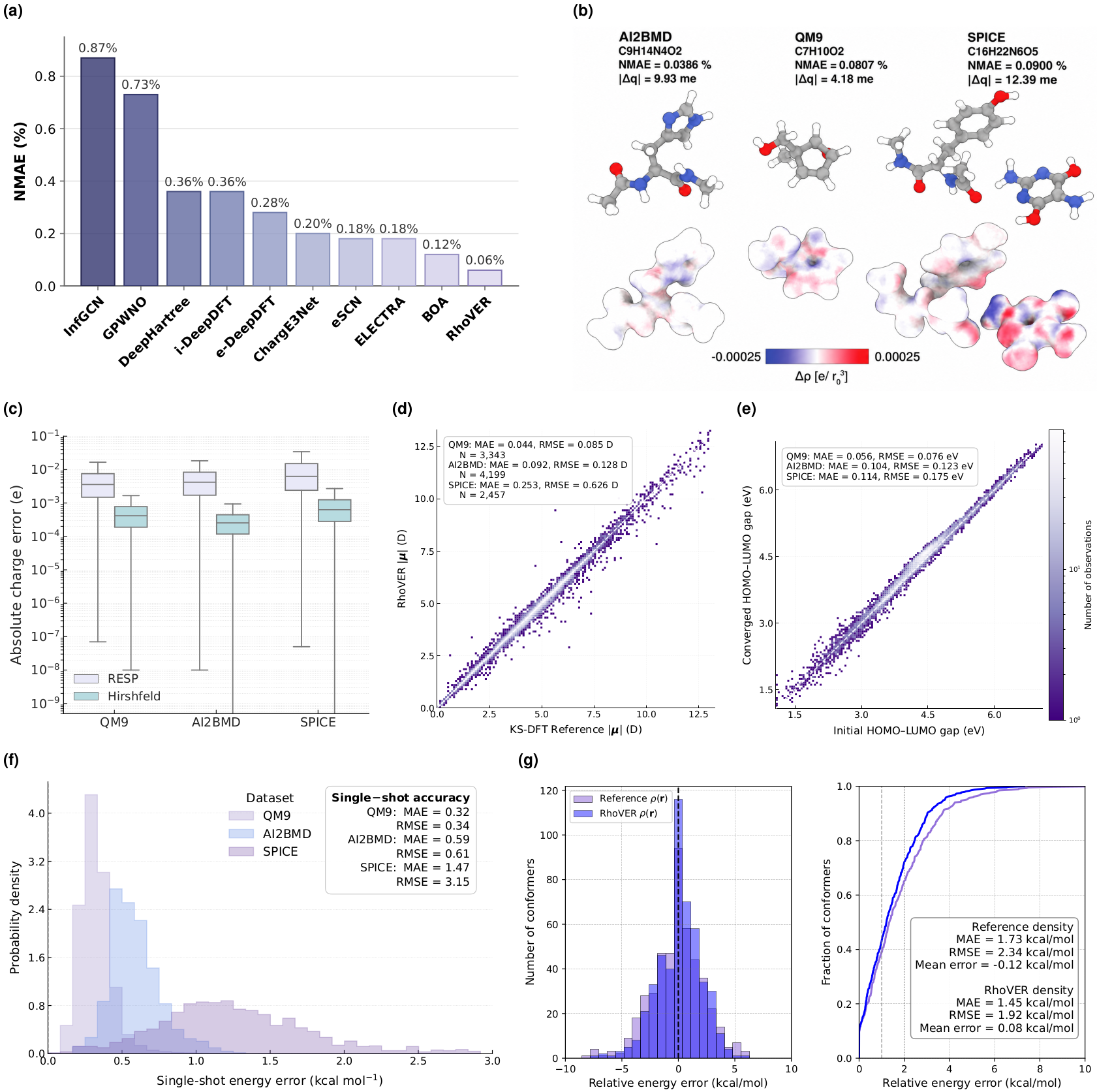}
\caption{{\bf Accurate electron densities and molecular properties.} {
\textbf{(a)} Density prediction accuracy measured by normalized mean absolute error (NMAE) on the QM9 benchmark dataset. Because previous machine-learning density models were developed for valence-electron densities, RhoVER-VE is compared against existing methods. \textbf{(b)} 
Representative examples (median NMAE of each individual dataset) of density errors for molecules from the QM9, SPICE, and AI2BMD datasets. Density deviations from ground truth are depicted on $\rho = 0.05 e/r^3_0$ density isolevels. The maximal range of density deviations displayed ($\Delta \rho = 0.00025$ thus correspond to a maximal relative error of 0.5\%). 
\textbf{(c)} RESP and 
Hirshfeld partial atomic charge error distributions (RhoVER relative to DFT; $N =$ 591,564 atoms).  
\textbf{(d)} 
KS-DFT vs RhoVER-predicted Dipole moments. 
\textbf{(e)} 
HOMO-LUMO gaps derived from RhoVER and reference KS-DFT calculations.
\textbf{(f)} Error distributions for single-shot energies from RhoVER initial guess densities. 
\textbf{(g)} Error distributions for relative energies of peptide conformers calculated with a virial-based, orbital-free approximation using exact and RhoVER densities compared to reference KS-DFT data}
}
\label{fig:Fig2}
\end{figure}

We first evaluate whether RhoVER accurately reproduces the electron density itself and whether this accuracy translates into physically meaningful molecular properties. 
The primary measure of density fidelity utilized in the literature is the normalized mean absolute error (NMAE, see Methods), which measures the fraction of electronic charge that is assigned to an incorrect location in space relative to the reference DFT density. On the QM9 test set (the standard used in previous works exploring density-prediction models), RhoVER achieves a NMAE of 0.057\%, a 2--15x improvement over the previous state of the art ~\cite{infgcn2023,GPWNO2024, deephartree2026, ideepdft, charge3net2024, escn2024,electra2024,li2025image,klockow2026function}(Fig.~\ref{fig:Fig2}a). For the more homogeneous, peptide-focused AI2BMD test dataset, the NMAE of RhoVER densities is roughly halved at 0.024\%, while for SPICE and the combined RhoVER-VE test sets these values are 0.097 and 0.051\% respectively (see Fig.~\ref{fig:Fig2}b and Supplementary Fig.~\ref{fig:pba_dataset_composition}).
Thus, RhoVER maintains density errors that are lower than those reported in previous works, even  when tested on datasets that are more chemically diverse.

To evaluate whether the high density fidelity of RhoVER translates into accurate properties relevant to molecular modeling, we calculated partial atomic charges (RESP~\cite{bayly1993well} and Hirshfeld~\cite{hirshfeld1977bonded}) and molecular dipole moments and compared them to reference KS-DFT data. 
RESP and Hirshfeld (which form the base for CM5~\cite{marenich2012charge}) partial charges are widely used in molecular modeling to efficiently represent electrostatic interactions.
In particular, force-field based molecular
dynamics simulations require carefully-tuned partial charges that depend on conformation and
environment to accurately describe biological processes~\cite{riniker2018fixed,cornell1995second}.
 Across the combined QM9, SPICE, and AI2BMD test sets, partial charges derived from RhoVER densities show excellent agreement with their DFT counterparts (Fig.~\ref{fig:Fig2}c):  the mean absolute errors for RESP and Hirshfeld partial charges are 9.5 and 0.68 m$e$, respectively. 
Note that the error in RhoVER partial charges is of the same order of magnitude as the 
typical quadrature error in production calculations of this property~\cite{van2026permanent}.
Thus, RhoVER delivers partial charges that are, in practice, indistinguishable from those obtained from self-consistent DFT calculations. 
Similarly, the RMSEs of RhoVER-predicted dipole moments (Fig.~\ref{fig:Fig2}d) are
2.8, 2.8, 13.5\% for the QM9, AI2BMD, and SPICE datasets, respectively, which are comparable or lower than the $\approx$ 10\% RMSE of semilocal functionals~\cite{hait2018accurate}.
The higher errors for SPICE are attributed to the inclusion of highly out-of-equilibrium bond configurations, which are unrepresented in previous studies.

As shown in previous works, higher-order electronic structure information can be obtained 
from machine-learned Hamiltonians~\cite{yu2023qh9}. We can also access such information with RhoVER
by reconstructing the  effective Hamiltonian (Fock matrix) via a tailor-made density fitting~\cite{weigend2006accurate}  procedure (see Supplementary Information section~\ref{si:fock_init}). 
As quantitative benchmarks, we evaluated HOMO-LUMO gaps and single-shot total molecular energies. The HOMO-LUMO gap is a fundamental quantity that reflects the energetic cost of redistributing electrons within a molecule and is an indicator of charge-transfer propensity, optical response, and chemical reactivity (e.g., Frontier Molecular Orbital analysis~\cite{yu2022describing}). For the combined QM9, SPICE, and AI2BMD test sets, HOMO-LUMO gaps derived from RhoVER densities show excellent agreement with the converged
DFT values, with a mean absolute error of 0.09 $e$V (Fig.~\ref{fig:Fig2}e).
This error is comparable or lower to the typical KS-DFT orbital gap error for gapped 
systems~\cite{stein2009reliable,stein2010fundamental,garza2016predicting,scuseria2026perspectivehsescreenedhybrid}. 
The single-shot energies (Fig.~\ref{fig:Fig2}f) for the QM9 and AI2BMD datasets are well below chemical accuracy ($\leq$ 1 kcal/mol), with over 99\% of the QM9 data below
this threshold,
while for the SPICE dataset the error is only 1.47 kcal/mol, despite the inclusion of challenging, out-of-equilibrium structures. 
Compared to a conventional MINAO density initialization (used in popular software packages~\cite{sun2018pyscf}), RhoVER densities achieve full convergence on 30.8\% fewer SCF cycles (Supplmentary Fig.~\ref{fig:scf_acceleration}). RhoVER densities also reduce errors in both partial charges and HOMO-LUMO gaps by more than an order of magnitude relative to the MINAO guess (Supplementary Table~\ref{tab:downstream}).

Similar results are observed for the all-electron RhoVER-AE model trained on the OMol25 dataset. Predicting all-electron densities is substantially more challenging, since the highly localized near-nuclear charge density spans a much larger dynamic range than valence densities. RhoVER-AE reaches a test-set NMAE of 0.35\%, while maintaining accurate recovery of Hirshfeld charges (MAE = 2.43 m$e$) and frontier-orbital gaps (Supplementary Fig.~\ref{fig:rhover_AE_accuracy}). For comparison, the recent PET-rho-OMol25 model~\cite{pegolo2026general}, also trained on OMol25, reports a median NMAE of 1.01\% against the DFT density on a different OMol25 test set. The NERD model~\cite{cheng2025highly} is also all-electron, but it maps a high-level correlated wavefunction to the density and not the Hohenberg--Kohn map.

Larger HOMO-LUMO gap errors for RhoVER-AE (MAE = 485 meV) are expected and attributed to the fact that the reference data uses a hybrid functional that includes non-local correlation ($\omega$B97M-V); reconstructing the effective one-electron Hamiltonian to get orbital energies requires a pure (semilocal) density functional. It is not due to error in  RhoVER-AE densities themselves;  RhoVER-AE densities agree well with experimental all-electron densities (see Section~\ref{sec:refinement}). 

A good initial guess density (or effective Hamiltonian) allows for reduction or elimination 
of SCF iterations, but does not bypass the $\mathcal{O}(N^3)$ bottleneck associated construction and diagonalization of the effective Hamiltonian~\cite{garza2012comparison}.
Orbital-free DFT methods do eliminate this step, which enables energy calculations for systems containing millions of atoms~\cite{mi2023orbital}.
Nonetheless, practical orbital-free DFT remains challenging for two main reasons. First, the kinetic energy of electrons must be approximated explicitly as a functional of the density, and no generally accurate and transferable approximation is currently known~\cite{mi2023orbital,chen2026machine}.
The second issue is that efficient evaluation of the electrostatic energy from a real-space density requires a numerically smooth representation of the electron density near the nuclei (e.g., when solving Poisson's equation using fast Fourier transforms).
Effective-core pseudopotentials alleviate this problem, but commonly used pseudopotentials employ nonlocal contributions that depend on the orbitals to incorporate orbital angular-momentum dependence~\cite{goedecker1996separable}.
Purely local pseudopotentials avoid this complication but generally sacrifice accuracy and transferability relative to their nonlocal counterparts~\cite{xu2022nonlocal,rios2026pseudopotentials}.

However, if one has access to densities that are sufficiently close to the ground state, 
then one could address the main obstacle for orbital-free DFT of determining the kinetic energy through the virial theorem~\cite{schmidtke1967virial}, 
\begin{equation}
    \langle T \rangle = -\left\langle  \frac{1}{2} \sum_k \mathbf{x}_k \cdot \mathbf{F}_k \right\rangle, 
\end{equation}
where $ \langle T \rangle $ is the expectation value of the kinetic energy and the right hand 
side corresponds to the Clausius virial of the forces. The force terms are related to 
the potential $F_k =-\partial V/\partial x_k$ so that if the potential is purely local then 
the virial contributions can be calculated from the electron density. 
We thus combine the virial theorem with a local pseudopotential approximation based on 
that of Rios-Vargas et al.~\cite{rios2026pseudopotentials}  to determine energies directly from the density (see Methods and Supplementary Information section~\ref{si:direct_energies}). Figure~\ref{fig:Fig2}g shows the distribution of errors for the relative energies
of $\approx 500$ amino acid and peptide conformers from the AA dataset~\cite{ropo2016first} calculated 
in this manner using reference KS-DFT and RhoVER densities (with the error being w.r.t. the KS-DFT  energy using the exact noninteracting kinetic energy and nonlocal pseudopotential). The quality of energies calculated directly from RhoVER densities is practically the same
as that of those calculated from reference densities; the MAEs for RhoVER and the reference 
are 1.45 and 1.73 kcal/mol, respectively. About 43\% of RhoVER predictions fall within chemical accuracy of 1 kcal/mol while 39\% do so for the reference KS-DFT densities. 
The error due to having to approximate the nonlocal pseudopotential and kinetic energy terms
is thus comparable or larger than the error introduced by using RhoVER densities directly. 
Indeed, the $\approx 2$ kcal/mol deviations are comparable or lower to the errors 
seen when approximating nonlocal pseudopotentials by fitting local functions~\cite{xu2022nonlocal}.
Moreover, these errors, while slightly higher than those of hybrid functionals, are comparable or lower to those from other semilocal approximations and related semi-empirical 
methods~\cite{mardirossian2017thirty,rezac2018toward,kong2025discriminating}. 
Gradient training is critical for achieving physically reasonable energies directly from the density: without training 
$\nabla \rho(\mathbf{r})$, the standard deviation of the error in exchange-correlation energies for these peptides is as large as 70.8 kcal/mol, making it impossible to describe subtle conformational energy changes. These error fluctuations are reduced to 2.5 kcal/mol on the gradient-trained model. Likewise, for the QM9 test set (comprised mostly of molecules smaller than the peptides from the AA dataset), the average absolute errors in exchange-correlation energies are 26.7 and 1.5 kcal/mol for models excluding and including gradient terms in the loss function, respectively. 
This demonstrates the importance of gradient training for predicting downstream properties from electron densities.

\section{Size Extrapolation and Computational Scaling}
\label{sec:efficiency}
\begin{figure}
\centering
\includegraphics[width=1\textwidth]{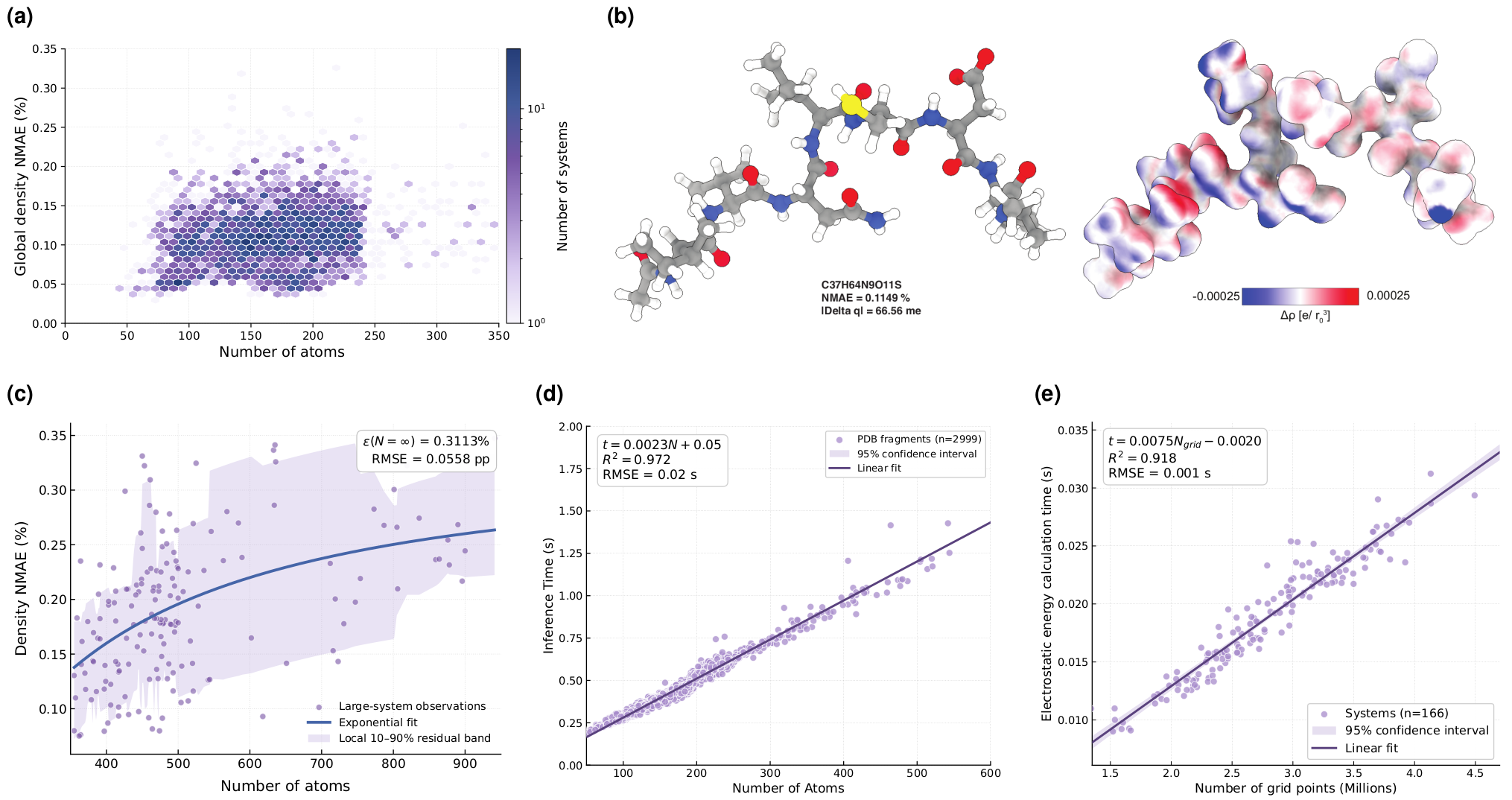}
\caption{\textbf{Size extrapolation and computational scaling.} 
\textbf{(a,b)} Distribution of density errors and visual representation of the median system for a held-out test set of protein fragments. 
\textbf{(c)} Electron-density prediction errors as a function of molecular size for held-out test proteins exceeding the size and charge distribution represented during training. \textbf{(d)} Inference latency as a function of system size. \textbf{(e)} Computational cost of calculating electrostatic energies from RhoVER-predicted densities. }
\label{fig:Fig3}
\end{figure}

A key advantage of local graph neural networks is that their computational cost scales approximately linearly with system size. However, locality also introduces a potential limitation: predictions at any point in space can depend only on information propagated through a finite receptive field determined by the graph cutoff and message-passing depth. For RhoVER, this receptive field extends approximately 24 Bohr ($\approx 13$\,\AA) from each density evaluation point. 
At the same time, Kohn’s nearsightedness principle~\cite{prodan2005nearsightedness,bader2008nearsightedness,fias2017chemical} tells us that the response of the electron density to a perturbation is predominantly localized, with the influence of distant perturbations bounded (regardless of how large the perturbations are) and diminishing with distance.
Thus, for systems where the density response decays sufficiently rapidly, the error associated with truncating the environment should likewise decrease with the receptive-field radius. 
For gapped systems (as most biomolecules are), the decay is exponential~\cite{fias2017chemical} so that we may approximate the local error as a function of 
system size, $\epsilon(N)$, as

\begin{equation}
    \epsilon(N) \approx \epsilon_{0} +\int\limits_{r_\text{cut}}^{r_\text{max}} 
    A e^{-r/\zeta} dr \approx \epsilon_\infty - A\zeta e^{-\alpha N^{1/3}} 
\end{equation}

where $\epsilon_{\infty}$ represents the error on the infinite size limit. 
Hence, the local prediction density error should tend to a limit and not grow indefinitely simply because additional atoms are added beyond the receptive field.
Figures~\ref{fig:Fig3}a and ~\ref{fig:Fig3}b illustrate the 
distribution of density errors for a held-out test set of protein fragments from the PDB. 
Despite the larger system size and presence of charged fragments, the NMAE remains 
low with a median of 0.11\%. 
Figure~\ref{fig:Fig3}c shows the relationship between RhoVER's NMAE and system size 
for large systems: a set of proteins with approximately 350--1,000 atoms. From these data, we find by extrapolation an approximate limit  of
$\epsilon_\infty \approx 0.31$\% when measuring the error based on the NMAE. 
Thus, local prediction error remains approximately independent of system size, in accordance with
 Kohn’s nearsightedness principle.
We remark that RhoVER's predictions remain robust even though these proteins include charged residues that span total charges from $-8$ to $+16e$.

As expected for a local graph architecture, inference latency increased approximately linearly with system size across a benchmark set of protein fragments containing from $\approx 50$ up to 
$\approx 600$ atoms (Fig.~\ref{fig:Fig3}d). No evidence of superlinear growth is observed, indicating that the same computational regime is maintained beyond the molecular sizes represented during training. 
Similar to density inference, the computational cost of evaluating density-derived energies 
in an orbital-free manner (see Methods) exhibits linear scaling with system size, as expected from theory. Fig.~\ref{fig:Fig3}e shows the linear relation between 
system size and the time required to evaluate the electrostatic energy, which becomes 
the bottleneck in our virial-based orbital-free method. Theoretically, this step involves a Fourier transform and scales as $\mathcal{O}(N\log N)$ which in practice manifests as linear scaling~\cite{vandevondele2005quickstep}. 
Thus, both density prediction and subsequent property calculations remain tractable for systems substantially larger than those accessible to conventional electronic-structure methods. 
As we show in the following sections, the extrapolative accuracy and favorable computational scaling of RhoVER enable practical studies of large biomolecular systems at the quantum level.

\section{Quantum Structural Refinement with RhoVER Densities}
\label{sec:refinement}

During crystallographic structure refinement, one iteratively adjusts the atomic model until the scattering it predicts matches the measured data. The accuracy of the refined structure therefore depends on how the scattering of each atom is modeled. Most structures are refined with the independent-atom model (IAM), in which every atom scatters as an isolated spherical cloud. Such a model has no density in the bonds or lone pairs, and refinement with it places hydrogen atoms systematically too close to their parent atoms. The missing density is absorbed into the atomic positions and displacement parameters. At low resolution these features are not resolved and the IAM is adequate, but at high resolution they appear as residual density that the model does not account for. Hirshfeld atom refinement removes the limitation by deriving each atom's scattering from a quantum-mechanical electron density, and fragHAR extends it to proteins by computing that density on small capped fragments~\cite{capelli2014hirshfeld, bergmann2020fraghar, bergmann2026linear}, at the price of a quantum-chemical calculation for every fragment. Transferable aspherical atom models (TAAM), which take each atom's density from a databank of multipolar atom types, and libraries of localized molecular orbitals avoid that calculation by transferring precomputed densities~\cite{jha2020taam, jha2022matts, malaspina2019harelmo}. Here, we replace the expensive quantum-chemical calculation with RhoVER-AE, which predicts the all-electron density of a fragment or a whole molecule in a single forward pass.  The prediction is partitioned into atomic scattering factors and handed to the existing refinement program~\cite{kleemiss2021accurate, dolomanov2009olex2}. We test it on crambin at subatomic X-ray resolution against the fragHAR result, on three small peptides at charge-density resolution, on a peptide solved by electron diffraction and on a cryo-EM map. On crambin and the three small peptides, the $R$ factors and residual density of the RhoVER refinement are close to those of the quantum-chemical refinement, and on 6KJ1 the $R$ factors match those of a refinement against the converged DFT density.

\begin{figure*}[p!]
  \centering
  \includegraphics[
    width=0.85\textwidth,
    keepaspectratio, 
    trim={0cm 0cm 0cm 0cm},
    clip
  ]{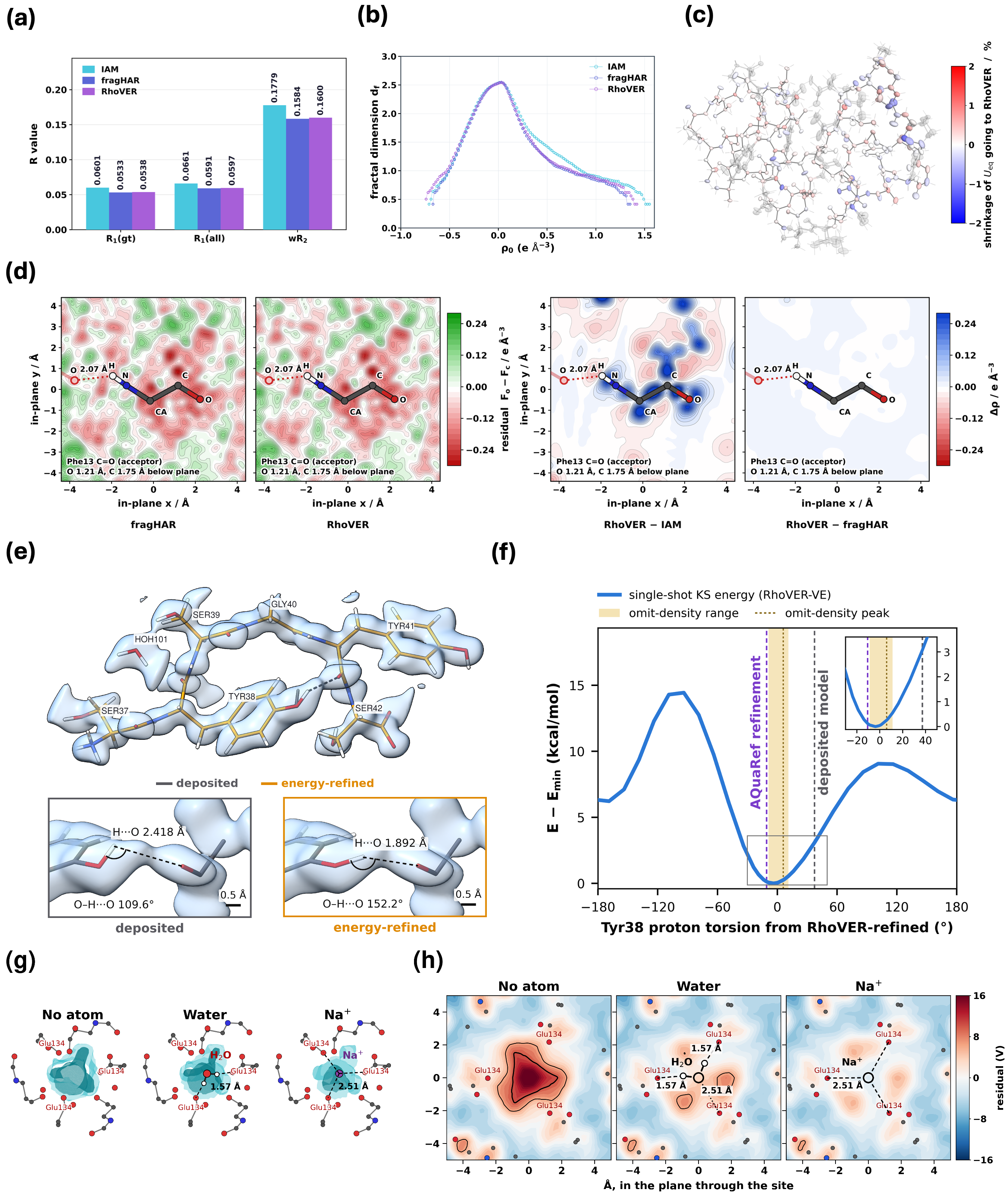}
\caption{{\bf RhoVER against the independent-atom model and explicit quantum chemistry on X-ray, electron-diffraction and cryo-EM data.} \textbf{(a)-(d)}~Crambin (PDB:~1EJG) refined against the same data with the IAM, fragHAR and RhoVER scattering models (Methods). \textbf{(a)}~Agreement factors $R_1(\mathrm{gt})$, $R_1(\mathrm{all})$ and $wR_2$. \textbf{(b)}~Fractal-dimension distribution $d_{\mathrm{f}}(\rho_0)$ of the residual density; a narrower curve means less unmodeled density. \textbf{(c)}~Percentage shrinkage of the displacement parameter $U_{\mathrm{eq}}$ on replacing the fragHAR density by RhoVER, on a $\pm2\,\%$ scale for the 257 fully ordered anisotropic non-hydrogen atoms (other atoms gray). \textbf{(d)}~Density in the plane of the Arg17 backbone, which donates the N--H$\cdots$O$=$C hydrogen bond to Phe13. Left pair: residual density $F_{\mathrm{o}}-F_{\mathrm{c}}$ for fragHAR and RhoVER (green positive, red negative). Right pair: deformation density RhoVER$\,-\,$IAM and RhoVER$\,-\,$fragHAR (blue positive, red negative). \textbf{(e),\,(f)}~The FUS SYSGYS hexapeptide (PDB:~6KJ1) from microcrystal electron diffraction, refined with RhoVER electron scattering factors. \textbf{(e)}~One molecule in the RhoVER-refined $2mF_{\mathrm{o}}-DF_{\mathrm{c}}$ density, with the Tyr38 hydroxyl proton placed at the minimum of the single-shot Kohn--Sham energy; residues and the ordered water are labeled, and the dashed line marks the Tyr38 O--H$\cdots$O$=$C\,Tyr41 hydrogen bond. Bottom: that hydrogen bond in the deposited model (left, in its own $2mF_{\mathrm{o}}-DF_{\mathrm{c}}$ density) and with the proton at the energy minimum (right, in the energy-refined density); H$\cdots$O distance and O--H$\cdots$O angle as marked, scale bars $0.5$\,\AA. \textbf{(f)}~ Single-shot Kohn--Sham energy of the RhoVER-VE density (blue) against the torsion of the Tyr38 hydroxyl proton, with $0^\circ$ at the RhoVER-refined position. Dashed lines mark the proton in the RhoVER refinement, in the AQuaRef refinement and in the deposited model. The shaded band and dotted line mark the range and the peak of the omit density computed with the hydroxyl hydrogen deleted before phasing. The inset enlarges the region of the minimum. \textbf{(g),\,(h)}~The three-fold channel of apoferritin (EMD-35984, PDB:~8J5A). Residuals are the experimental potential (mean of the two half maps, $100$--$1.19$\,\AA) minus the fitted RhoVER-AE model potential, in volts on the scale of the fitted model; ``No atom'' is the deposited model, which has no atom at the site, the other panels add one water or one Na$^{+}$ on the three-fold axis, with the water oxygen or the Na$^{+}$ $2.51$\,\AA{} from the O$\varepsilon$1 atom of each of the three Glu134. The water is drawn with its two hydrogens, which point at two of the three O$\varepsilon$1 atoms (dashed lines, hydrogen bonds, H$\cdots$O $1.57$\,\AA). The dotted line leads to the third O$\varepsilon$1, which receives no hydrogen ($2.51$\,\AA{} from the water oxygen). For the Na$^{+}$ the dashed lines are the three Na$\cdots$O$\varepsilon$1 contacts ($2.51$\,\AA). \textbf{(g)}~Residual isosurfaces at $+6$\,V (light teal) and $+10$\,V (dark teal) within $3.2$\,\AA{} of the site. The lobes that remain with the water and with the Na$^{+}$ lie along the axis on either side of the site. \textbf{(h)}~The same residual in the plane perpendicular to the axis through the site (color scale centered on zero; contours at $+6$ and $+10$\,V). The added atom is the open circle, and the water hydrogens are the small white circles.}
  \label{fig:refinement}
\end{figure*}

We first reproduced the fragHAR result on crambin (PDB: 1EJG), which diffracts to $0.54$\,\AA{} and is the standard protein benchmark for aspherical refinement~\cite{jelsch2000accurate}. Agreement with the data is measured by $R_1$, the fractional mismatch between observed and calculated structure-factor amplitudes, and by $wR_2$, its weighted counterpart on intensities. Lower values mean a better fit. Because the IAM already fits crambin well ($R_1(\mathrm{gt}) = 0.0601$), differences in the refinement settings could account for part of the remaining margin. We therefore re-ran the published IAM and fragHAR refinements and refined RhoVER with the solvent mask and weighting of the fragHAR refinement and with all X--H distances held at neutron values (Methods). RhoVER then gave $R_1(\mathrm{gt}) = 0.0538$ and $wR_2 = 0.1600$, against $0.0533$ and $0.1584$ for fragHAR and $0.0601$ and $0.1779$ for the published IAM refinement, which keeps its own solvent mask and weighting (Fig.~\ref{fig:refinement}a). The three models under one mask and weighting, and their agreement with reflections held out of the refinement, are given in Supplementary Tables~\ref{tab:crambin_matched} and~\ref{tab:crambin_heldout}. With the RhoVER density predicted at the IAM geometry instead of the fragHAR geometry, the refinement gave $R_1(\mathrm{gt}) = 0.0534$ and $wR_2 = 0.1590$. The residual density agrees equally well, with a gross residual of $0.320$ electrons per atom for RhoVER, $0.318$ for fragHAR and $0.350$ for the published IAM refinement, whose fractal-dimension distribution is broader in both tails while the two aspherical models superimpose (Fig.~\ref{fig:refinement}b). Displacement parameters describe how far each atom is smeared by motion and disorder, but they also absorb any density the scattering model cannot represent. The RhoVER displacement parameters agree with those of fragHAR to a median of $0.07\,\%$ (Fig.~\ref{fig:refinement}c) and are a median $1.85\,\%$ smaller than those of the published IAM refinement (Supplementary Information). Figure~\ref{fig:refinement}d shows the density at the Arg17 N--H$\cdots$O$=$C hydrogen bond to Phe13, with the three scattering models evaluated on a single structural model and the fragHAR density recalculated at that geometry (Methods; Supplementary Information). The RhoVER-minus-IAM difference contains bonding and lone-pair features that are absent from the RhoVER-minus-fragHAR difference, which stays within $0.03$\,e\,\AA$^{-3}$. The N--H distance is fixed in both refinements, and the hydrogen-bond geometry is the same in each (H$\cdots$O $2.070$\,\AA, $143.3^\circ$). When the polar hydrogens of the ordered residues are released under a $0.02$\,\AA{} distance restraint, the backbone N--H distances refine to a mean of $0.991$\,\AA{} with the IAM and $1.022$\,\AA{} with both fragHAR and RhoVER. 

For three oligopeptides for which full HAR is affordable, RhoVER refined from the HAR instruction file reproduced the HAR $R_1(\mathrm{gt})$ to within $0.0001$ and the HAR X--H distances to an RMS deviation of $0.003$--$0.008$\,\AA{} (Supplementary Information).

Next, we refined a six-residue FUS peptide (SYSGYS) determined by microcrystal electron diffraction at $0.65$\,\AA{} (PDB: 6KJ1)~\cite{zhou2019programming}. Because electrons scatter from the electrostatic potential, the RhoVER scattering factors were converted to electron scattering factors with the Mott--Bethe relation. The whole peptide was predicted without fragmentation, and the Tyr38 hydroxyl proton was refined with only its O--H distance restrained (Fig.~\ref{fig:refinement}e; Methods). RhoVER lowered $R_1(\mathrm{gt})$ from $0.2139$ to $0.2015$ and $wR_2$ from $0.4741$ to $0.4559$, the values obtained with the converged DFT density ($0.2015$ and $0.4558$). On reflections held out of the refinement the margin is $0.011$ (Supplementary Information). In difference maps calculated with spherical scattering factors for every model, the RhoVER refinement left 74 unmodeled residual features beyond $|3\sigma|$ per molecule, compared with 83 for the IAM refinement and 97 for the deposited structure.

The refinement also recovers a hydrogen bond that the deposited model does not describe. In the deposited model the Tyr38 hydroxyl proton is placed by a riding constraint $2.418$\,\AA{} from the Tyr41 carbonyl oxygen, with an O--H$\cdots$O angle of $109.6^\circ$, which is too bent for a hydrogen bond. Refinement with the IAM moves the proton to $2.040$\,\AA{} and $133.3^\circ$, refinement against the RhoVER density to $1.917$\,\AA{} and $147.9^\circ$, and refinement against the converged DFT density to $1.917$\,\AA{} and $148.1^\circ$. The RhoVER and DFT refinements therefore place the proton in essentially the same position. An AQuaRef refinement, in which a machine-learned interatomic potential supplies the geometric restraints while the scattering stays spherical, gives $1.969$\,\AA{} and $150.0^\circ$~\cite{zubatyuk2025aquaref}. RhoVER agrees with it to $0.052$\,\AA{} and $2.1^\circ$, whereas the IAM angle is $16.7^\circ$ away. The donor--acceptor distance changes little between models ($2.800$--$2.847$\,\AA{}), so the models differ mainly in where they place the proton. 

We then tested that placement with an energy criterion that does not use the diffraction data. The proton was rotated through 35 orientations on the refined frame, the valence density of each structure was predicted with RhoVER-VE, and the single-shot Kohn--Sham energy was evaluated from that density, without a self-consistent-field cycle (Methods). The model comprised the capped Tyr38--Tyr41 segment and the part of the neighboring $\beta$-strand that packs against the bond, 95 atoms in all. The energy has one deep minimum, in the hydrogen-bonded orientation, at a C$\varepsilon$1--C$\zeta$--O--H torsion of $-0.4^\circ$, where H$\cdots$O is $1.892$\,\AA{} and O--H$\cdots$O $152.2^\circ$ (Fig.~\ref{fig:refinement}e,f). The protons of the RhoVER and AQuaRef refinements are on either side of this minimum, $4.2^\circ$ and $6.5^\circ$ away in torsion and $0.05$ and $0.13$\,kcal\,mol$^{-1}$ above it. The minimum is also inside the torsion range favored by the omit density computed with the proton deleted before phasing. The deposited proton lies $3.1$\,kcal\,mol$^{-1}$ above the minimum. Converged DFT calculations on the same 35 structures give the same minimum and agree with the single-shot energy to within $0.16$\,kcal\,mol$^{-1}$ along the whole rotation. Without the neighboring strand, the minimum moves to $15^\circ$ from the refined proton, outside the omit range. The minimum also depends on the hydroxyl proton of the neighboring Ser42, which is not determined by the refinement. With the Ser42 proton at its own energy minimum, the Tyr38 minimum stays in the hydrogen-bonded orientation, $9.6^\circ$ from the refined proton and $0.30$\,kcal\,mol$^{-1}$ below it, but $0.8^\circ$ outside the omit range (Supplementary Information).

Cryo-EM now reaches resolutions at which the same comparison between scattering models is possible. Its maps, however, show the electrostatic potential of the nuclei and electrons rather than the electron density. We therefore predict the all-electron density with RhoVER-AE, add the nuclear charges and solve Poisson's equation for the potential (Methods). We applied it to mouse heavy-chain apoferritin (EMD-35984, PDB:~8J5A) at $1.19$\,\AA{}~\cite{maki2023measurement}, using a capped $204$-atom cluster of formal charge $-6$ around the three-fold channel. After fitting each model potential to the mean of the two half maps over the full $100$--$1.19$\,\AA{} band with a single scale, offset and global $B$, a positive residual remains on the three-fold axis, unaccounted for by the deposited model, at a radius of $50.75$\,\AA{} (Fig.~\ref{fig:refinement}(g)-(h)). It is about $150$ times the noise estimated from the two half maps. This noise estimate is a lower bound, because the half maps share systematic errors. An atom placed there lies $2.51$\,\AA{} from the O$\varepsilon$1 and $3.69$\,\AA{} from the O$\varepsilon$2 atom of each of the three symmetry-related Glu134. A water at the site removes $69\,\%$ of the residual and a Na$^{+}$ ion $100\,\%$. IAM with charged Glu134 carboxylates gives $57\,\%$ and $91\,\%$, whereas the IAM with neutral atoms does not separate the two ($100\,\%$ and $113\,\%$). The feature is therefore better modeled as a monovalent cation than as a water. Which cation it is cannot be decided from the map. The Na$^{+}$ of the $300$\,mM NaCl buffer is the simplest assignment, as in human apoferritin, and a hydronium-like species, a proton shared between a water and the Glu134 carboxylates, is not excluded (Supplementary Information). A single atom describes the feature only approximately. At $5$--$1.19$\,\AA{} resolution it is $2.4$\,\AA{} long on the axis and $1.2$\,\AA{} across, extending to both sides of the plane of the three O$\varepsilon$1 atoms. The protocol and extended results for all four systems are given in the Supplementary Information.

\section{Electron Density Characterization of Noncovalent Interactions}

\begin{figure*}[t]
\centering

\includegraphics[width=\textwidth]{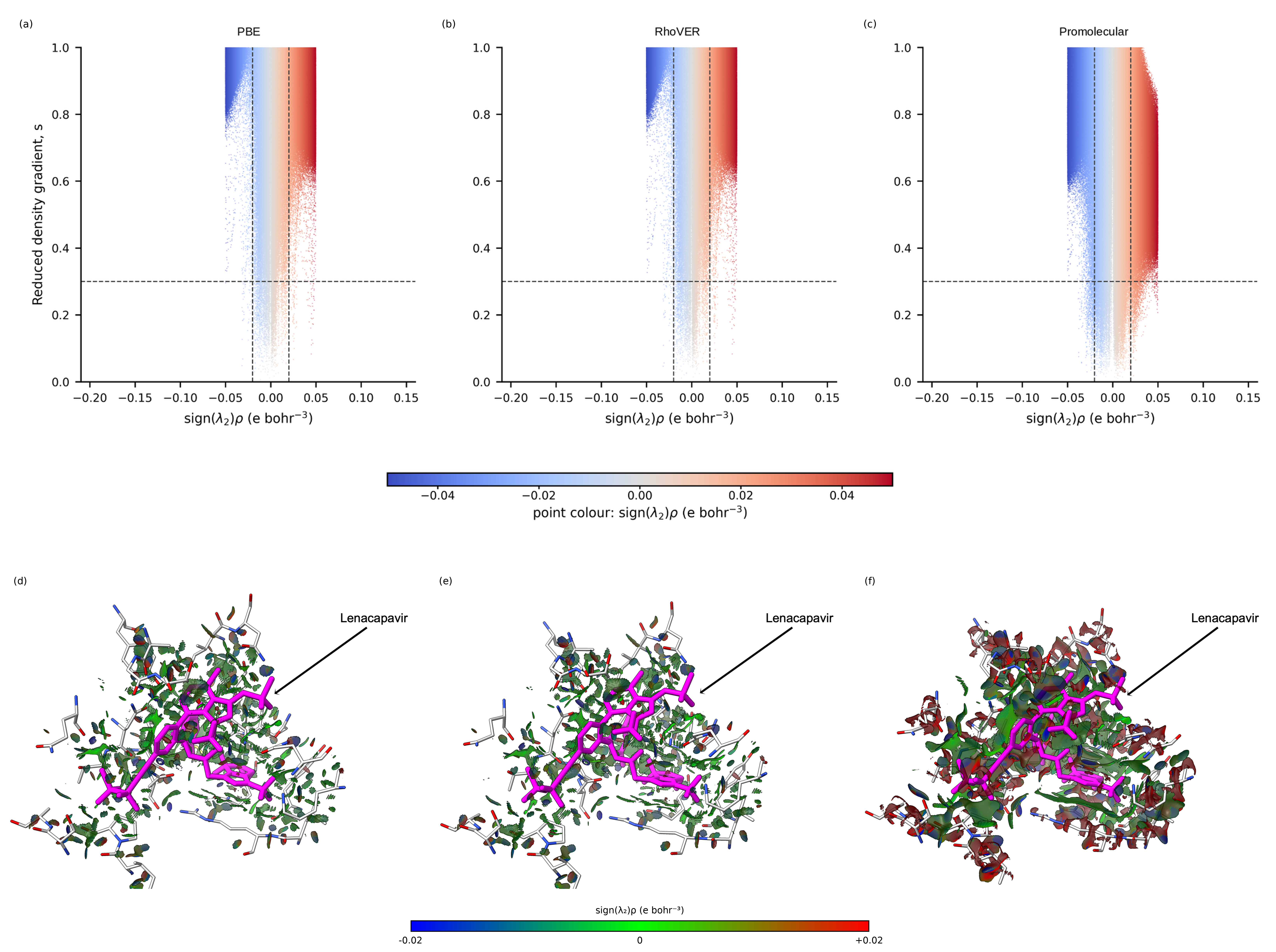}

\caption{
Noncovalent-interaction (NCI) analysis of the HIV-1
capsid binding pocket complex with lenacapavir using PBE,
RhoVER, and promolecular electron densities.
(a--c) NCI fingerprints of the 538-atom ligand--pocket
complex calculated from PBE, RhoVER, and promolecular
densities, respectively. The fingerprints show the
reduced density gradient as a function of the signed
electron density, $\operatorname{sign}(\lambda_2)\rho$,
with negative and positive values associated with
attractive and repulsive density features, respectively.
The insets report the integrated attractive ($Q_A$),
van der Waals-like ($Q_{vW}$), and repulsive ($Q_R$)
electron populations and the normalized
attractive--repulsive balance, $N(A-R)$.
(d--f) Corresponding three-dimensional NCI representations
obtained from PBE, RhoVER, and promolecular densities,
respectively. The NCI isosurfaces are displayed at a
reduced density gradient of $s=0.5$ and colored according
to $\operatorname{sign}(\lambda_2)\rho$ over the range
$[-0.02,0.02]$~$e\,\mathrm{bohr}^{-3}$.
Lenacapavir is shown as magenta sticks.
}

\label{fig:nci_hiv}

\end{figure*}

Drug-protein interactions are dominated by noncovalent interactions.
Protocols based on Noncovalent interaction (NCI) analysis~\cite{johnson2010revealing,lu2025visualization,khabibrakhmanov2025noncovalent}
have recently been proposed to rank ligand-binding poses~\cite{peccati2019regression,peccati2020nciplot4} and the development of artificial intelligence models for protein-ligand binding prediction~\cite{ding2022observing}.
We therefore investigate whether RhoVER's density fidelity
translates into an accurate characterization of noncovalent interactions
in biomolecular complexes.For this purpose, we consider a capped 442-atom ligand-free HIV-1 capsid binding pocket and a 538-atom complex incorporating the crystallographically determined binding pose of lenacapavir (PDB ID: 6VKV).
We calculated NCI fingerprints using RhoVER density predictions,
PBE reference densities, and a valence- and charge-matched
promolecular independent-atom control.

In NCI analysis, $\lambda_2$ denotes the second eigenvalue of the
electron-density Hessian, and $\operatorname{sign}(\lambda_2)$
distinguishes attractive (negative), weak van der Waals (near-zero),
and repulsive (positive) density features; the strength of such
interactions is in turn quantified by the magnitude of
$\rho(\mathbf{r})$ itself~\cite{johnson2010revealing}. Benchmark results
for the HIV-1 capsid binding pocket complex with lenacapavir
are illustrated in Fig.~\ref{fig:nci_hiv}. RhoVER closely reproduces
the  characteristic descriptor $\operatorname{sign}(\lambda_2)\rho$ and spatial distribution of van der Waals, attractive, and repulsive
density features obtained from PBE. In contrast, the promolecular
approximation exhibits  qualitative and quantitative differences compared to PBE, 
particularly with regards to attractive and repulsive regions.

The integrals of the density over the regions defined by
$\mathrm{sign}(\lambda_2)\rho$ yield electron populations that
characterize the corresponding attractive, van der Waals-like,
and repulsive NCI signatures~\cite{peccati2019regression,peccati2020nciplot4}.
For the 538-atom ligand--pocket complex, RhoVER accurately
reproduces the integrated attractive ($Q_A$), van der Waals-like
($Q_{\mathrm{vdW}}$), and repulsive ($Q_R$) density signatures
obtained from PBE: 9.3235, 11.3933, and 53.9300 electrons for PBE,
compared with 9.4734, 11.4193, and 54.1465 electrons for RhoVER,
respectively, corresponding to differences of 1.61\%, 0.23\%,
and 0.40\%. In contrast, promolecular densities yield
$Q_A = 67.163$, $Q_{\mathrm{vdW}} = 51.813$, and
$Q_R = 109.452$ electrons, representing approximately 7.2-fold
and 2.0-fold larger attractive and repulsive populations,
respectively, than PBE. The 442-atom ligand-free pocket shows
the same trend (Supplementary Fig.~\ref{fig:si_nci_442}).
Its PBE integrated attractive, van der Waals-like, and repulsive
populations are 6.822, 8.216, and 41.824 electrons, compared with
6.934, 8.205, and 41.963 electrons for RhoVER, respectively.
In contrast, the promolecular density yields $Q_A = 54.632$,
$Q_{\mathrm{vdW}} = 34.986$, and $Q_R = 86.550$ electrons,
corresponding to approximately 8.0-fold and 2.1-fold larger
attractive and repulsive populations than PBE. The accuracy
and computational efficiency of RhoVER thus open new
opportunities for quantum-mechanically informed analyses of
protein-ligand contacts and the further development of
density-based methods for ranking ligand-binding poses.

\section{Ultra-Large-Scale Electron Density Prediction}

\begin{figure*}[t]
\centering

\includegraphics[width=\textwidth]{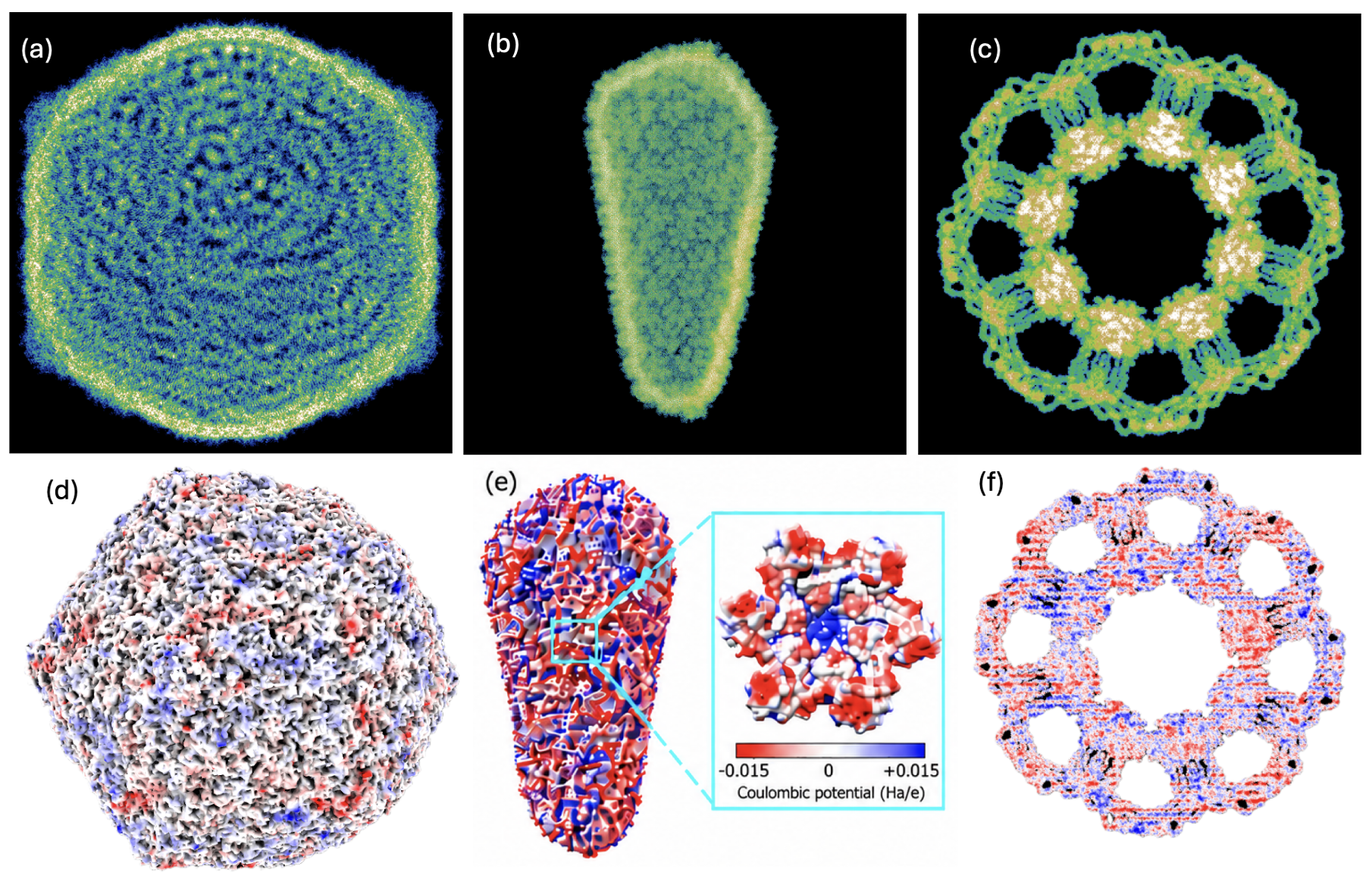}

\caption{
Ultra-large-scale density predictions.
(a--c) Detailed visualizations of RhoVER-predicted
electron densities for the HK97 virion, HIV-1 capsid,
and nuclear pore complex (NPC), respectively
(Color bars represent the absolute values of RhoVer density).
(d--f) Corresponding electrostatic potential surface
maps (blue = electropositive, red = electronegative).
The magnified region in (e) highlights the strongly
electropositive HIV-1 capsid pore (highlights HIV-1 R18 pore and its strongly electropositive center) .
}

\label{fig:large_scale}

\end{figure*}

Although subsystem partitioning approaches
can extend quantum-mechanical calculations to relatively large
systems~\cite{jacob2024subsystem}, their computational demands
and treatment of subsystem boundaries remain substantial
challenges.
Recent approaches have scaled electronic structure calculations up to 
a 45.1 million Staphylococcus aureus bacteriophage system~\cite{wieners2026quantum}, 
but at the cost of rather dire approximations (minimal basis set, 
aggressive interaction and density cutoffs). 
In contrast, the locality of the RhoVER architecture
enables trivial spatial decompositions of large molecular systems while
preserving the atomic environments required for density
prediction. To demonstrate this capability, we examined
progressively larger biological assemblies, beginning with
a complete HK97 virion containing approximately 4.3 million
atoms, extending to a solvated HK97 model containing
approximately 26.5 million atoms, and subsequently advancing
to an HIV-1 capsid--nuclear pore complex (NPC) assembly
containing approximately 510 million atoms. 
The total system size for the NPC assembly when solvated 
in a water box comprised $10^9$ atoms,
 representing, to our knowledge, the largest calculation of 
 its kind.

Figure~\ref{fig:large_scale} illustrates the predicted electron densities and corresponding electrostatic potential representations of the HK97 virion, HIV-1 capsid, and nuclear pore complex. RhoVER's local architecture allows density predictions to be distributed across spatial domains while preserving the atomic environments required by the model (see Methods).
This decomposition introduces no additional approximations beyond those inherent in RhoVER, while the independence of density evaluations at individual grid points enables straightforward parallelization.
Using 8 NVIDIA H100 GPUs, electron-density prediction required
approximately 51 minutes for the 4.3-million-atom HK97 virion
and 2.58 hours for its 26.5-million-atom solvated counterpart.
The calculations were subsequently extended to the
510-million-atom HIV-1 capsid--NPC assembly and the
billion-atom solvated system, requiring cumulative production
times of approximately 35.2 and 59.4 hours, respectively,
using up to 16 NVIDIA H100 GPUs and the same distributed
inference approach. Further details on these calculations
are provided in Supplementary Section K and Supplementary
Table 20.

Apart from demonstrating scalability, these calculations enable the investigation of electronic properties in large biological assemblies. In particular, the electrostatic potential reconstructed from the RhoVER-predicted density reveals a strongly positive region surrounding the Arg18-lined central pore of the HIV-1 capsid hexamer (Fig.~\ref{fig:large_scale}e), consistent with its proposed role in recruiting nucleotides required for reverse transcription~\cite{jacques2016capsidpores}. Overall, these results establish the feasibility of electron-density prediction for billion-atom biological assemblies while demonstrating that the resulting densities can reproduce biologically relevant electrostatic features.

\section{Discussion}
We have shown how to build an equivariant neural network model capable of predicting 
highly-accurate molecular electron densities across the wide range of magnitudes spanned by such functions. 
By using efficient, molecular-based grids for training, we were able to train RhoVER on larger 
density datasets than previous works as well as train on density gradients (a crucial ingredient 
in modern DFT functionals). 
Our results here show that RhoVER provides a fast, scalable approach for predicting electron densities while retaining the accuracy near to KS-DFT for a range of chemically relevant applications. Its linear-scaling, local inference enables prediction on systems containing hundreds of millions of atoms, and we demonstrate these capabilities on calculations approaching one billion atoms using moderate computational resources.
The accuracy of RhoVER-predicted densities surpasses previous state-of-the-art methods by a 2-15
factor in small molecule benchmark sets while also generalizing to arbitrarily 
large systems (even in the presence of charged residues).
Across applications including energy calculations, partial charge determination, non-covalent interaction analysis, and quantum structure refinement, RhoVER produces results that are practically indistinguishable from reference Kohn–Sham DFT data. For most calculated properties, the resulting errors remain within the range typically associated with the underlying semilocal DFT approximation.

Highly accurate predicted densities also provide a route to orbital-free DFT through the virial theorem, bypassing the $\mathcal{O}(N^3)$ bottleneck step of the Kohn--Sham equations.
The errors of energies calculated with RhoVER densities in this manner were nearly indistinguishable from those calculated with KS-DFT densities, with the overall errors being dominated 
by the local pseudopotential approximation required for orbital-free DFT. 
Together with the high accuracy of partial charges from RhoVER, potential applications arise 
for molecular dynamics simulations: either initializing states for density-based Car--Parrinello quantum molecular dynamics, or initializing and/or updating atomic charges for longer classical force field simulations. 
Fast energy calculation at the quantum level also enables decomposition of energy terms into atomic
contributions, which have been shown to correlate with AlphaFold confidence scores, 
providing an independent, physics-based confidence metric~\cite{wieners2026quantum}.
In quantum structure refinement, RhoVER matches established DFT-based refinement methods, improves measures of agreement with experimental data and enables structural features (e.g., hydrogen bonds and ordered water molecules) to be resolved beyond the independent-atom model. 
In summary, these results demonstrate that machine-learned electron densities can extend density-based quantum-mechanical analysis to systems far beyond the practical size limits of conventional KS-DFT, while retaining quantitative accuracy across diverse observables.

Our current model is trained on data corresponding to closed-shell densities and 
covering 15 elements: alkali metals (up to K), alkaline earthmetals (Mg, Ca), second and third row non-metals, and halogens (up to I). However, the architecture can readily be expanded to other elements and spin-dependent DFT (open-shells) with additional proper training data.
Likewise, RhoVER describes charged residues by learning the charges that occur 
on typical peptide moieties and cannot describe arbitrary charge states, even 
though such dependence could in principle be incorporated in its architecture. 
In fact, RhoVER's flexible architecture can be applied to any other molecular-based 
field learning task (e.g., current densities, kinetic energy densities, or the
virial field). We expect to develop some of these extensions along with additional 
applications in the future. 
We envision RhoVER as a step toward bringing quantum-level insight into the study of biomolecular structure and dynamics, enabling new approaches to refine experimental structures, characterize protein–ligand and protein–protein interactions, and quantum-informed molecular simulation.

\subsection*{Acknowledgments}
We thank Prof. Gerhard Hummer and his research group at the
Max Planck Institute of Biophysics for kindly providing the
all-atom structural model of the HIV-1 capsid--nuclear pore
complex (NPC) assembly used in this study.
This work was supported by ALSAC, the fundraising and awareness
organization of St. Jude Children's Research Hospital.

\subsection*{AI Disclosure Statement}
During the preparation of this work, we used generative AI tools to improve the clarity, grammar and phrasing of the manuscript. We did not use generative AI to develop theoretical models or frameworks, or to propose new hypotheses. We reviewed and edited all code and text produced with its help and take full responsibility for the content of the article.

\subsection*{Competing Interests}
F.P., M.G., R.Z., and E.K. are employees of NVIDIA Corporation. C.G. is a co-founder of Virtual Discovery, Inc. The remaining authors declare no competing interests.


\section*{References}
{\footnotesize

\bibliography{references}

} 

\section{Methods}\label{sec:methods}
\beginmethods

\subsection*{Model Architecture and training}
The core RhoVER architecture is composed of 3 modules (see Fig.\ref{fig:rhover_overview}): An atom representation-learning module that learns high-dimensional  equivariant atomic representations summarizing the local chemical environment around each atom, an atom-to-grid projector module that integrates the local atomic environment around any 3D probe point where density is computed to create a local grid-point equivariant representation, and a grid-point density calculator module. The first two modules are built upon the MACE graph-neural network architecture introduced in \cite{batiata22}. The first module (atom representation-learning) is composed of two MACE layers acting on the atom-to-atom graph. The second module is composed of a single MACE layer defined over the atoms-to-grid-points graph. Both graphs are constructed by considering neighboring points (atoms or grid points) within 8 Bohr units. The final high-dimensional invariant   grid-point representations are then  linearly projected to scalars, which modulate Slater-like electron-density envelopes of the form of Eq.\ref{eq:slater}. The parameters for the Slater envelopes are initialized based on screening 
coefficients for effective nuclear charge from SCF densities by Clementi et al.~\cite{clementi1963atomic,clementi1967atomic} while allowed to vary as learnable parameters
during training. The valence model retains only the most diffuse shell of electrons while the all-electron model uses all shells in Eq.\ref{eq:slater}.

All MACE layers used 256 internal features, 8 radial basis functions, 3rd order correlations, "0e+1o+2e+3o" interaction irreducible representations and 0e+1o+2e hidden irreducible representations.
All RhoVER models were limited to  17 elements (H, Li, B, C, N, O, F, Na, Mg, Si, P, S, Cl, K, Ca, Br, I). Species indexes were linearly projected by an initial species embedding layer with learnable parameters.

The models were trained to optimize a combination of density and density-gradient errors
\begin{equation}
\mathcal{L} = \mathcal{L}(\rho,\tilde{\rho}) + 0.1 \mathcal{L}(\nabla \rho,\nabla \tilde{\rho})
\label{eq:loss}
\end{equation}
where $\mathcal{L}$ denotes the normalized mean absolute error (NMAE) defined in \ref{eq:nmae} applied to both the density and its gradients.
We employed two batching strategies during training. In the fixed-size batching mode, a constant number of systems is included in each batch and 256 grid points are randomly subsampled from each system. This strategy was used for training the RhoVER-AE model with a global batch size of 128 systems. 
For RhoVER-VE pretraining and fine-tuning we employed an adaptive batching strategy to accommodate the broad distribution of system sizes arising from the inclusion of large biomolecular fragments. Batches were constructed greedily by adding systems until a maximum atom budget of 1,428 atoms was reached. Density samples were then drawn using a fixed allocation of 9 grid points per atom and randomly subsampled from the available Becke grids. This strategy maintains approximately constant computational cost across batches while allowing efficient utilization of GPU memory for both small molecules and substantially larger biomolecular systems.
Optimization was performed using the AdamW algorithm. Learning rates were linearly increased from $10^{-7}$ to a peak of 0.03 (PBE) / 0.001 (OMol25) over 5000 steps, and then cosine-decayed to $10^{-5}$ over 2'000'000 (PBE) or 395'000 (OMol25) steps. A weight decay of 0.01 was used for OMol25 and none for PBE.
Model training was carried out across 4 NVIDIA H100 (PBE) and 8 NVIDIA A100 (OMol25) GPUs and took $\sim$5 and $\sim$1 day(s) respectively.

\subsection*{Training Data and Procedure}
\subsubsection*{Pseudopotential (valence) density dataset}
The RhoVER-VE model was trained in two stages. For pretraining, electron densities were obtained by combining the QM9~\cite{Ramakrishnan2014-ro}, SPICE~\cite{Eastman2023-qg}, and AI2BMD~\cite{Wang2024-cl} datasets. Charged systems, isolated ion pairs, and systems containing K and Ca were removed from the SPICE dataset (the latter presented convergence problems). We randomly subsampled the AI2BMD dataset to extract 10\% of the available 2M conformations. AI2BMD conformations containing histidines where further enriched in all 3 His protonation states (HID, HIE and HIP). Single-point DFT calculations were computed at the PBE/GTH-TZV2P~\cite{perdew1996generalized,goedecker1996separable} level using PySCF~\cite{sun2018pyscf}. GTH-TZV2P sets effective core potentials on all elements, effectively only modeling valence electrons. DFT calculations were carried out using grid level 3 for integration, and results for training were saved on grid level 0. After removing non-converged systems, the resulting pretraining dataset contained approximately 450,000 structures. The final pretraining dataset was partitioned into 421,057 training, 15,001 validation, and 15,001 test structures.  System sizes span 2–350 atoms (median 27, mean 29.5, 95th-percentile 59 atoms).

The pretrained model was subsequently fine-tuned on an additional dataset of approximately 51,000 biomolecular fragments extracted from experimentally determined protein structures (median 169, mean 169.65, 95th-percentile 240 atoms, see below for fragment preparation steps). To maintain chemical diversity during adaptation, these systems were combined with a randomly sampled set of approximately 51,000 structures drawn from the pretraining datasets, resulting in a fine-tuning corpus of roughly 102,000 structures. Electron densities for the biomolecular fragments were computed using the same PBE/GTH-TZV2P protocol. The resulting dataset was partitioned into 79,998 training, 15,000 validation, and 20,571 test structures. The fine-tuning dataset was introduced to extend the size range of systems represented during training and improve transferability to the larger biomolecular structures considered throughout this work.

\subsubsection*{Protein fragment fine-tuning dataset} 
To improve transferability to larger biomolecular systems, we constructed a protein-fragment dataset from experimentally determined protein structures deposited in the Protein Data Bank~\cite{berman2000protein} (PDB). Candidate protein chains were identified from all PDB entries containing at least one protein polymer entity. Polypeptide entities were deduplicated by canonical amino-acid sequence and a single representative chain was retained for each unique sequence. 

For each selected chain, protein fragments were generated by randomly selecting central residues among the 20 standard amino acids. Fragments were defined by including all residues containing at least one atom within a fixed cutoff distance of $6\AA$ of any atom belonging to the central residue. Ligands, water molecules, and modified residues were excluded. To avoid fragmentation artifacts, isolated residues were expanded using neighboring residues along the protein sequence and contiguous peptide segments were identified using observed peptide-bond connectivity. Each segment was subsequently capped with acetyl (ACE) and N-methylamide (NME) groups at the N- and C-termini, respectively. 

Hydrogen atoms were added using PDBFixer/OpenMM at pH 7. To ensure reproducibility, capping groups were rebuilt from fixed idealized internal coordinates. Fragment charges were assigned directly from sequence composition, with Arg and Lys contributing +1, Asp and Glu contributing -1, and all other residues assigned neutral charge states. Histidine residues were treated as neutral. 

To preserve experimentally observed heavy-atom geometries while obtaining consistent hydrogen positions, all fragments were relaxed using GFN2-xTB~\cite{bannwarth2019gfn2},
with heavy atoms held fixed, through the Atomic Simulation Environment~\cite{hjorth2017atomic}. Hydrogen atoms were optimized using the BFGS algorithm with a force convergence threshold of 0.05 eV \AA$^{-1}$ and a maximum of 500 optimization steps. Implicit aqueous solvation~\cite{ehlert2021robust} (ALPB/GBSA) was employed during relaxation to stabilize charged groups and suppress artificial gas-phase proton-transfer events. Structures that failed to converge were discarded. To avoid overrepresentation of the idealized bond lengths and angles introduced by the hydrogen-relaxation procedure, additional off-equilibrium geometries were generated from each relaxed fragment. Perturbations consisted of three components: random rotations of terminal rotors (e.g. methyl, ammonium, hydroxyl, and thiol groups), isotropic Cartesian Gaussian noise applied to all atoms, and clipping of X--H bond-length distortions to remain within physically reasonable limits. Perturbed geometries were required to preserve the molecular bond graph, remain close to the input bonded geometry, and avoid introducing steric clashes. Structures failing these criteria were regenerated or discarded. Each accepted perturbed geometry was treated as an independent configuration and assigned its own electronic-structure reference data. 

The resulting dataset contains approximately 51,000 protein-derived fragments spanning substantially larger molecular sizes than those represented in the pretraining corpus and including both near-equilibrium and off-equilibrium conformations. For fine-tuning, these structures were combined with an equal number of randomly sampled configurations from the pretraining datasets, yielding a dataset of approximately 102,000 systems partitioned into 79,998 training, 15,000 validation, and 20,571 test structures.

\subsubsection*{All electron dataset} The RhoVER-AE model was trained on electron densities from OMol25 \cite{openmol25}, a public dataset of >100M molecular-conformer DFT single-point calculations computed at the $\omega$B97M-V/def2-TZVPD level with ORCA; def2-TZVPD places effective core potentials on heavy elements to account for relativistic effects, so the density is valence-only for those atoms (only iodine in our case). A $\sim$4M-calculation subset was released with full outputs: raw DFT results, electronic densities, wavefunctions, and molecular-orbital information. From these we use the converged SCF density matrix in the def2-TZVPD AO basis as the density reference.

From this density-released subset we retained the closed-shell (spin-restricted), charge-neutral configurations whose composition is limited to the 17 supported elements . As this work targets biomolecular systems, the retained data come from six in-distribution OMol25 subsets: biomolecules, ANI-2x, GEOM, OrbNet Denali, SPICE, and reactivity; the remaining subsets (metal complexes, electrolytes, ...) were excluded as largely out-of-distribution and/or containing unsupported elements. For each configuration the density and its gradient were evaluated with PySCF on a level-3 Becke grid and randomly subsampled to 10\% of the grid points. Each subset was split proportionally (90/5/5) into training/validation/test, giving 800,567 / 44,100 / 44,100 conformers; a further 256 grid points per conformer were drawn at each training step. System sizes span 2–350 atoms (median 37, mean 47.6, 95th-percentile 131 atoms).

\subsection*{Density quality metrics}

The primary fidelity metric is the normalized mean absolute error
\begin{equation}
\mathrm{NMAE} = \frac{\int w(\mathbf{r}) \, \bigl|\rho^{\mathrm{VER}}(\mathbf{r}) - \rho^{\mathrm{DFT}}(\mathbf{r})\bigr|\,\mathrm{d}\mathbf{r}}{\int w(\mathbf{r}) \, \rho^{\mathrm{DFT}}(\mathbf{r})\,\mathrm{d}\mathbf{r}},
\label{eq:nmae}
\end{equation}
evaluated on the same real-space grid used by the reference DFT calculations. The denominator
integrates to the total electron count, so $\mathrm{NMAE}$ has a clean
interpretation as the fraction of electron mass misplaced by the model.
Hirshfeld partial charges are calculated as
\begin{equation}
    q_A = Z_A - \int \frac{\rho_A^{0}(\mathbf r)}
{\sum_B \rho_B^{0}(\mathbf r)}\rho(\mathbf r)\,d\mathbf r,
\end{equation}
where $Z_A$ is the ionic (nuclear) charge of $A$ and $\rho_A^{0}$ the density of isolated atom $A$. Electrostatic properties are further assessed through dipole moments, computed directly from the predicted electron densities and nuclear positions, and restrained electrostatic potential~\cite{bayly1993well} (RESP) partial charges, obtained by fitting atom-centered charges to the molecular electrostatic potential derived from the predicted densities. 
The HOMO-LUMO gap is obtained from the eigenvalues of the Fock matrix, which is in turn 
constructed from the core Hamiltonian, a semilocal exchange-correlation contribution (PBE), 
and the the Coulomb matrix reconstructed through density fitting~\cite{dunlap2000robust,weigend2006accurate} (see Supplementary Information section~\ref{si:fock_init}). 
 Single-step DFT energies are evaluated using the predicted densities as initial guesses, without further SCF iterations.
The gap calculation is functional-dependent: for RhoVER-VE it is available directly from the
auxiliary Fock built on $\rho^{\mathrm{VER}}$ uses the same PBE
exchange--correlation potential as the reference; for RhoVER-AE the initial Fock
uses a PBE proxy, so the gap is calculations performs an additional iteration (one $\omega$B97M-V Fock build seeded by $\rho^{\mathrm{VER}}$). 

\subsection*{Virial energy calculations}
The total energy within a local pseudopotential approximation can be written as
\begin{equation}
E
=
T_s[\rho]
+
E_{\mathrm{es}}[\rho]
+
E_{\mathrm{xc}}[\rho]
+
\Delta E_{lpp}[\rho],
\end{equation}
where $T_s[\rho]$ is the noninteracting kinetic energy, $E_{\mathrm{es}}$ denotes the total electrostatic energy, $E_{\mathrm{xc}}[\rho]$ is the exchange-correlation energy, and 
$\Delta E_{lpp}[\rho]$ is the energy contribution from the local potential that yields the Kohn--Sham (KS) inversion of the nonlocal pseudopotential KS system onto a local KS system. 
The electrostatic energy (which includes the electron--electron Coulomb interaction, electron-ion interaction, and ion--ion interaction) is evaluated efficiently using the Gaussian-plane-wave (GPW) methods described by VandeVondele et al~\cite{vandevondele2005quickstep} employing GTH pseudpototentials~\cite{goedecker1996separable} and the RhoVER-VAL model. 
The exchange-correlation energy is evaluated with the PBE functional~\cite{perdew1996generalized} in PySCF~\cite{sun2018pyscf}. 
The $\Delta E_{lpp}[\rho]$ term is approximated using the pseudopotential form 
of by Rios-Vargas et al.~\cite{rios2026pseudopotentials} with an added gradient-correction 
scaling factor to better capture nonlocal behavior
\begin{equation}
    \Delta E_{lpp}[\rho, \nabla \rho] =  \sum_{I,k,l} a_{I,kl} \int  \rho (\mathbf r) \Delta r_I(\mathbf r)^k  \left( \frac{s}{s+1} \right)^l d \mathbf r.
\end{equation}
where $l = 0, 1$ and $s = |\nabla \rho|/(2k_F \rho)$, with $k_F = (3\pi^2\rho)^{1/3}$  the Fermi wavevector, is the reduced density gradient, 
$\Delta r_I(\mathbf r) = |\mathbf r - \mathbf R_I| - r_I^\text{cut}$, with $r_I^\text{cut}$ being a cutoff radius. 
The polynomial coefficients are chosen to enforce the cutoff $\Delta v_\text{lpp}(\mathbf r) = 0$ at $r_I = r_I^\text{cut}$ as well as smoothness at the cutoff radius and regularity at the atomic center, i.e., $d\Delta v_\text{lpp}/dr = 0$ are $r_I = r_I^\text{cut}$ and $r_I = 0$. 
As in ref.~\cite{rios2026pseudopotentials}, use a fifth-order expansion on $d$ which leaves six free parameters per element after constraint enforcement.
An additional, constant per-element parameter was introduced to set the 
total energy scale and facilitate simultaneous optimization to total and relative energies
(see Supplementary Information~\ref{si:pp_params}). 

The density functional for noninteracting kinetic energy  $T_s[\rho]$  is unkwnown. 
However, assuming that the density is close to the ground state we can use the molecular virial theorem to estimate this term from~\cite{levy1985hellmann,rodriguez2009virial}
\begin{equation}
    2T_s
=
\int \rho(\mathbf r)
\mathbf r\cdot\nabla_{\mathbf r}v_{KS}(\mathbf{r},\{\mathbf R\})
d\mathbf r,
\label{eq:virial_ts}
\end{equation}
where $v_{KS}$ is the Kohn--Sham potential (external, Hartree, and exchange-correlation). 
The pseudopotential parameters are then optimized by least squares minimization to reproduce 
energetic data of proteinogenic aminoacids as well as the virial theorem, so that the densities
are approximately stationary with respect to the effective potential. 
About 10\% of the AA dataset~\cite{ropo2016first}, selected randomly but ensuring 
representation of all aminoacids was used for the optimization. 
For efficiency, electrostatic terms are evaluated on a Cartesian grid (0.12 \AA spacing)
while other energy terms employ atom-centered grids (PySCF Becke grids level 3). 
Detailed equations for all of the energy terms, virial contributions expressed in ways that are amenable to efficient numerical computation, and pseudopotential parameters are provided in the Supplementary Materials Section~\ref{si:direct_energies}.

\subsection*{Peptide and protein evaluation set preparation} 
The peptide and small-protein evaluation datasets used in Section~4 were prepared using a workflow closely related to that employed for construction of the protein-fragment fine-tuning dataset. In contrast to the fine-tuning set, structures were retained as complete peptide or protein chains and were not fragmented prior to processing. 

Structures were obtained from the Protein Data Bank (PDB) and only the first structural model was retained. We kept the selected protein chains, the 20 standard amino acids, and any existing terminal caps (ACE, FOR, NME, NH$_2$, and NMA). Water molecules, ions, ligands, nucleic acids, modified residues, and unknown residues were removed. To ensure continuity of the peptide backbone, chains containing unresolved internal residues or peptide-bond discontinuities (consecutive residues separated by a C--N distance greater than 2.0 \AA) were excluded. All deposited hydrogens were removed. Missing heavy atoms were rebuilt, uncapped termini were capped with ACE and NME groups, and hydrogen atoms were added at pH 7 using PDBFixer/OpenMM.

Unlike the protein-fragment fine-tuning dataset, where capping groups could be anchored to experimentally observed neighboring residues, terminal caps for the evaluation systems were generated using idealized peptide geometry. Cap atoms and hydrogen atoms were subsequently relaxed using the Amber14 force field while restraining protein heavy atoms to their experimental coordinates. Structures failing geometric quality-control checks, including unrealistic bond lengths, bond angles, peptide planarity, or steric clashes, were discarded.

Final structures were optimized using GFN2-xTB through the Atomic Simulation Environment employing BFGS optimization with a force convergence threshold of 0.05 eV \AA$^{-1}$. In contrast to the fine-tuning fragments, which underwent hydrogen-only optimization in implicit solvent followed by stochastic geometric perturbations, the evaluation structures were retained as full-length systems and no perturbations were introduced. Structures that failed to converge were excluded. Reference electron densities for evaluation of the RhoVER-VE model were obtained from single-point PBE/GTH-TZV2P~\cite{perdew1996generalized,goedecker1996separable} calculations performed on the optimized structures, matching the electronic-structure protocol used throughout training. The resulting evaluation dataset contains 129 peptide and protein structures spanning 251 to 941 atoms (mean 523.1, median 478 atoms), substantially larger than the systems represented in the original pretraining datasets and therefore providing a stringent benchmark of RhoVER's transferability to full biomolecular structures.

\subsection*{Parallelization for Large Systems}

Because the density head is a strictly local function of the atomic environment,
the predicted density at a grid point depends only on atoms within a finite
receptive radius $R_{\mathrm{inf}} = (N_{\mathrm{mp}}+1)\,R_c$, where
$N_{\mathrm{mp}}$ is the number of message-passing layers and $R_c$ the graph
cutoff (here $N_{\mathrm{mp}}=2$ and $R_c = 10\,$Bohr, giving
$R_{\mathrm{inf}} = 30\,$Bohr $\approx 1.6\,$nm). This locality is what makes the
inference cost linear in system size, and we exploit it with a two-level spatial
decomposition that lets us evaluate the density of arbitrarily large systems on
finite hardware.

At the outer level the cell is partitioned into disjoint cuboid \textit{domains}.
Each domain gathers the atoms lying within $R_{\mathrm{inf}}$ of its grid points
(including periodic images) so its density is computed exactly, with
no cross-domain communication and no boundary approximation. The domains are
therefore fully independent units of work: they can be spread across GPUs and
nodes for throughput, or processed one after another on a single GPU when memory
is the binding constraint, trading wall-time for capacity. Workers claim domains
through lock files on a shared filesystem (no MPI), and completed domains are
skipped on restart, so a run is simultaneously parallelisable, serial-reducible,
and checkpointed.

At the inner level, the grid points of each domain are processed in small spatial
sub-chunks, and within a sub-chunk in batches of bounded size; each sub-chunk
rebuilds its graph from only the atoms within $R_{\mathrm{inf}}$ of its points.
This caps peak device memory independently of the total grid resolution --- which
is essential for the very fine grids demanded by large assemblies, where a
$\sim\!220\,$\AA{} cell at $0.3\,$\AA{} spacing already exceeds $4\times10^{8}$
grid points. The two levels thus decouple problem size from device memory along
both axes: atom count through independent domains, and grid resolution through
sub-chunking. We applied the same code path to systems of up to
$\sim\!10^{9}$ atoms.

\subsection*{Structure Refinement}\label{sec:methods_structure_refinement}

\subsection*{RhoVER as the density source in fragHAR}
Aspherical scattering factors were generated with the fragment-based Hirshfeld atom refinement (fragHAR) scheme, using RhoVER in place of the conventional DFT solver. The structure was divided into capped fragments following the fragHAR residue/conformer definition~\cite{bergmann2020fraghar, bergmann2026linear}. For each fragment the RhoVER network predicted the all-electron density on a real-space grid in a single forward pass, without a self-consistent-field (SCF) calculation. Cap contributions were removed and the central fragment was renormalized to its integer electron count. This renormalization is needed because RhoVER has no charge embedding, so the net charge of a fragment enters only through the electron count it is scaled to. A refinement also fits a single overall scale factor to the data. That factor cannot absorb an electron deficit that differs from fragment to fragment, and such a deficit would change the relative scattering power of the residues. The per-fragment densities were combined and Hirshfeld-partitioned into atomic scattering factors and written as an external table (\texttt{.tsc}). The table was supplied to NoSpherA2 within Olex2 with form-factor recalculation disabled (\texttt{Calculate=False})~\cite{kleemiss2021accurate, dolomanov2009olex2}; Olex2 applied the atomic displacement parameters and occupancies from the SHELX model and performed $F^2$ least-squares refinement. For electron-diffraction data the scattering was converted to the electron form through the Mott--Bethe relation. For crambin, the RhoVER table was computed once and held fixed across the least-squares cycles. For the oligopeptides and 6KJ1, the outer loop was used, in which the density is regenerated on the updated geometry after each macrocycle, and the asymmetric unit was predicted whole, without fragmentation. RhoVER-AE was trained on $\omega$B97M-V/def2-TZVPD densities, and the fragHAR tables used for comparison were computed with r2SCAN/cc-pVTZ~\cite{bergmann2026linear}. Differences between the two therefore include the difference in functional and basis set. Supplementary Information section~\ref{si:samelevel} compares the two methods at the same level of theory.

\subsection*{Crambin refinement}
Crambin (PDB: 1EJG) diffracts to $0.54$\,\AA~\cite{jelsch2000accurate} and contains 843 atoms in 46 residues. Three refinements were run in Olex2 against the same structure factors and with the same restraints, with NoSpherA2 reading the external table for the two aspherical models. Refinement (i), IAM, was the published refinement re-calculated for one least-squares cycle with the archived independent-atom weighting (\texttt{WGHT 0.126786 0}) and solvent-mask files, with hydrogens riding at the standard X-ray distances. Refinement (ii), fragHAR, was the published refinement re-calculated for one cycle with the archived ORCA/NoSpherA2 table (\texttt{1ejg.tscb}), weighting (\texttt{WGHT 0.107111 0}) and solvent mask. In this refinement the X--H distances were set to neutron values, and 77 of them, in 55 riding groups, were refined. Refinement (iii), RhoVER, was started from the IAM coordinates and refined for ten least-squares cycles with the all-electron RhoVER table. It used the fragHAR weighting (\texttt{WGHT 0.107111 0}) and the fragHAR solvent mask (radius/shrink $1.1/1.1$) without recomputing the mask, and every X--H distance was held at its neutron value. The RhoVER table was computed once, on the geometry of the archived fragHAR model, and held fixed. The reported metrics are $R_1$ over the $I\ge2\sigma$ reflections [$R_1(\mathrm{gt})$], $R_1$ over all data [$R_1(\mathrm{all})$], $wR_2$, and the goodness-of-fit (GooF). Refinements (ii) and (iii) therefore share the weighting and the solvent mask and differ in the scattering table, the number of least-squares cycles and the 77 X--H distances that only fragHAR refines. Refinement (i) keeps the weighting and mask of the published IAM refinement. Three controls were run. First, refinement (iii) was repeated from the same instruction file with the archived fragHAR table. This common protocol keeps the weighting, the solvent mask, the hydrogen constraints and the ten least-squares cycles of refinement (iii), so the two refinements differ only in the scattering table. Second, the RhoVER table was predicted at the IAM geometry, with X--H at the neutron distances, and refinement (iii) was repeated with it. Third, $5\,\%$ of the reflections ($5\,620$ of $112\,233$, drawn at random within 20 resolution shells of equal population) were removed, each refinement was repeated for ten least-squares cycles against the remaining reflections, and $R_1$ was evaluated on the removed reflections with the model held fixed. To compare hydrogen positions with a room-temperature neutron structure of crambin (PDB: 4FC1)~\cite{chen2012direct}, the 48 polar hydrogens of the fully ordered residues were released under the common protocol with riding displacement parameters, once with X--H restrained to the neutron distance (standard deviation $0.02$\,\AA) and once without a distance restraint, for the IAM, the archived fragHAR table and RhoVER. The RhoVER table was re-predicted on the refined geometry for five macrocycles. Fig.~\ref{fig:refinement}d is calculated on the model from the RhoVER refinement under the common protocol with riding hydrogen displacement parameters. Structure factors of this model were computed with the IAM, fragHAR and RhoVER scattering factors in a single least-squares cycle with parameter shifts suppressed and were placed on a common scale, so the three maps have the same coordinates, displacement parameters and scale. For the fragHAR density of this figure, the Kohn--Sham density of the 65 capped fragments was recalculated at the geometry of this model at the level of theory of the fragHAR study (r2SCAN/cc-pVTZ, computed with GPU4PySCF) and converted into atomic scattering factors by the procedure used for the RhoVER density. The archived fragHAR table differs from this density at the 77 hydrogens whose distances were refined in the fragHAR study (Supplementary Information).

\subsection*{Oligopeptide refinements}
Gly-Ala (GA), Ala-His-Ala (AHA) and the cyclic hexapeptide Ala$_4$-Pro$_2$ (A4P2) were refined from published high-resolution data~\cite{capelli2014hirshfeld,grabowsky2009transferability,dittrich2002reproducability}. For these systems full HAR is affordable and was used as the quantum-mechanical reference. The IAM, HAR and fragHAR refinements, the last with its hydrogen-bond-extended variants (fragHAR-HB, fragHAR-mHB), are those of the published study~\cite{bergmann2026linear}. The RhoVER refinement of each system was started from the HAR-refined model and used the HAR instruction file, with the same refined parameters, restraints and weighting as HAR. Prediction and ten least-squares cycles were repeated for five macrocycles. Agreement with HAR was measured by $R_1(\mathrm{gt})$, the RMS deviation of X--H bond lengths from the HAR values, and the residual-density metric $e_\mathrm{gross}$ per atom. To separate the effect of the scattering model from that of the coordinates, the IAM, a whole-molecule r2SCAN/cc-pVTZ density recomputed at the fragHAR level of theory, and RhoVER were also evaluated on a single fixed model, the HAR-refined geometry and displacement parameters. The $mF_\mathrm{o}-DF_\mathrm{c}$ residual of each was sampled at the midpoints of the heavy-atom covalent bonds.

\subsection*{6KJ1 refinement}
6KJ1 is the FUS low-complexity SYSGYS hexapeptide, determined by 200\,kV microcrystal electron diffraction at $0.65$\,\AA{} (space group $P2_1$, 88 atoms)~\cite{zhou2019programming}. Three hydrogen treatments were compared, all with X--H distances restrained to neutron values. In the treatment used for the results reported, the Tyr38 hydroxyl proton alone was released, with its O--H distance restrained (DFIX) and its C--O--H angle and torsion free, and every other hydrogen was generated from the heavy-atom geometry. In the riding model, the treatment used for crambin, the Tyr38 hydroxyl proton was also generated from the heavy-atom geometry (as a rotating --OH, AFIX~83). In the third, all hydrogens were released under distance restraints and angular 1,3-distance restraints. Releasing hydrogens under distance restraints alone, with nothing restraining their angular positions was not used for any geometric conclusion. The $R_1$ margin of RhoVER over the IAM is reproduced under all three treatments. The RhoVER and DFT refinements were run for ten rounds of ten least-squares cycles, with the scattering table regenerated on the updated geometry after each round. $R_1$ and the hydrogen-bond geometry did not change after the third round. A refinement against the converged Kohn--Sham density of the asymmetric unit ($\omega$B97M-V/def2-TZVPD, the level of theory of the RhoVER-AE training data) went through the same partitioning, Mott--Bethe conversion and refinement. For cross-validation the reflections were divided into 20 sets of equal size spread evenly over resolution; each set in turn was left out of the refinement, and $R_1$ was evaluated on it with the refined model held fixed. The reference refinement (AQuaRef) was obtained with \texttt{qr.refine} using AIMNet2 QM restraints~\cite{zubatyuk2025aquaref}. Difference ($mF_\mathrm{o}-DF_\mathrm{c}$) and $2mF_\mathrm{o}-DF_\mathrm{c}$ maps were computed for each refined model with spherical electron scattering factors and scaled to zero mean and unit variance. Residual features were counted as connected regions beyond $\pm3\sigma$, once per molecule.

\subsection*{Cryo-EM: apoferritin and the three-fold channel site}
Because a cryo-EM map shows the electrostatic potential, the RhoVER-AE densities were converted to potentials by solving Poisson's equation in reciprocal space, with the nuclear charges represented by analytic structure factors that have the same displacement parameters as the electrons. Applied to the IAM electron density, this conversion reproduces the IAM potential computed from tabulated electron scattering factors with a correlation of $0.9985$. All densities were predicted with RhoVER-AE and used as predicted. The test case was the $1.19$\,\AA{} single-particle map of mouse heavy-chain apoferritin (EMD-35984, PDB:~8J5A)~\cite{maki2023measurement}, reconstructed with octahedral symmetry imposed. The three-fold channel was represented by a capped 204-atom cluster (formal charge $-6$; three copies each of Asp131, Glu134, Thr135 and water HOH404). The cluster contains every residue and water with a non-hydrogen atom within $6.5$\,\AA{} of the point on the three-fold axis $49.0$\,\AA{} from the particle center, and chain breaks were capped with acetyl and N-methyl groups built from the neighboring residues. Atomic coordinates were not refined. Each model potential was fitted to the mean of the two half maps over the full $100$--$1.19$\,\AA{} band, without truncation, by one scale, one offset and one global $B$ factor over the voxels within $3.0$\,\AA{} of the cluster's non-cap atoms. Residuals, experiment minus fitted model, were averaged over the voxels within $1.0$\,\AA{} of the site and converted to volts with the fitted scale. Their noise was taken from the same average on half the difference of the two half maps along the axis. The unmodeled feature on the three-fold axis was modeled as a single water, Na$^{+}$ or H$_3$O$^{+}$ of unit occupancy ($B=40$\,\AA$^{2}$) on the axis at $50.75$\,\AA{} from the particle center, the on-axis maximum of the deposited map at full resolution. At this position the water or hydronium oxygen or the Na$^{+}$ is $2.51$\,\AA{} from the O$\varepsilon$1 and $3.69$\,\AA{} from the O$\varepsilon$2 atom of each of the three Glu134. The two water hydrogens point at two of the three O$\varepsilon$1 atoms (one of three equivalent orientations; H$\cdots$O $1.57$\,\AA), and the three hydronium hydrogens point at all three (H$\cdots$O $1.49$\,\AA). The density was predicted again with each candidate in place and the fit repeated. A candidate was taken to account for the feature if it removed $75$--$125\,\%$ of the site residual. The IAM potential of the deposited model was computed with tabulated electron scattering factors and treated identically; in a second, ionic IAM each carboxylate oxygen of the three Glu134 carried the O$^{-}$ scattering factor at half weight and the Na$^{+}$ its ionic scattering factor. For the whole particle, the density of the asymmetric unit was predicted with RhoVER-AE in shards with uncapped context, and an IAM potential was computed from the same single-conformer protonated model for comparison. The extent of the on-axis feature was measured along the three-fold axis and across it in the whole-particle residual filtered to $5$--$1.19$\,\AA, after the second deposited conformer of Cys130 (occupancy $0.5$) had been added to the model as an IAM term. The site metrics are given in Supplementary Table~\ref{tab:cryoem_site_metrics}.

\subsection*{Large-Scale Electron-Density Inference and Local Electrostatics}

Large-scale electron-density inference used the local RhoVER architecture to
partition the evaluation domain without global electronic-structure
optimization. We analyzed complete and solvated HK97 virions and explicitly
solvated HIV-1 capsid-NPC assemblies containing
510,532,240 and 1,000,000,000 atoms. Details of system construction, solvent
composition, and structural preparation are provided in the Supplementary Section I.

For the capsid--NPC production model, two atomic message-passing layers and
an 8-Bohr graph cutoff yield a maximum atomic influence radius of 24 Bohr
(approximately 12.7~\AA{}) from each density-evaluation point. The Cartesian
grid was partitioned into independent spatial domains, each augmented with
an atomic halo encompassing this receptive radius. Within each domain,
density-evaluation points were subdivided into spatial sub-chunks and bounded
inference batches to limit GPU memory use. The 10-\AA{} sub-chunk dimension
was a tiling parameter, not the graph cutoff. Distributed workers processed
independent domains, while completed outputs were retained and reused when
interrupted jobs resumed. The 510-million- and billion-atom systems occupied
cubic domains of approximately 1,730 and 2,176.6~\AA{}, respectively. At a
nominal grid spacing of 0.30~\AA{}, these domains corresponded to
$5767^{3}$ and $7255^{3}$ Cartesian sampling points, respectively; each
calculation was partitioned into 256 spatial-domain outputs. The
510-million-atom production stage employed 16 NVIDIA H100 GPUs. Its recorded
production and completion allocations totaled 126,700~s (approximately
35.2~h), a sum of allocation times rather than uninterrupted end-to-end wall
time. Additional execution details are reported in the Supplementary
Information. Whole-system inference at these scales demonstrates
computational reach but does not constitute an independent full-assembly
DFT-accuracy validation.

For localized electrostatic characterization, an Arg18-lined capsid hexamer
was registered to the approximately 510-million-atom assembly. We combined
the predicted valence-electron density and the corresponding GTH ionic
pseudocharge distribution within the same pseudopotential representation,
and reconstructed the Coulomb potential using an open-boundary formulation
for the truncated, potentially non-neutral domain. The principal calculation
used a 150-\AA{} reconstruction domain sampled at approximately
0.30~\AA{} spacing. Potential values were mapped onto the registered
hexamer surface, and area-weighted averages were calculated over the
Arg18-facing and neighboring reference surfaces.

\subsection*{Electronic-Structure References and NCI Analysis}

NCI analysis was performed on two fixed-geometry models of the HIV-1 capsid: a capped 442-atom ligand-free binding pocket and a 538-atom protein–ligand complex constructed using the experimentally determined binding pose of lenacapavir (PDB ID: 6VKV). Both systems were treated as
closed-shell singlets with a total charge of $+3$. Reference
valence-electron densities were calculated using PySCF
at the PBE/GTH-TZV2P level with GTH-PBE pseudopotentials
and compared with RhoVER-VE predictions and a
valence- and charge-matched promolecular representation
constructed from atom-centered valence densities.
The three representations were evaluated using identical atomic
coordinates. The final NCI fields were sampled on Cartesian grids
with a spacing of 0.10~\AA{}. Density gradients and Hessians were
obtained analytically for PBE and promolecular densities and through
automatic differentiation for RhoVER. Additional grid-based
finite-difference calculations were performed for PBE and RhoVER
to assess the numerical consistency of the density derivatives
and their associated NCI descriptors. Details of the derivative
validation and grid-resolution sensitivity analyses are provided
in Supplementary Section~\ref{sec:si_nci}.

The NCI analysis was based on the reduced density
gradient,
$s=|\nabla\rho|/[2(3\pi^2)^{1/3}\rho^{4/3}]$,
and the signed-density descriptor
$x=\operatorname{sign}(\lambda_2)\rho$, where
$\lambda_2$ is the intermediate eigenvalue of the
electron-density Hessian. Attractive, van der Waals-like,
and repulsive regions were distinguished using
signed-density boundaries of $\pm   0.02$~$e\,\mathrm{bohr}^{-3}$.
Their integrated electron populations,
$Q_A$, $Q_{vW}$, and $Q_R$, were calculated by
integrating the electron density over the corresponding
accepted voxels with $s<1$, using each density
representation's own spatial support. 
Three-dimensional NCI representations were generated
using an RDG isosurface of $s=0.5$, colored by
$\operatorname{sign}(\lambda_2)\rho$ over
$\pm 0.02$~$e\,\mathrm{bohr}^{-3}$.
Additional ligand-free pocket results, numerical
derivative verification, and grid-resolution comparisons
are provided in Supplementary Section~\ref{sec:si_nci}.

\subsection*{Data Availability}
Crambin (PDB 1EJG) and apoferritin (EMD-35984, PDB 8J5A) are available from the PDB and EMDB. The QM9, SPICE, AI2BMD and OMol25 datasets are available from their original sources. The PBE training densities generated in this work will be made available on publication.

\clearpage

\onecolumn
\beginsupplement

\stepcounter{section} 
\renewcommand{\thesubsection}{\Alph{subsection}}
\phantomsection\addcontentsline{toc}{section}{Supplementary Information} 
{\titleformat{name=\section,numberless}{\normalfont\LARGE\filcenter}{}{0em}{#1}
\section*{Supplementary Information}}
\vspace{2cm}

\begin{center}
    \large Contents\vspace{1cm}
\end{center}
\startcontents
\printcontents{ }{1}{}
\clearpage

\subsection{Training data and accuracy benchmarks}\label{si:training_data}
\begin{figure*}[h!]
\centering
\includegraphics[width=\textwidth]{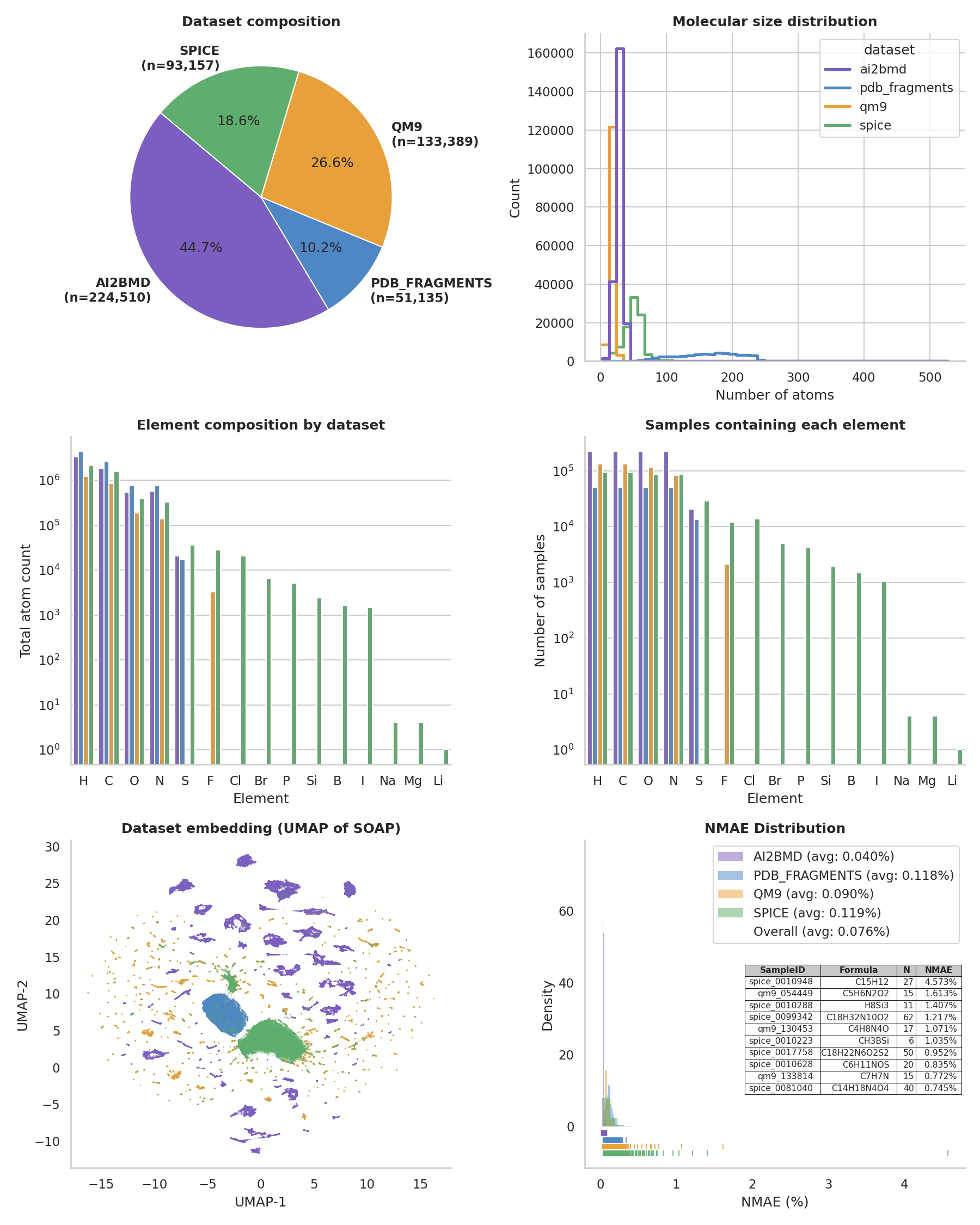}
\caption{a) Dataset composition of the PBE dataset. b) System size distribution in atoms c) Dataset manifold of the 3 combined sub-datasets. d) Element composition by number of atoms. e) Element composition by number of system. f) NMAE distribution by sub-dataset and outlier highlight of systems with overall highest errors.}
\label{fig:pba_dataset_composition}
\end{figure*}

The valence-electron model RhoVER-VE was trained on PBE densities of the combined QM9, SPICE and AI2BMD datasets (390,770 systems after removing non-converged calculations; Methods). Supplementary Fig.~\ref{fig:pba_dataset_composition} summarizes the composition of this PBE dataset, its system-size and element distributions, and the NMAE distribution of each sub-dataset, with the systems of highest error highlighted. The corresponding test-set NMAE values are 0.057\% for QM9, 0.024\% for AI2BMD, 0.097\% for SPICE and 0.051\% for the combined set.

\begin{figure*}[h!]
\centering
\includegraphics[width=\textwidth]{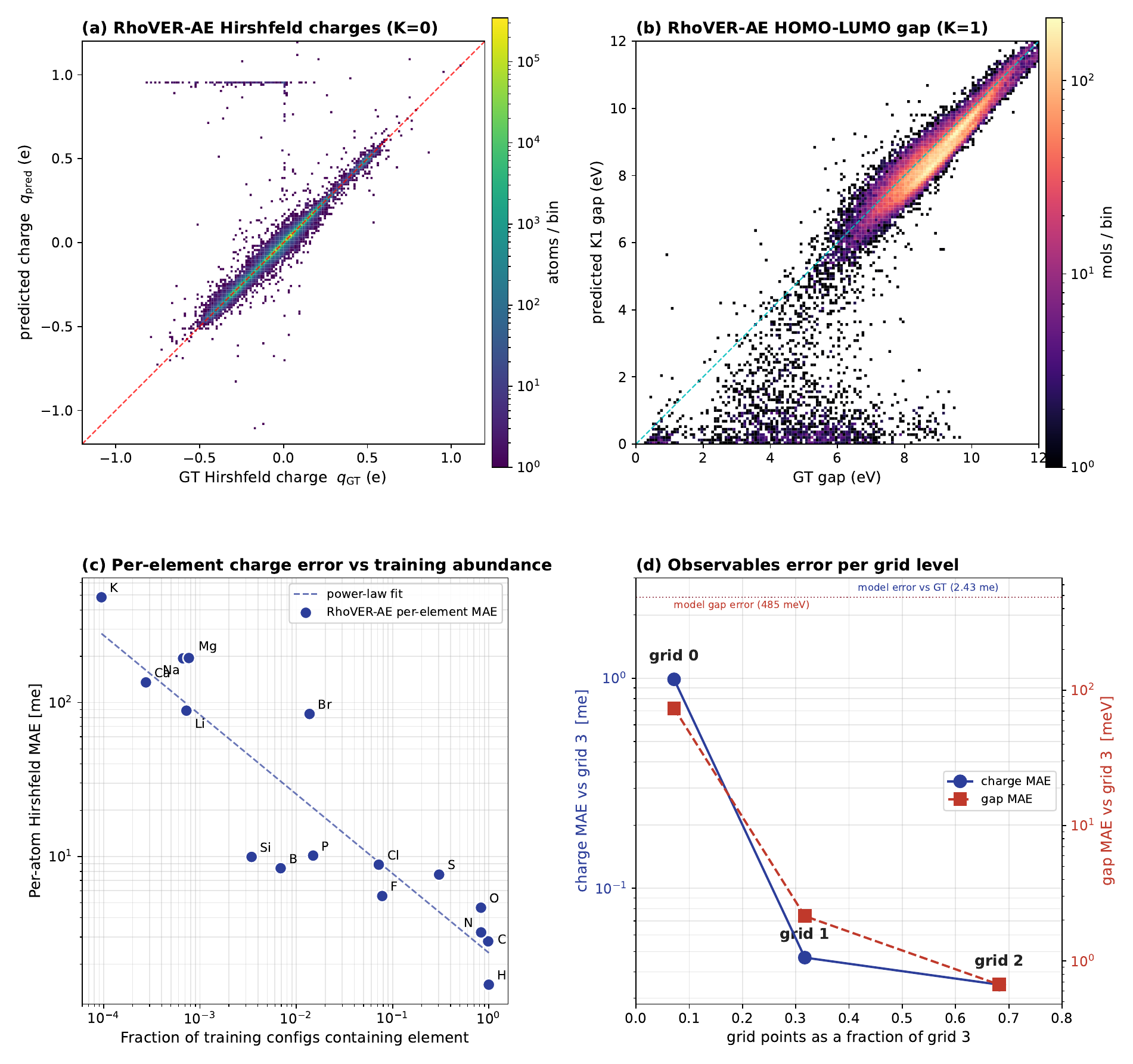}
\caption{All-electron (RhoVER-AE) evaluation and grid analysis.
(a) Per-atom Hirshfeld charge parity ($K{=}0$) against the ground-truth Hirshfeld
charges from the natural-orbital density, over all $2.1\times10^6$ atoms of the
$44{,}100$-structure test set. (b) Per-molecule HOMO--LUMO gap parity ($K{=}1$)
against the OMol reference. (c) Per-element Hirshfeld charge MAE vs.\ training-set
abundance (log--log), showing a power-law decay of error with element frequency.
(d) Observable error (charge, gap) vs.\ integration-grid coarseness, expressed as
grid points relative to the dense reference grid (grid 3); grid 1 reproduces the
grid-3 observables at roughly one third of the points, and even grid 0 preserves
the charges. All errors are referenced to the grid-3 result on the same molecule.}
\label{fig:rhover_AE_accuracy}
\end{figure*}

The all-electron model RhoVER-AE was trained on $\omega$B97M-V densities from OMol25 (800,567 training, 44,100 validation and 44,100 test conformers; Methods) and reaches a test-set NMAE of 0.35\%. Supplementary Fig.~\ref{fig:rhover_AE_accuracy} shows its accuracy on the test set for Hirshfeld charges ($K{=}0$) and HOMO-LUMO gaps ($K{=}1$), the decrease of the per-element charge error with training-set abundance, and the sensitivity of both observables to the integration grid.

\subsection{Warm-starting SCF with \texorpdfstring{$\rho^{\mathrm{RhoVER}}$}{rho\textasciicircum RhoVER}}\label{si:warm_up}
Warm-starting the SCF with $\rho^{\mathrm{RhoVER}}$ saves a median of $4$ iterations
for RhoVER-VE and $1$ for RhoVER-AE: standard solvers converge on a
density-matrix criterion reached within a few iterations of any reasonable guess,
so the headroom is small once SCF is run to convergence. The more useful payoff of
an accurate $\rho^{\mathrm{RhoVER}}$ is direct access to observables at zero
($K{=}0$) or one ($K{=}1$) Fock build, which we benchmark on Hirshfeld partial
charges and the HOMO--LUMO gap (Supplementary Table~\ref{tab:downstream}).

\begin{table}[H]
\centering
\caption{Downstream-observable MAE on the held-out test sets. Hirshfeld charges
are per atom; gaps are per molecule.}
\label{tab:downstream}
\begin{tabular}{llcc}
\toprule
Model & Observable & RhoVER init & MINAO init \\
\midrule
RhoVER-VE & Hirshfeld $q$   & 0.68\,me    & 98.09\,me \\
RhoVER-VE & HOMO--LUMO gap  & 86.8\,meV & 782.08\,meV\\
RhoVER-AE  & Hirshfeld $q$   & 2.43\,me  & 76\,me \\
RhoVER-AE  & HOMO--LUMO gap  & 485\,meV  & 3{,}775\,meV \\
\bottomrule
\end{tabular}
\end{table}

\subsection{Fock Matrix Initialization from Real-Space Density}\label{si:fock_init}

Most SCF program packages work in Hilbert space rather than real space. 
Initial guesses for PySCF~\cite{sun2018pyscf} calculations require either a Fock matrix to determine the orbitals from diagonalization, or a reduced one-particle density matrix from which to build the Fock matrix. 
The real-space density $\rho(\mathbf{r})$ contains only the diagonal of the one-particle density matrix in the position representation. Thus, the mapping from $\rho(\mathbf{r})$ to the density matrix (or the Fock matrix by extension) is, in general, 
not a one-to-one mapping. We describe here the procedure we employ to initialize the Fock matrix from $\rho(\mathbf{r})$ defined on arbitrary grids. 

Our initial Fock matrix guess can be written as
\begin{equation}
    F^{(0)}
=
h_{\mathrm{core}}
+
J[\rho]
+
V_{\mathrm{xc}}[\rho].
\end{equation}
where $h_\mathrm{core}$ is the core Hamiltonian, 
$J$ is the Coulomb matrix and $V_{\mathrm{xc}}$ the exchange-correlation potential matrix. 
We employ a semilocal exchange and correlation functional (PBE~\cite{perdew1996generalized}), so that $F^{(0)}$ can be determined fully from $\rho(\mathbf{r})$:
$h_\mathrm{core}$ is fixed by the molecular geometry, $V_{\mathrm{xc}}$ depends only on the  density (and gradients) and can be evaluated using standard libraries (in our case, the LibXC~\cite{lehtola2018recent} library through PySCF~\cite{sun2018pyscf}), and the 
elements of $J$ in the atomic orbital basis $\{\phi_\mu\}$ are
\begin{equation}
    J_{\mu\nu}
=
 \iint 
\frac{
\phi_\mu^*(\mathbf r) \phi_\nu(\mathbf r)
\rho(\mathbf r')
}{
|\mathbf r-\mathbf r'|}
\,d\mathbf r\,d\mathbf r'.
\label{eq:J_matrix}
\end{equation}
 However, numerical evaluation of eq.~\ref{eq:J_matrix} is not feasible in practice due to computational inefficiency and pathological behavior arising from the Coulomb singularity. 
 We therefore first represent the numerical density in an auxiliary Gaussian basis ${\chi_P}(\mathbf r)$,
 \begin{equation}
     \rho(\mathbf r)
\approx
\tilde\rho(\mathbf r)
=
\sum_P c_P\chi_P(\mathbf r).
 \end{equation}
The coefficients are determined by a weighted least-squares fit on the original real-space grid,
\begin{equation}
    \min_{\{c_P\}}
\sum_g w_g
\left[
\rho(\mathbf r_g)
-
\sum_P c_P\chi_P(\mathbf r_g)
\right]^2,
\end{equation}
with $w_g$ as the quadrature weights. 
The corresponding normal equations are
\begin{equation}
    \sum_Q
(A^\mathrm{T}WA)_{PQ}c_Q
=
(A^\mathrm{T}W\rho)_P,
\end{equation}
where
$
A_{gP}=\chi_P(\mathbf r_g)$ and
$
W_{gg'}=w_g\delta_{gg'}.
$
This procedure is analogous to the density-fitting~\cite{dunlap2000robust} (also known as resolution of identity) method for approximating four-index, two-electron repulsion integrals in SCF calculations (note, however, that the metric is different from the standard Coulomb metric of traditional density fitting; we use a direct density metric to avoid numerical Coulomb integrals). We thus employ the existing optimized auxilliary basis sets of 
Weigend~\cite{weigend2006accurate} (def2-universal-jfit in PySCF) for this purpose.

\begin{figure}
    \centering
    \includegraphics[width=0.9\linewidth]{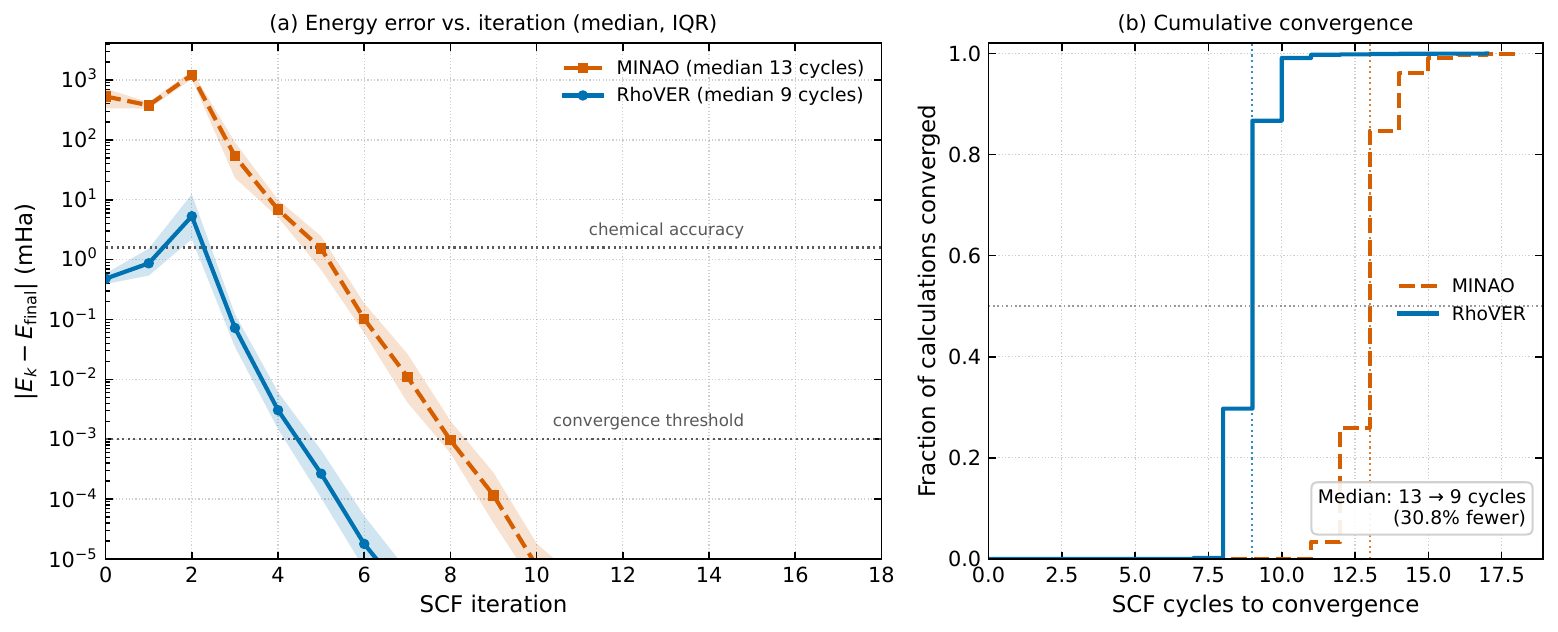}
    \caption{SCF convergence acceleration using RhoVER densities as an initial guess compared to MINAO guess for the QM9 dataset.}
    \label{fig:scf_acceleration}
\end{figure}

The Coulomb matrix then evaluated using standard three-center electron-repulsion integrals,
\begin{equation}
    J_{\mu\nu}
\approx
\sum_P c_P(\mu\nu|P),
\end{equation}
with
\begin{equation}
    (\mu\nu|P)
=
\iint
\frac{
\phi_\mu(\mathbf r)
\phi_\nu(\mathbf r)
\chi_P(\mathbf r')
}{
|\mathbf r-\mathbf r'|}
\,d\mathbf r\,d\mathbf r'.
\end{equation}
Thus, the original arbitrary real-space grid is used to determine the density-fitting coefficients, while the Coulomb matrix elements are evaluated analytically using well-conditioned, established Gaussian integral machinery in SCF packages. Figure~\ref{fig:scf_acceleration} shows the SCF convergence acceleration achieved by 
this density fitting method using RhoVER densities compared to the default MINAO guess in PySCF. 

\subsection{Direct Calculation of Ground-State Energies from RhoVER Densities and the Virial Theorem}\label{si:direct_energies}

As we have mentioned earlier,
 we employ two complementary density models designed for different applications. The all-electron model (RhoVER-AE) predicts the full electron density, calculated with an hybrid functional ($\omega$B97M-V), and is primarily intended for applications requiring near-nuclear charge distributions, such as X-ray crystallographic refinement. A second model 
 (RhoVER-VE) predicts densities calculated with norm-conserving pseudopotentials and a semilocal functional (PBE), which are used for total energy calculations directly from the density.
The use of pseudodensities substantially facilitates the evaluation of electrostatic interactions: 
since the pseudocharge density is smooth throughout space and does not contain the nuclear cusps present in all-electron densities, it can be accurately represented on relatively coarse uniform grids. This enables efficient Fourier-transform-based evaluation of the electrostatic energy terms with $\mathcal{O}(N\log N)$ scaling. The use of a semilocal functional allows for efficient computation of the exchange energy on a grid, avoiding the use of orbitals and $\mathcal{O}(N^4)$ Hartree--Fock hybrid exchange integrals. 

The total energy within the pseudopotential formalism can be written as
\begin{equation}
E
=
T_s[\rho]
+
E_{\mathrm{es}}[\rho]
+
E_{\mathrm{xc}}[\rho]
+
E_{\mathrm{nl}}[\Phi_{KS}],
\label{eq:Etot}
\end{equation}
where $T_s[\rho]$ is the noninteracting kinetic energy, $E_{\mathrm{es}}$ denotes the total electrostatic energy, $E_{\mathrm{xc}}[\rho]$ is the exchange-correlation energy, and $E_{\mathrm{nl}}[\Phi_{KS}]$ is a nonlocal pseudopotential contribution (with $|\Phi_{KS}\rangle$ being the Kohn--Sham determinant), which accounts for the angular-momentum dependence of core electrons and is essential for achieving transferable pseudopotentials. 
The electrostatic energy includes the electron--electron Coulomb interaction, electron-ion interaction, and ion--ion interaction. For a semilocal exchange-correlation functional that depends only on the density and its gradients,  evaluation of $E_{\mathrm{xc}}[\rho]$ is straightforward by numerical integration. In contrast, neither the noninteracting kinetic energy nor the nonlocal pseudopotential contribution are known explicit functionals of the electron density, and their accurate evaluation remains a challenge for orbital-free electronic structure methods. We show here how to address these challenges using RhoVER densities and the general form of the molecular virial theorem to calculate total energies with linearly scaling cost.  

\subsubsection{Electrostatic Energy}
The electrostatic terms constitute the bulk of the energy and are evaluated efficiently by adapting the Gaussian-plane-wave (GPW) methods described by VandeVondele et al~\cite{vandevondele2005quickstep} and popularized in the CP2K program package~\cite{kuhne2020cp2k}. This formulation employs Goedecker, Teter, and Hutter (GTH) 
pseudopotentials~\cite{goedecker1996separable,hartwigsen1998relativistic} that can be partitioned into long- and short-range contribtutions
\begin{equation}
V_{\mathrm{loc}}(\mathbf r)
= \sum_I 
\underbrace{
-\frac{Z_I}{r_I}
\operatorname{erf}
\left(
\alpha_I r_I
\right)
}_{V_I^{\mathrm{LR}}(r)}
+
\sum_I 
\underbrace{
e^{-\alpha_I^2 r_I^2}
\sum_{k=1}^{4}
C_{k,I}
\left(
\sqrt{2} \alpha_I r_I
\right)^{2(k-1)}
}_{V_I^{\mathrm{SR}}(r)},
\end{equation}
where $r_I = |\mathbf r - \mathbf R_I |$, and $\alpha_I = 1/(\sqrt{2}r_\text{loc}^\text{PP})$ and $C_{k,I}$ are pseudopotential parameters.
The ionic cores are represented by smooth Gaussian charge distributions designed such that the corresponding potential of the Gaussian
charge distribution cancels exactly the long-range term of the (local part of the) pseudopotential
\begin{equation}
\rho_{\mathrm{ion}}(\mathbf r) = \sum_I \alpha_I^3 Z_I \pi^{-3/2} \exp \left[-\alpha_I^2 (\mathbf r - \mathbf R_I )^2 \right]. 
\end{equation}
The total charge density is then
$\rho_{\mathrm{tot}}(\mathbf r)
=
\rho_{\mathrm{ion}}(\mathbf r)
-
\rho(\mathbf r)$,
where $\rho(\mathbf r)$ is the (pseudo)electron density. The total Hartree potential
is obtained by solving Poisson's equation for the total charge density on a uniform real-space grid using fast Fourier transforms,
$
\nabla^2 V_{\mathrm H}^\text{tot}(\mathbf r)
=
-4\pi \rho_{\mathrm{tot}}(\mathbf r)$. The total electrostatic energy is thus
\begin{equation}
E_{\mathrm{es}}
= \int V_\text{loc}^\text{SR}(\mathbf r) \rho(\mathbf r) d\mathbf r +
\frac12
\int
\rho_{\mathrm{tot}}(\mathbf r)
V_{\mathrm H}^\text{tot}(\mathbf r)
\,d\mathbf r
-
E_{\mathrm{self}}
+
E_{\mathrm{overlap}},
\end{equation}
where the ion self-interaction and Gaussian overlap corrections are
\begin{equation}
    E_\text{self} = \sum_I \frac{\alpha_I}{\sqrt2\pi} Z_I^2,
\end{equation}
\begin{equation}
    E_\text{overlap} =  \sum_{I > J} \frac{Z_I Z_J}{|\mathbf R_I - \mathbf R_J|} 
    \text{erfc} \left( \alpha_{IJ} |\mathbf R_I - \mathbf R_J| \right),
\end{equation}
with $\alpha_{IJ} = \alpha_I \alpha_J \left(\alpha_I^2 + \alpha_J^2 \right)^{-1/2}$.

\subsubsection{Exchange-Correlation Energy}
The exchange-correlation energy is evaluated directly from the density using a semilocal exchange-correlation approximation
\begin{equation}
E_{\mathrm{xc}}[\rho]
=
\int
\rho(\mathbf r)\,
\varepsilon_{\mathrm{xc}}
\left(
\rho(\mathbf r),
|\nabla \rho(\mathbf r)|
\right)
\,d\mathbf r,
\end{equation}
Density gradients are calculated analytically through automatic differentiation of the neural network with respect to the spatial coordinates, avoiding finite-difference approximations. 
The exchange-correlation energy density $\varepsilon_{\mathrm{xc}}$ was evaluated using the PBE~\cite{perdew1996generalized} functional as implemented in the LibXC~\cite{lehtola2018recent} library through PySCF~\cite{sun2018pyscf}.

\subsubsection{Nonlocal Pseudopotential Energy Contributions}
To evaluate the nonlocal pseudopotential energy contributions, we employ the approach of Rios-Vargas et al.~\cite{rios2026pseudopotentials} based on approximating $\Delta v_\text{lpp}(\mathbf r)$, the potential that yields the Kohn--Sham (KS)
inversion of the nonlocal pseudopotential KS system onto a local KS system. 
The nonlocal pseudopotential energy contribution is thus
\begin{equation}
    E_\text{nl} [\rho] = \int \Delta v_\text{lpp}(\mathbf r) \rho (\mathbf r) d \mathbf r.
    \label{eq:lpp}
\end{equation}
The form of $\Delta v_\text{lpp}(\mathbf r)$ used by Rios-Vargas et al.~\cite{rios2026pseudopotentials} can be expressed as a Taylor expansion around the nuclei
\begin{equation}
    \Delta v_\text{lpp}(\mathbf r) =  \sum_I \sum_k a_{I,k} \Delta r_I (\mathbf r)^k 
\end{equation}
where $\Delta r_I(\mathbf r) = |\mathbf r - \mathbf R_I| - r_I^\text{cut}$, with $r_I^\text{cut}$ being a cutoff radius. 
The polynomial coefficients are chosen to enforce the cutoff $\Delta v_\text{lpp}(\mathbf r) = 0$ at $r_I = r_I^\text{cut}$ as well as smoothness at the cutoff radius and regularity at the atomic center, i.e., $d\Delta v_\text{lpp}/dr = 0$ are $r_I = r_I^\text{cut}$ and $r_I = 0$. 
As in ref.~\cite{rios2026pseudopotentials}, we use a fifth-order expansion on $d$ which leaves three free parameters per element ($a_3$, $a_4$, and $a_5$) after constraint enforcement which sets $a_0 = a_1 = 0$ and $a_2 = (3 a_3 r_\text{cut} - 4 a_4 r_\text{cut}^2 + 5 a_5 r_\text{cut}^3)/2$. To better capture nonlocal behavior, we expand eq.~\ref{eq:lpp} into a gradient-corrected functional expression
\begin{equation}
    E_\text{nl} [\rho, \nabla \rho] = \sum_I \sum_{k,l} a_{I,kl} \int  \rho (\mathbf r) \Delta r_I(\mathbf r)^k  \left( \frac{s}{s+1} \right)^l d \mathbf r.
    \label{eq:slpp}
\end{equation}
where $l = 0, 1$ and $s = |\nabla \rho|/(2k_F \rho)$, with $k_F = (3\pi^2\rho)^{1/3}$  the Fermi wavevector, is the reduced density gradient. This approach is inspired by principles of 
generalized gradient approximation design (exchange enhancement factors in particular) in attempting to capture nonlocal information. For the purpose of short-range nuclear pseudopotentials, $s$ captures variations in the local angular structure of the electronic density (e.g., angular nodes), which is the kind of information incorporated in nonlocal pseudopotentials. With $l = 0, 1$ and constraint satisfaction, eq.~\ref{eq:slpp} contains six adjustable parameters per element excluding the cutoff radii. The cutoff radii we chose based on distances where GTH nonlocal pseudopotential contributions become negligible (1--2 bohr for C, O, N, S elements). The rest of the parameters were determined by least squares minimization to reproduce total and relative energies of proteinogenic aminoacid conformers as well as satisfying the virial theorem for stationary densities as detailed below. 

\subsubsection{Kinetic Energy and Virial Contributions} 
The remaining energy term is the noninteracting orbital kinetic energy, $T_s$. Calculation of $T_s$ from the electron density, without relying on the Kohn--Sham determinantal wavefunction, remains one of the major open problems in density functional theory. Nonetheless, if the potential energy terms depend only on the density and we have access to an electron density that is sufficiently close to the electronic ground state, then we can compute the kinetic energy from the general form of the virial theorem~\cite{schmidtke1967virial}
\begin{equation}
    2\langle T \rangle = -\langle W \rangle 
\end{equation}
where $T$ is the total kinetic energy and $W$ the Clausius virial of forces
\begin{equation}
    W =  \sum_i x_i F_i = - \sum_i x_i \frac{\partial V}{\partial x_i}.
\end{equation}
For a molecular system the virial theorem can be written as
\begin{equation}
    2T
=
\int n(\mathbf r)
\left[
\mathbf r\cdot\nabla_{\mathbf r}V_\text{tot}(\mathbf{r},\{\mathbf R\})
+
\sum_A \mathbf R_A\cdot\nabla_{\mathbf R_A}V_\text{tot}(\mathbf{r},\{\mathbf R\})
\right]d\mathbf r, 
\label{eq:virial}
\end{equation}
where $V_\text{tot} = v_{KS} + V_{NN}$, with $v_{KS}$ as the Kohn--Sham effective potential and $V_{NN}$ the nuclear-nuclear Coulomb operator. Although the usual virial 
relation $2\langle T \rangle = -\langle V \rangle$ is not valid for molecules outside of equilibrium or pseudopotentials of the form we use here, Eq.~\ref{eq:virial} remains valid for any density and (local) potential pair at self-consistency. 

For evaluating virial contributions from potentials centered around atoms, the following 
relation is useful
\begin{equation}
    \mathbf r\cdot\nabla_{\mathbf r}v_A
+
\mathbf R_A\cdot\nabla_{\mathbf R_A}v_A
=
r_A \frac{dv_A}{dr_A},
\label{eq:virial_translation}
\end{equation}
where $v_A$ depends only on $r_A = |\mathbf r-\mathbf R_A|$ and thus
$\nabla_{\mathbf r}v_A = - \nabla_{\mathbf R_A}v_A $. Indeed, we used the full molecular 
virial theorem to attain these translationally-invariant expressions that proved 
more suitrable for numerical integration. 
The short-range GTH local potential is of the screened form $v(r) = r^n e^{-\alpha r^m}$. Using
\begin{equation}
    r_A\frac{dv}{dr_A}
= 
v(r_A)
\left[
n-\alpha m r_A^m
\right],
\end{equation}
we see that the virial contributions from the short-range part of the pseudopotential are
\begin{equation}
    W_{ei}^\text{sr} = - \int n(\mathbf{r}) \sum_I e^{-\alpha_I^2 r_I^2}
\sum_{k=1}^{4}
C_{k,I}
\left(
\sqrt{2} \alpha_I r_I
\right)^{2(k-1)} \left[ 2(k-1) - 2 \alpha_I^2 r_I^2 \right] d \mathbf{r} .
\end{equation}
The long-range electrostatic energy is evaluated through the Hartree
energy of the total charge density, including both the electronic density
and the Gaussian ionic charge distributions, together with self-energy
and overlap corrections that recover the nuclei-nuclei Coulomb
interaction. Although the Coulomb interaction is homogeneous under
uniform coordinate scaling, the Gaussian ionic charge distributions
have fixed widths determined by the GTH pseudopotential parameters.
Consequently, the long-range electrostatic virial includes an additional
contribution arising from the screened electron-ion interaction,
\begin{equation}
W_{\mathrm{es}}^{\mathrm{lr}}
=
E_{\mathrm{es}}^{\mathrm{lr}}
+
\Delta W_{ei}^{\mathrm{lr}},
\end{equation}
where
\begin{equation}
E_{\mathrm{es}}^{\mathrm{lr}}
=
\frac12
\int
\rho_{\mathrm{tot}}(\mathbf r)
V_{\mathrm H}^{\mathrm{tot}}(\mathbf r)
\,d\mathbf r
-
E_{\mathrm{self}}
+
E_{\mathrm{overlap}},
\end{equation}
and
\begin{equation}
\Delta W_{ei}^{\mathrm{lr}}
=
\sum_I \frac{2Z_I\alpha_I}{\sqrt{\pi}}
\int
\rho(\mathbf r)
\exp\left[-\alpha_I^2|\mathbf r-\mathbf R_I|^2\right]
\,d\mathbf r.
\end{equation}
This correction follows from differentiating the long-range
electron-ion potential under uniform coordinate scaling while
keeping the GTH pseudopotential parameters fixed. The electron-electron
and corrected ion-ion contributions retain the usual Coulomb scaling. The total virial contribution from the electrostatic terms is thus
$W_{es} = W_{es}^\text{sr} +W_{es}^\text{lr}$.

For the exchange-correlation virial, 
\begin{equation}
    W_{xc} = \int \rho(\mathbf r)
\mathbf r\cdot\nabla_{\mathbf r}v_{xc}(\mathbf{r}) d \mathbf{r},
\end{equation}
we use the Levy--Perdew~\cite{levy1985hellmann} virial relation derived from the method of uniform coordinate scaling 
\begin{equation}
    W_{xc} = \left. \frac{d E_{xc}[\rho_\gamma]}{d\gamma} \right|_{\gamma=1} ,
\end{equation}
where $\rho_\gamma(\mathbf{r}) = \gamma^{3} \rho(\gamma\mathbf{r})$ is a uniformly scaled density that preserves particle number. 
Letting $\mathbf{x} = \gamma \mathbf{r}$ we get that 
$\rho_\gamma(\mathbf{r}) = \gamma^{3} \rho(\mathbf{x})$, 
$\nabla \rho_\gamma(\mathbf{r}) = \gamma^{4} \nabla \rho(\mathbf{x})$, 
$d\mathbf{r} = \gamma^{-3} d\mathbf{x}$. Thus,
\begin{equation}
E_{\mathrm{xc}}[\rho_\gamma]
=
\int
\rho(\mathbf x)\,
\varepsilon_{\mathrm{xc}}
\left( \gamma^3
\rho(\mathbf x),
 \gamma^4 |\nabla \rho(\mathbf x)|
\right)
\,d\mathbf x,
\label{eq:scaled_xc}
\end{equation}
and we can evaluate 
$\left. \frac{d E_{xc}[\rho_\gamma]}{d\gamma} \right|_{\gamma=1}$
numerically. This approach avoids numerical evaluation of $\nabla v_{xc}$ on the grid; 
an alternative way to express $W_{xc}$ that also does not depend explicitly on $\nabla v_{xc}$ is~\cite{levy1985hellmann,rodriguez2009virial}
\begin{equation}
    W_{xc} = \int (3 \rho(\mathbf{r}) + \mathbf{r} \cdot \nabla \rho(\mathbf{r}) )
    v_{xc}(\mathbf{r}) d \mathbf{r}. 
    \label{eq:alternative_Wxc}
\end{equation}
However, eq.~\ref{eq:alternative_Wxc} is only valid for finite systems and we found it to be more sensitive to numerical integration on the grid than evaluating $\left. \frac{d E_{xc}[\rho_\gamma]}{d\gamma} \right|_{\gamma=1}$ with eq.~\ref{eq:scaled_xc}. Therefore, 
we relied on the latter method to evaluate $W_{xc}$. 

The virial term coming from the local approximation to the nonlocal pseudopotential 
can also be evaluated with the method of uniform coordinate scaling,
where we scale the electronic wavefunction coordinates
$ \mathbf{r} \rightarrow\gamma \mathbf{r}$ and the atomic coordinates
$ \mathbf{R} \rightarrow\gamma \mathbf{R}$. Minimization of the energy with respect to $\gamma$
gives the virial contribution
\begin{equation}
    W_{nl} = \left. \frac{d E_{nl}(\gamma)}{d\gamma} \right|_{\gamma=1} .      
\end{equation}
After applying the usual change of variables $\mathbf{x} = \gamma \mathbf{r}$  and because the reduced
density gradient $s$ is invariant with respect to uniform coordinate scaling, 
$s_\gamma (\mathbf{r}) = s(\gamma \mathbf{r})$, it follows that
\begin{equation}
    W_\text{nl} = -\sum_I \sum_{k,l} k a_{I,kl} \int  \rho (\mathbf r) \Delta r_I(\mathbf r)^{k-1} 
    |\mathbf{r} - \mathbf{R}_I |  \left( \frac{s}{s+1} \right)^l d \mathbf r,  
    \label{eq:Wnl}
\end{equation}
using eq.~\ref{eq:virial_translation} and
$dE_{nl}/d\gamma = (d\Delta r_I^\gamma /dr_I^\gamma) 
(dr_I^\gamma / d\gamma)$ with $r_I^\gamma = |\mathbf{r} - \mathbf{R}_I |/\gamma$. 

We have now all the terms necessary to determine the noninteracting
kinetic energy from the virial theorem. Since the virial contributions
are evaluated from the Kohn--Sham energy functional, the resulting
relation directly yields the noninteracting kinetic energy $T_s$,
rather than the total interacting kinetic energy $T = T_s + T_c$.
In particular, the exchange-correlation virial $W_{xc}$, evaluated
through uniform coordinate scaling of $E_{xc}[\rho]$, already
incorporates the correlation kinetic energy contribution through
the relation $W_{xc} = E_{xc} + T_c$
~\cite{levy1985hellmann,rodriguez2009virial}.
Consequently, no additional correction for $T_c$ is required, and
the noninteracting kinetic energy is obtained as
\begin{equation}
    T_s[\rho] = -\frac{1}{2}
    \left(W_{es} + W_{xc} + W_{nl}\right).
\end{equation}
With this, we have derived all the terms needed to calculate total
energies directly from RhoVER densities (and gradients) according
to eq.~\ref{eq:Etot}.

\subsubsection{Pseudopotential parameters}\label{si:pp_params}
\begin{figure}[h!]
    \centering
    \includegraphics[width=0.45\linewidth]{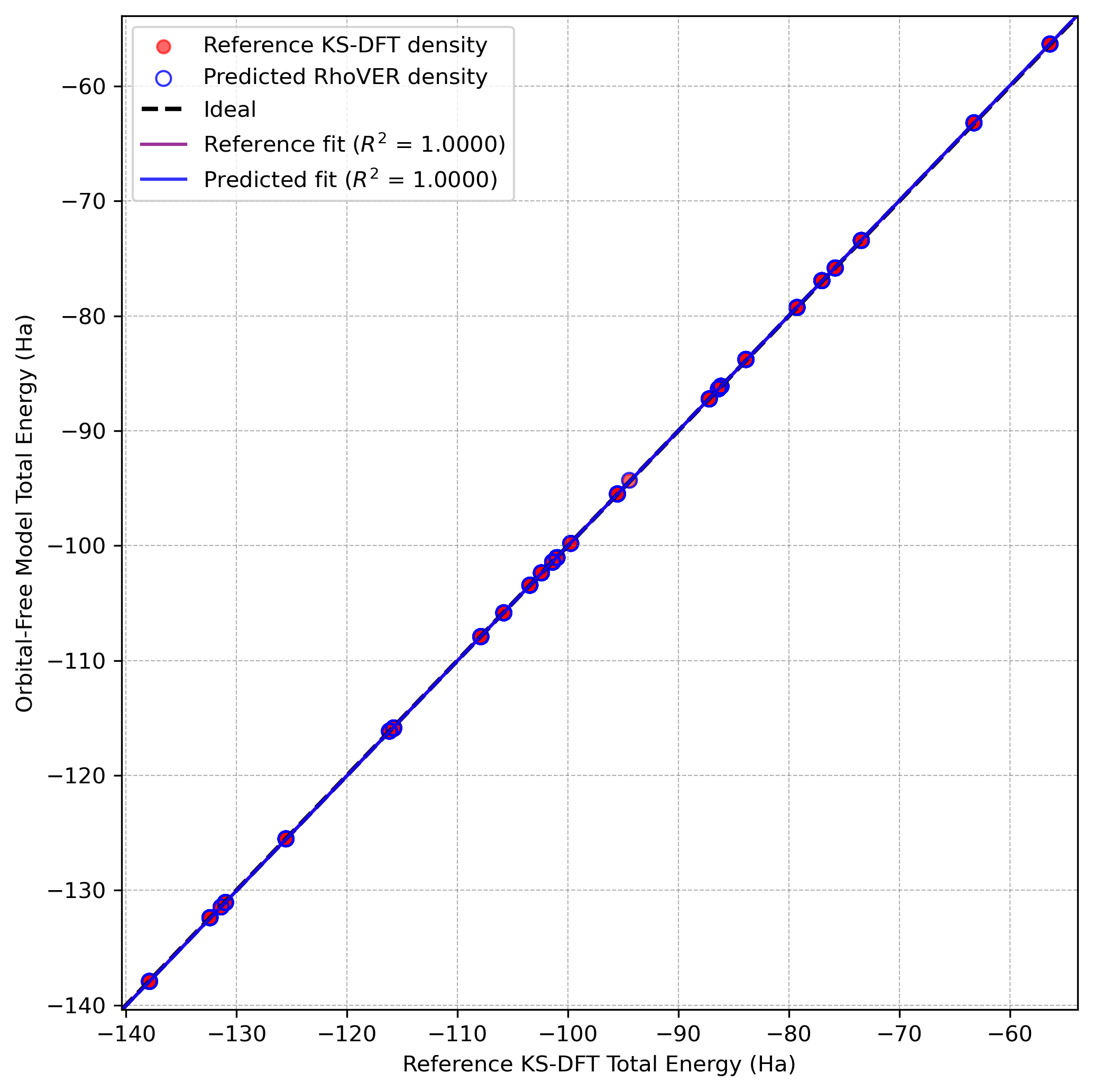}
    \includegraphics[width=0.45\linewidth]{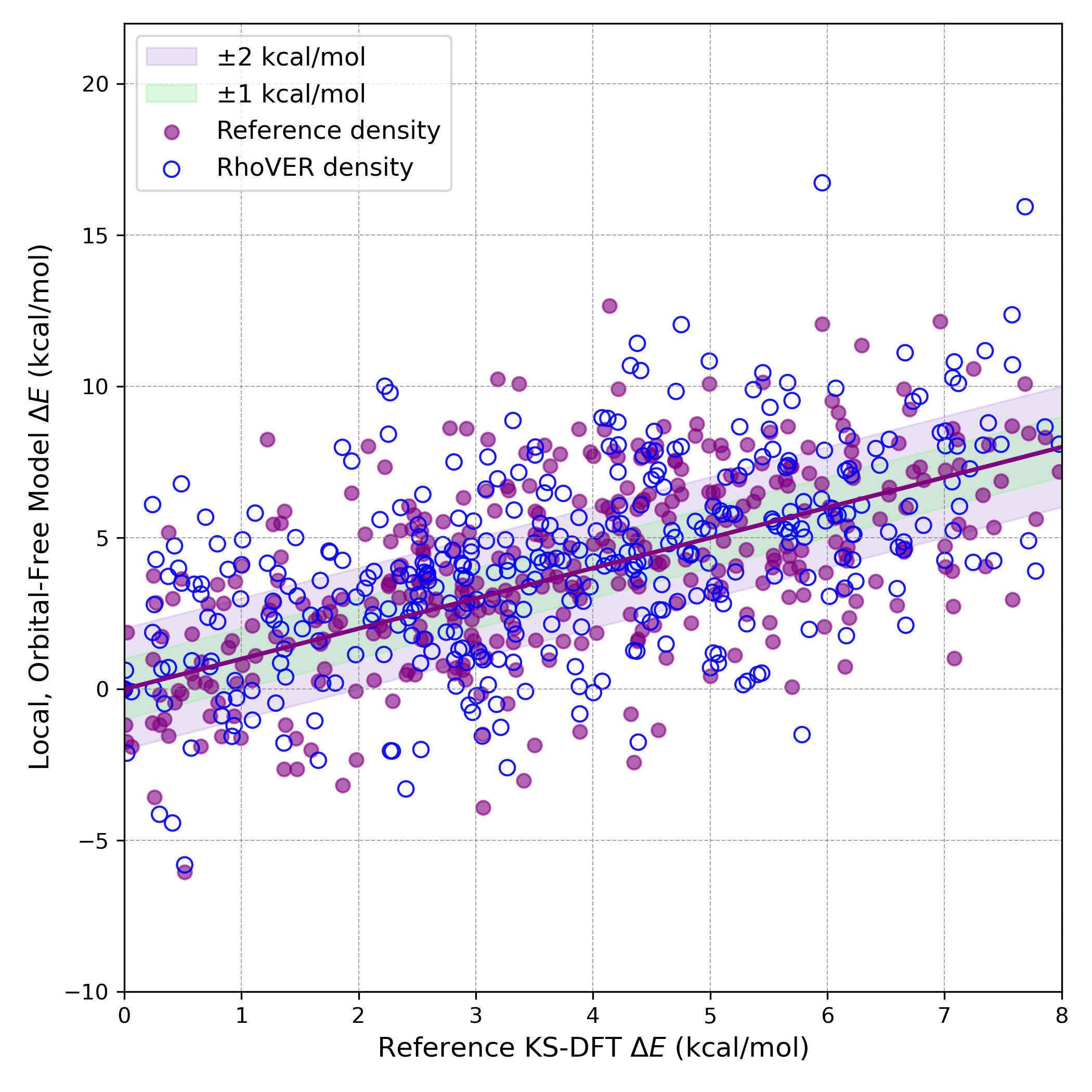}
    \caption{Total and relative KS-DFT energies of proteinogenic aminoacid conformers vs orbital-free DFT energies calculated from 
    reference KS-DFT and RhoVER densities using the virial theorem and an optimized local pseudopotential. }
    \label{fig:lpp_fit}
\end{figure}

The contributions to the energy from the local pseudopotential that approximates the nonlocal pseudopotential can be written as
\begin{equation}
    \mathcal{E}_{nl} = \sum_{I,k,l}  a_{Ikl} 
    \left( E_{Ikl}[\rho]  - \frac{1}{2} W_{Ikl}[\rho] \right), 
\end{equation}
where $E_{Ikl}$ and $W_{Ikl}$ are the integral terms for energy and corresponding virial contributions defined by Eqs.~\ref{eq:slpp} and \ref{eq:Wnl}, respectively. 
Thus, because the integral contributions are independent of the local pseudopotential parameters, the energy is explicitly linear in the coefficients
$a_{Ikl}$. This linearity permits the pseudopotential parameters to be obtained efficiently by linear least-squares fitting without iterative evaluation of the energy. An additional, constant per-element parameter, $c_I^0$, was introduced to set the 
total energy scale (totaling seven parameters per element) and the minimization 
was preformed w.r.t. the total and relative energies of 474 aminoacid 
conformations comprising all 20 standard proteinogenic aminoacids. The reference energies were calculated at the PBE/GTH-TZV2P level. 
The optimized parameters are summarized in Table~\ref{tab:lpp_parameters} and the results of the energy fits are plotted on Fig.~\ref{fig:lpp_fit} for both RhoVER and KS-DFT reference densities.

By construction, this minimization also adjusts the parameters so that the
virial theorem is satisfied; hence, densities become approximately stationary 
w.r.t. the effective potential. 
Note, however, that the value of $T_s$ with the local pseudopotential approximation 
may differ from the original $T_s$  value from nonlocal pseudopotential calculation. 
This is the case because the nonlocal and local pseudopotential KS orbitals are generally different, and thus the orbital kinetic energy terms will also differ~\cite{rios2026pseudopotentials,moldabekov2025nonlocal}.  
Indeed, we found that the local pseudopotential is unable to describe simultaneously 
total energies and individual orbital kinetic energy terms, 
even when using self-consistent KS-DFT densities. Thus our focus on total and relative energies for the optimization process.

\begin{table*}[h!]
\centering
\caption{Optimized local pseudopotential parameters obtained using RhoVER and KS-DFT electron densities. The parameters $a_{Z,k,l}$ are element-dependent, with $Z$ denoting the chemical element. The coefficients $c_Z^0$ provide the element-dependent constant energy offset. All units are atomic units.}
\label{tab:lpp_parameters}
\begin{tabular}{c r r c r r}
\hline
Parameter & RhoVER density & KS-DFT density &
Parameter & RhoVER density & KS-DFT density \\
\hline
$r_C^{cut}$         & 1.65       & 1.65   &
$r_N^{cut}$         & 1.35       & 1.35 \\
$c_{\mathrm C}^{0}$ & $-0.57971$ & $-0.57150$ &
$c_{\mathrm N}^{0}$ & $-3.57540$ & $-3.52994$ \\
$a_{\mathrm C,3,0}$ & $-0.56948$ & $1.23677$ &
$a_{\mathrm N,3,0}$ & $-5.79351$ & $-5.22924$ \\
$a_{\mathrm C,3,1}$ & $3.73338$ & $4.44805$ &
$a_{\mathrm N,3,1}$ & $-2.63229$ & $-3.02785$ \\
$a_{\mathrm C,4,0}$ & $-0.44311$ & $-2.15855$ &
$a_{\mathrm N,4,0}$ & $9.29817$ & $10.62397$ \\
$a_{\mathrm C,4,1}$ & $10.38623$ & $5.59198$ &
$a_{\mathrm N,4,1}$ & $-3.48986$ & $-0.47381$ \\
$a_{\mathrm C,5,0}$ & $-0.17787$ & $-1.41309$ &
$a_{\mathrm N,5,0}$ & $7.40808$ & $8.45476$ \\
$a_{\mathrm C,5,1}$ & $4.25151$ & $1.98637$ &
$a_{\mathrm N,5,1}$ & $-2.31393$ & $-0.66235$ \\
\hline
$r_O^{cut}$         & 1.15       & 1.15   &
$r_S^{cut}$         & 2.00       & 2.00 \\
$c_{\mathrm O}^{0}$ & $-8.80712$ & $-8.17044$ &
$c_{\mathrm S}^{0}$ & $-1.30684$ & $-2.99578$ \\
$a_{\mathrm O,3,0}$ & $11.55937$ & $10.63574$ &
$a_{\mathrm S,3,0}$ & $-3.21024$ & $-0.02265$ \\
$a_{\mathrm O,3,1}$ & $1.57470$ & $1.30290$ &
$a_{\mathrm S,3,1}$ & $-2.18014$ & $-1.15549$ \\
$a_{\mathrm O,4,0}$ & $10.08423$ & $8.91187$ &
$a_{\mathrm S,4,0}$ & $1.99779$ & $0.12969$ \\
$a_{\mathrm O,4,1}$ & $-0.02752$ & $-0.04180$ &
$a_{\mathrm S,4,1}$ & $1.93229$ & $2.32499$ \\
$a_{\mathrm O,5,0}$ & $2.88315$ & $2.67488$ &
$a_{\mathrm S,5,0}$ & $1.24291$ & $0.08490$ \\
$a_{\mathrm O,5,1}$ & $-2.51419$ & $-3.10698$ &
$a_{\mathrm S,5,1}$ & $1.14770$ & $0.84663$ \\
\hline
\end{tabular}
\end{table*}

\subsection{RhoVER as the density source in fragHAR}\label{si:fraghar}

Hirshfeld atom refinement (HAR) replaces the spherical independent-atom form factors with aspherical ones partitioned from a quantum-mechanical electron density. Therefore, in HAR, the quantum-mechanical calculation sets the cost of the refinement~\cite{capelli2014hirshfeld}. fragHAR extends the method to proteins by dividing the structure into capped fragments and evaluating the density fragment by fragment~\cite{bergmann2020fraghar}. Bergmann \textit{et al.} recently refined crambin in this way, using Olex2 and NoSpherA2 for the refinement and ORCA for the DFT calculations on the fragments~\cite{bergmann2026linear}. In this section we describe how we used the same workflow with the ORCA DFT calculations replaced by the RhoVER-AE density prediction, and we compare the results for crambin and for the oligopeptides from this workflow with the published ones.

Aspherical scattering factors were generated with the fragment-based Hirshfeld atom refinement (fragHAR) scheme, using RhoVER in place of the conventional DFT solver. The structure was divided into capped fragments following the fragHAR residue/conformer definition~\cite{bergmann2020fraghar, bergmann2026linear}. For each fragment the RhoVER-AE network predicted the all-electron density on a real-space grid in a single forward pass. Cap contributions were removed and the central fragment was re-normalized to its integer electron count. The per-fragment densities were combined and Hirshfeld-partitioned into atomic scattering factors and written as an external table (\texttt{.tsc}). The table was supplied to NoSpherA2 within Olex2 with form-factor recalculation disabled (\texttt{Calculate=False})~\cite{kleemiss2021accurate, dolomanov2009olex2}. Olex2 applied the atomic displacement parameters and occupancies from the SHELX model and performed $F^2$ least-squares refinement. For the electron-diffraction data of the FUS peptide (PDB: 6KJ1), the scattering was converted to the electron form through the Mott--Bethe relation. For crambin the RhoVER table was computed once and held fixed across the least-squares cycles, except in the refinements with released polar hydrogens (Crambin refinement). For the oligopeptides and 6KJ1 the density was regenerated on the updated geometry after each macrocycle (outer loop), and the asymmetric unit was predicted whole, without fragmentation.

\subsection{Crambin refinement}\label{si:crambin}
The IAM reference is the IAM refinement deposited with the fragHAR benchmark~\cite{bergmann2026linear}, re-calculated from its archived instruction file, weighting, solvent mask and hydrogen positions without change, so that RhoVER is compared with the same IAM refinement as fragHAR was. The fragHAR row is the deposited fragHAR refinement, re-calculated in the same way, and RhoVER was refined under the fragHAR weighting and solvent mask with every X--H distance held at its neutron value (Methods). The fragHAR and RhoVER rows of Supplementary Table~\ref{tab:crambin} therefore share the weighting and the solvent mask, and differ in the scattering table, in the number of least-squares cycles and in the 77 X--H distances (in 55 riding groups) that only fragHAR refines. On the same data, RhoVER gave lower $R_1(\mathrm{gt})$, $R_1(\mathrm{all})$ and $wR_2$ than the IAM refinement, and came close to the values of the fragHAR refinement (Supplementary Table~\ref{tab:crambin}). RhoVER and fragHAR under one protocol are compared in Supplementary Table~\ref{tab:crambin_matched}. The per-fragment RhoVER densities conserved electron number to within $0.26$\,e on the largest and most polar residues. 

The published fragHAR benchmark on the same structure reports a gross residual electron count per atom ($e_\mathrm{gross}$) of $0.318$\,e for fragHAR against $0.350$\,e for the IAM, with full HAR computationally infeasible at this size~\cite{bergmann2026linear}. The refinements re-run here give $0.3182$ and $0.3499$\,e. For RhoVER, $e_\mathrm{gross}$ is $0.3197$\,e, closer to fragHAR (Supplementary Table~\ref{tab:crambin}). The $e_\mathrm{gross}$ values for the IAM, fragHAR and RhoVER are shown in Supplementary Fig.~\ref{fig:extfig-crambin}(a). The mean X--H distance by donor element is shown in Supplementary Fig.~\ref{fig:extfig-crambin}(b). The dashed lines are averaged neutron distances. The IAM, which rides hydrogens at the standard X-ray distances, shortens the distance uniformly across all types, and fragHAR, which refines 77 of the distances, stays close to the neutron values. The Arg17 N--H$\cdots$O$=$C geometry quoted in the main text (H$\cdots$O $2.070$\,\AA, $143.3^\circ$) is that of the fragHAR and RhoVER refinements with riding hydrogen displacement parameters, in which the N--H distance is held at $1.027$\,\AA{} and N$\cdots$O is $2.958$\,\AA{} in both and Fig.~\ref{fig:refinement}(d) is calculated on the model of the RhoVER one. The fractal-dimension distribution was generated for crambin and compared with the previous study. The results are shown in Fig.~\ref{fig:refinement}b.

\begin{table}[ht]
  \centering
  \caption{Crambin (PDB: 1EJG) refinement metrics on identical data and restraints. Published IAM and fragHAR refinements, each with its own weighting, solvent mask and hydrogen treatment, and RhoVER under the fragHAR weighting and solvent mask with every X--H distance held at its neutron value. The IAM and fragHAR rows are re-calculations of the deposited models~\cite{bergmann2026linear}, for which the article reports $R_1 = 0.0601$ and $0.0532$. Before the re-calculated cycle the deposited fragHAR model gives $R_1(\mathrm{gt}) = 0.0532$ and $wR_2 = 0.1583$. The deposited IAM CIF reports $wR_2 = 0.1832$ with a weighting parameter of $0.1071$. The deposited IAM instruction file, used here, carries $0.1268$. $e_\mathrm{gross}$ is the gross residual electron count per atom (e), from the residual map of each refinement ($0.1$\,\AA{} grid) divided by $1686$ ($843$ atoms, $Z=2$), as in the published benchmark, which reports $0.350$ for the IAM and $0.318$ for fragHAR.}
  \label{tab:crambin}
  \begin{tabular}{lccccc}
    \toprule
    Scattering model & $R_1(\mathrm{gt})$ & $R_1(\mathrm{all})$ & $wR_2$ & GooF & $e_\mathrm{gross}$ \\
    \midrule
    IAM & 0.0601 & 0.0661 & 0.1779 & 0.9569 & 0.3499 \\
    fragHAR & 0.0533 & 0.0591 & 0.1584 & 0.9527 & 0.3182 \\
    RhoVER & 0.0538 & 0.0597 & 0.1600 & 0.9625 & 0.3197 \\
    \bottomrule
  \end{tabular}
\end{table}

\begin{figure}[h!]
  \centering
  \includegraphics[width=\linewidth]{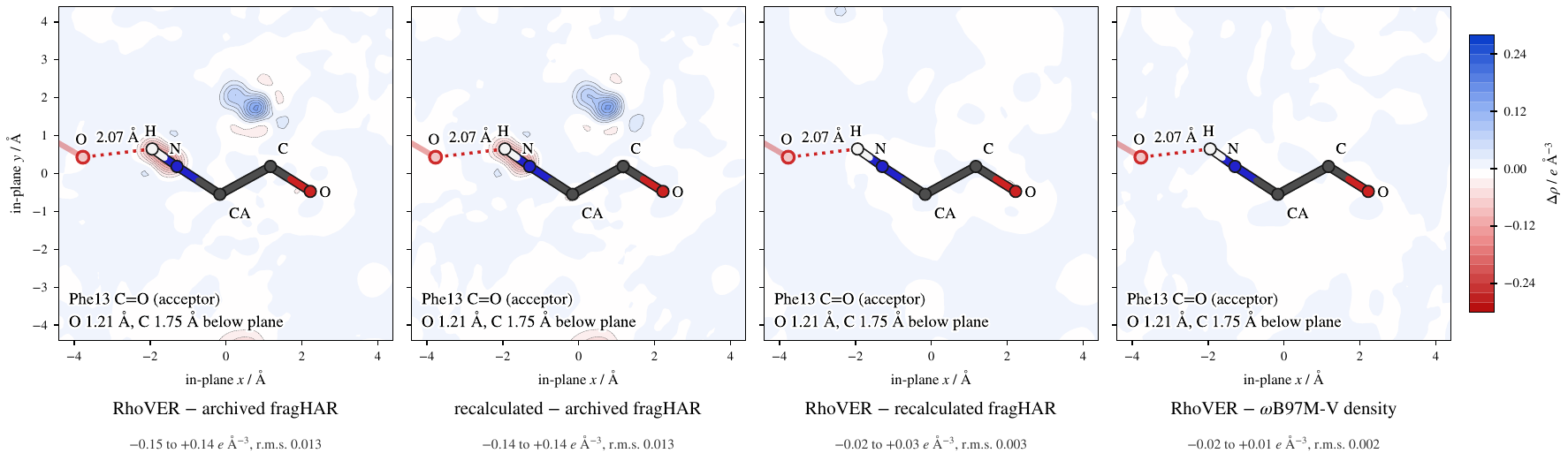}
  \caption{Differences between calculated densities in the Arg17 section of Fig.~\ref{fig:refinement}(d), all on one model and one scale. From left: RhoVER minus the archived fragHAR table; the fragHAR density recalculated at the geometry of the model (r2SCAN/cc-pVTZ) minus the archived table; RhoVER minus the recalculated fragHAR density; RhoVER minus an $\omega$B97M-V/def2-TZVPD density of the same fragments. The range and r.m.s.\ in the section are given below each map; contours every $0.02$\,e\,\AA$^{-3}$.}
  \label{fig:crambin_arg17_tables}
\end{figure}

\paragraph{RhoVER and fragHAR under one protocol}
Supplementary Table~\ref{tab:crambin_matched} repeats the RhoVER refinement with the archived fragHAR table. The two refinements share the instruction file, the weighting, the solvent mask, the hydrogen constraints and the ten least-squares cycles, and have the same 3752 refined parameters, so that they differ in the scattering table alone. This is the common protocol referred to below. Under this protocol fragHAR gives $R_1(\mathrm{gt}) = 0.0533$, against $0.0538$ for RhoVER, and a paired bootstrap over reflections gives a difference of $+0.00055$ for RhoVER minus fragHAR ($95\,\%$ interval $+0.00048$ to $+0.00063$). The gross residual is $0.3185$\,e per atom for fragHAR and $0.3197$\,e for RhoVER. Fig.~\ref{fig:refinement}(d) is calculated on one model, that of the RhoVER refinement in which the hydrogen displacement parameters ride on their parent atoms (riding rows of Supplementary Table~\ref{tab:crambin_neutron}). The structure factors of this model were computed with the IAM, fragHAR and RhoVER scattering factors and placed on one scale, so that the maps differ in the scattering model alone. The fragHAR density of the figure was recalculated at the geometry of this model (r2SCAN/cc-pVTZ on the 65 capped fragments; Methods). On this model $R_1(\mathrm{gt})$ is $0.0549$ with the IAM, $0.0536$ with fragHAR and $0.0534$ with RhoVER. In the section of the figure both aspherical densities exceed the IAM by $+0.14$ to $+0.29$\,e\,\AA$^{-3}$ at the midpoints of the N--C$\alpha$, C$\alpha$--C and C$=$O bonds and by $+0.20$ (RhoVER) and $+0.21$\,e\,\AA$^{-3}$ (fragHAR) at the N--H midpoint, and agree with each other within $0.01$\,e\,\AA$^{-3}$ at all four. The RhoVER-minus-fragHAR difference stays between $-0.02$ and $+0.03$\,e\,\AA$^{-3}$ in this section (r.m.s.\ $0.003$\,e\,\AA$^{-3}$) and between $-0.03$ and $+0.06$\,e\,\AA$^{-3}$ over the whole unit cell. Against an $\omega$B97M-V/def2-TZVPD density of the same fragments, the level of theory of the RhoVER training data, the RhoVER density stays between $-0.02$ and $+0.01$\,e\,\AA$^{-3}$ in the section. The two functionals differ from each other by $-0.02$ to $+0.02$\,e\,\AA$^{-3}$ (Supplementary Fig.~\ref{fig:crambin_arg17_tables}). The archived fragHAR table gives $R_1(\mathrm{gt}) = 0.0535$ on the same model. The RhoVER density and the recalculated fragHAR density differ from it by $-0.15$ to $+0.14$ and $-0.14$ to $+0.14$\,e\,\AA$^{-3}$ in the section ($-0.34$ to $+0.30$ and $-0.35$ to $+0.31$\,e\,\AA$^{-3}$ over the unit cell). These differences lie on the 77 hydrogens whose distances were refined in the fragHAR study (r.m.s.\ of the largest value along the X--H bond $0.13$\,e\,\AA$^{-3}$, against $0.03$\,e\,\AA$^{-3}$ for the other 364), where the difference density at the hydrogen follows the deviation of its refined distance from the neutron value (correlation $0.95$). At the midpoints of the N--C$\alpha$, C$\alpha$--C and C$=$O bonds the archived table and the recalculated density agree within $0.01$\,e\,\AA$^{-3}$. When the 63 hydrogen displacement parameters that the published model refines freely are refined, they reach larger values with the RhoVER table (mean $0.087$\,\AA$^2$) than with the archived fragHAR table ($0.072$\,\AA$^2$), which adds peaks of up to $-0.30$\,e\,\AA$^{-3}$ at hydrogens to the difference.

\begin{table}[ht]
  \centering
  \caption{Crambin: RhoVER and fragHAR under one protocol (the instruction file, weighting, solvent mask, hydrogen constraints and ten least-squares cycles of the RhoVER refinement; 3752 parameters each). $e_\mathrm{gross}$ is the gross residual electron count per atom (e).}
  \label{tab:crambin_matched}
  \begin{tabular}{lccccc}
    \toprule
    Scattering model & $R_1(\mathrm{gt})$ & $R_1(\mathrm{all})$ & $wR_2$ & GooF & $e_\mathrm{gross}$ \\
    \midrule
    fragHAR & 0.0533 & 0.0591 & 0.1587 & 0.9542 & 0.3185 \\
    RhoVER & 0.0538 & 0.0597 & 0.1600 & 0.9625 & 0.3197 \\
    RhoVER, table predicted at the IAM geometry & 0.0534 & 0.0592 & 0.1590 & 0.9559 & 0.3184 \\
    \bottomrule
  \end{tabular}
\end{table}

\paragraph{Geometry used for the prediction}
The RhoVER table of Supplementary Table~\ref{tab:crambin} was predicted at the geometry of the archived fragHAR model. To test the dependence on that choice, a second table was predicted at the IAM geometry (the non-hydrogen coordinates of the IAM model, with X--H at the neutron distances) and refined under the same protocol. It gives $R_1(\mathrm{gt}) = 0.0534$, $R_1(\mathrm{all}) = 0.0592$ and $wR_2 = 0.1590$ (last row of Supplementary Table~\ref{tab:crambin_matched}), so the RhoVER result does not rely on the fragHAR geometry.

\paragraph{Held-out reflections}
As a cross-validation, $5\,\%$ of the reflections ($5\,620$ of $112\,233$; $4\,265$ with $I\ge2\sigma$) were removed, each refinement was repeated for ten least-squares cycles against the remaining $106\,611$, and $R_1$ was evaluated on the removed reflections with the model held fixed (Supplementary Table~\ref{tab:crambin_heldout}). $R_1(\mathrm{gt})$ on the held-out reflections exceeds that on the working reflections by $0.0007$ to $0.0012$ in all four refinements. A paired bootstrap over the held-out reflections places RhoVER $0.0065$ below the published IAM refinement ($95\,\%$ interval $0.0048$ to $0.0083$) and $0.0009$ above the published fragHAR refinement ($0.0004$ to $0.0014$). Under the common protocol, RhoVER is $0.0006$ above fragHAR ($0.0002$ to $0.0009$). The starting models and the solvent masks had been obtained with all reflections, so the held-out set is not fully independent of them.

\begin{table}[ht]
  \centering
  \caption{Crambin: $R_1$ on the working reflections ($106\,611$) and on the held-out reflections ($5\,620$) after ten least-squares cycles against the working reflections. Published protocol: the weighting, solvent mask and hydrogen treatment of Supplementary Table~\ref{tab:crambin}; common protocol: Supplementary Table~\ref{tab:crambin_matched}.}
  \label{tab:crambin_heldout}
  \begin{tabular}{lcccc}
    \toprule
     & \multicolumn{2}{c}{$R_1(\mathrm{gt})$} & \multicolumn{2}{c}{$R_1(\mathrm{all})$} \\
    Refinement & working & held-out & working & held-out \\
    \midrule
    IAM, published protocol & 0.06002 & 0.06127 & 0.06599 & 0.06773 \\
    fragHAR, published protocol & 0.05322 & 0.05392 & 0.05908 & 0.06001 \\
    RhoVER & 0.05395 & 0.05480 & 0.05979 & 0.06088 \\
    fragHAR, common protocol & 0.05338 & 0.05423 & 0.05924 & 0.06032 \\
    \bottomrule
  \end{tabular}
\end{table}

\paragraph{Released polar hydrogens and the neutron structure}
In the refinements above every X--H distance is fixed, so the hydrogen positions are not tested. To test them, the 48 polar hydrogens of the fully ordered residues (35 backbone N--H, 7 side-chain N--H and 6 O--H) were released under the common protocol, with riding displacement parameters, and compared with the room-temperature neutron structure of crambin (PDB: 4FC1)~\cite{chen2012direct}, once with X--H restrained to the neutron distance (standard deviation $0.02$\,\AA) and once without a distance restraint (Supplementary Table~\ref{tab:crambin_neutron}). $R_1(\mathrm{gt})$ changes by at most $0.0003$. Under the restraint the backbone N--H distances refine to a mean of $0.991$\,\AA{} with the IAM and $1.022$, $1.025$ and $1.022$\,\AA{} with fragHAR, TAAM and RhoVER (target $1.027$\,\AA). Without it, the IAM mean falls to $0.918$\,\AA{} and 9 of the 48 distances leave the range $0.80$--$1.30$\,\AA. The medians of the aspherical models stay at $1.01$--$1.04$\,\AA, but a few hydrogens leave that range with each of them (3 with fragHAR, 4 with TAAM, 6 with RhoVER when the density is re-predicted and none when the RhoVER table is held fixed), and with re-prediction they move further at each macrocycle. The hydrogen directions do not improve on release with any model. The backbone N--H vectors are $3.8^\circ$ from the neutron directions when riding and $9$--$11^\circ$ when released, and RhoVER is separated neither from the IAM (mean difference per hydrogen $-1.1^\circ$; $95\,\%$ interval $-2.5$ to $+0.1^\circ$) nor from fragHAR ($-1.1^\circ$; $-2.6$ to $+0.1^\circ$). With the RhoVER table held fixed the released hydrogens move less from their riding start and so stay closer to the neutron directions. Re-prediction removes that dependence. For the 26 hydrogen bonds of these hydrogens that are present in the neutron model, the mean absolute difference in H$\cdots$A is $0.09$--$0.10$\,\AA{} when riding and $0.09$--$0.15$\,\AA{} when released. The neutron model was determined at 290\,K, carries no standard uncertainties and differs from the 100\,K X-ray models by about $0.08$\,\AA{} in the heavy-atom distances of these hydrogen bonds, which limits the test.

\begin{table}[ht]
  \centering
  \small
  \caption{Crambin with the 48 polar hydrogens of the ordered residues riding, released with X--H restrained to the neutron distance, and released without a distance restraint, under the common protocol (3689 parameters riding, 3828 released). N--H is the mean backbone N--H distance. ``Outside'' counts the released X--H distances outside $0.80$--$1.30$\,\AA. The angles are between the refined X--H direction and the X--D/H direction of the neutron structure 4FC1, as the mean over the 35 backbone N--H and the median over all 48 hydrogens.}
  \label{tab:crambin_neutron}
  \begin{tabular}{llccccc}
    \toprule
    Hydrogens & Model & $R_1(\mathrm{gt})$ & N--H (\AA) & outside & N--H angle ($^\circ$) & all, median ($^\circ$) \\
    \midrule
    riding & IAM & 0.05421 & 1.027 & 0 & 3.8 & 3.7 \\
           & fragHAR & 0.05346 & 1.027 & 0 & 3.8 & 3.7 \\
           & TAAM & 0.05375 & 1.027 & 0 & 3.8 & 3.8 \\
           & RhoVER & 0.05343 & 1.027 & 0 & 3.8 & 3.7 \\
    \addlinespace
    restrained & IAM & 0.05405 & 0.991 & 0 & 10.5 & 8.4 \\
           & fragHAR & 0.05339 & 1.022 & 0 & 9.9 & 7.9 \\
           & TAAM & 0.05367 & 1.025 & 0 & 11.1 & 8.6 \\
           & RhoVER, table held fixed & 0.05335 & 1.021 & 0 & 6.6 & 5.6 \\
           & RhoVER, re-predicted & 0.05336 & 1.022 & 0 & 9.1 & 7.6 \\
    \addlinespace
    unrestrained & IAM & 0.05388 & 0.918 & 9 & 10.7 & 8.0 \\
           & fragHAR & 0.05340 & 1.048 & 3 & 9.9 & 8.0 \\
           & TAAM & 0.05368 & 1.055 & 4 & 11.7 & 9.7 \\
           & RhoVER, table held fixed & 0.05335 & 1.020 & 0 & 6.8 & 5.6 \\
           & RhoVER, re-predicted & 0.05335 & 1.081 & 6 & 9.4 & 7.4 \\
    \bottomrule
  \end{tabular}
\end{table}

\paragraph{Displacement parameters}
The displacement-parameter comparison of the main text (Fig.~\ref{fig:refinement}(c)) compares RhoVER with fragHAR under the common protocol of Supplementary Table~\ref{tab:crambin_matched}, in which the two refinements differ in the scattering table alone. It is restricted to the 257 non-hydrogen atoms that are fully ordered and refined anisotropically. The quantity is the per-atom relative contraction $100\,(U_{\mathrm{eq}}^{\mathrm{ref}}-U_{\mathrm{eq}}^{\mathrm{RhoVER}})/U_{\mathrm{eq}}^{\mathrm{ref}}$. Its median is $+0.07\,\%$ against fragHAR under the common protocol (5--95\,\% interval $-0.48$ to $+0.44\,\%$), $+0.05\,\%$ against the deposited fragHAR refinement ($-0.50$ to $+0.50\,\%$) and $+1.85\,\%$ against the IAM refinement of Supplementary Table~\ref{tab:crambin} ($-1.01$ to $+3.85\,\%$; 234 of 257 atoms smaller with RhoVER).

\begin{figure}[htbp]
\centering
\includegraphics[width=\textwidth]{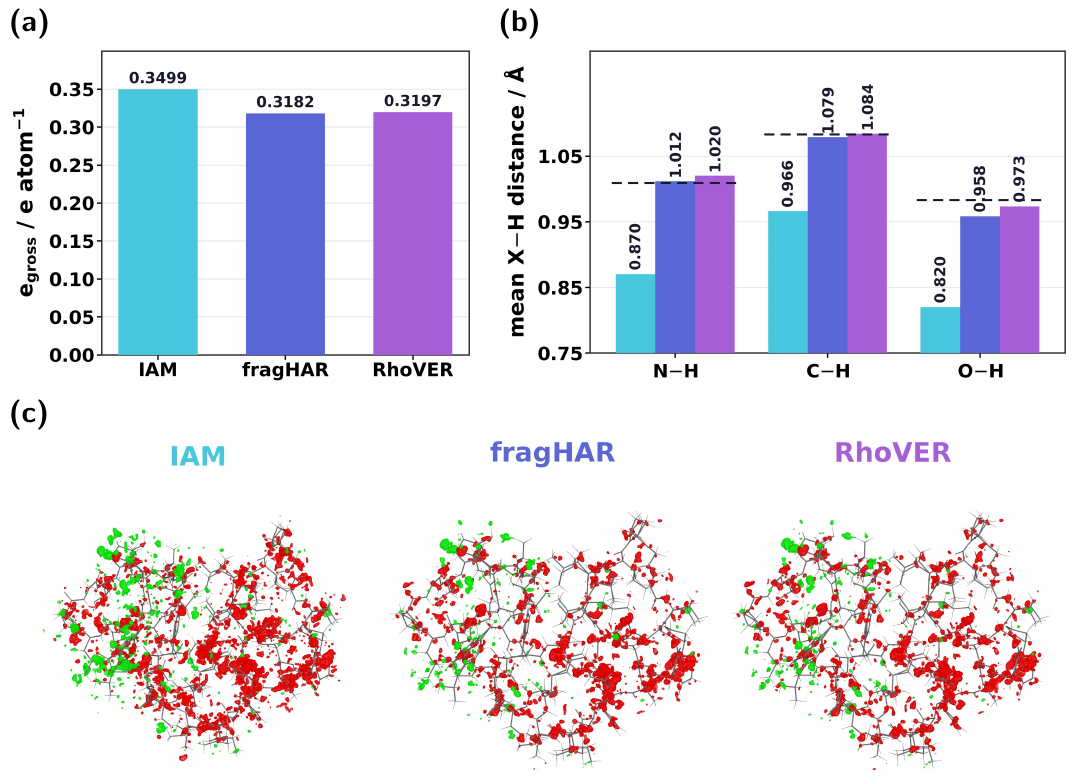}
\caption{\textbf{Crambin: residual electron density under the three scattering models.} \textbf{(a)} Gross residual electron count per atom in the unit cell, $e_{\mathrm{gross}}=\tfrac12\int|\Delta\rho|\,\mathrm{d}V$ divided by $2\times843$ atoms, for the three refinements of Supplementary Table~\ref{tab:crambin}. \textbf{(b)} Mean X--H distance by donor element, with hydrogens assigned through the \texttt{AFIX} parent (79 N--H, 345 C--H, 17 O--H). Dashed lines are averaged neutron distances from the literature. \textbf{(c)} Residual density $F_o-F_c$ at an absolute $\pm0.25$\,e\,\AA$^{-3}$ (green positive, red negative), carved $1.7$\,\AA{} around the model, on a common camera. Voxels above threshold in a $1.7$\,\AA{} shell; $82\,198$ (IAM), $48\,688$ (fragHAR), $49\,852$ (RhoVER). Both aspherical models leave fewer such voxels than the IAM refinement.}
\label{fig:extfig-crambin}
\end{figure}

\subsection{Oligopeptide refinements}\label{si:oligopeptide}
\label{si:oligo-resid}
Gly-Ala (GA), Ala-His-Ala (AHA) and the cyclic hexapeptide Ala$_4$-Pro$_2$ (A4P2) were refined from published high-resolution data~\cite{capelli2014hirshfeld,grabowsky2009transferability,dittrich2002reproducability}. For these systems full HAR is affordable and was used as the quantum-mechanical reference. The IAM, HAR and fragHAR refinements, the last with its hydrogen-bond-extended variants (fragHAR-HB, fragHAR-mHB), are those of the published study~\cite{bergmann2026linear}. The RhoVER refinement of each system was started from the HAR-refined model with the HAR instruction file, so that the refined parameters ($181$, $496$ and $639$ for GA, AHA and A4P2), the restraints and the weighting are those of HAR and only the scattering table differs. The density of the asymmetric unit was predicted whole, and prediction and ten least-squares cycles were repeated for five macrocycles. The models did not change from the second macrocycle onward (largest atomic shift between the last two macrocycles $0.0003$\,\AA). Agreement with HAR was measured by $R_1(\mathrm{gt})$, the RMS deviation of X--H bond lengths from the HAR values, and the residual-density metric $e_\mathrm{gross}$ per atom. Bond lengths were compared to the HAR values per bond, and the residual-density RMS was additionally partitioned by element. Residual-density fractal-dimension distributions were obtained from the $F_\mathrm{o}-F_\mathrm{c}$ cube (Olex2/NoSpherA2 \texttt{residual\_map}, $0.1$\,\AA{} grid) with the NoSpherA2 \texttt{-fractal} analysis. The integrated measure $e_\mathrm{gross}$ was normalized by the number of atoms in the unit cell so that systems of different size are comparable.

\begin{figure}[h!]
\centering
\includegraphics[width=\textwidth]{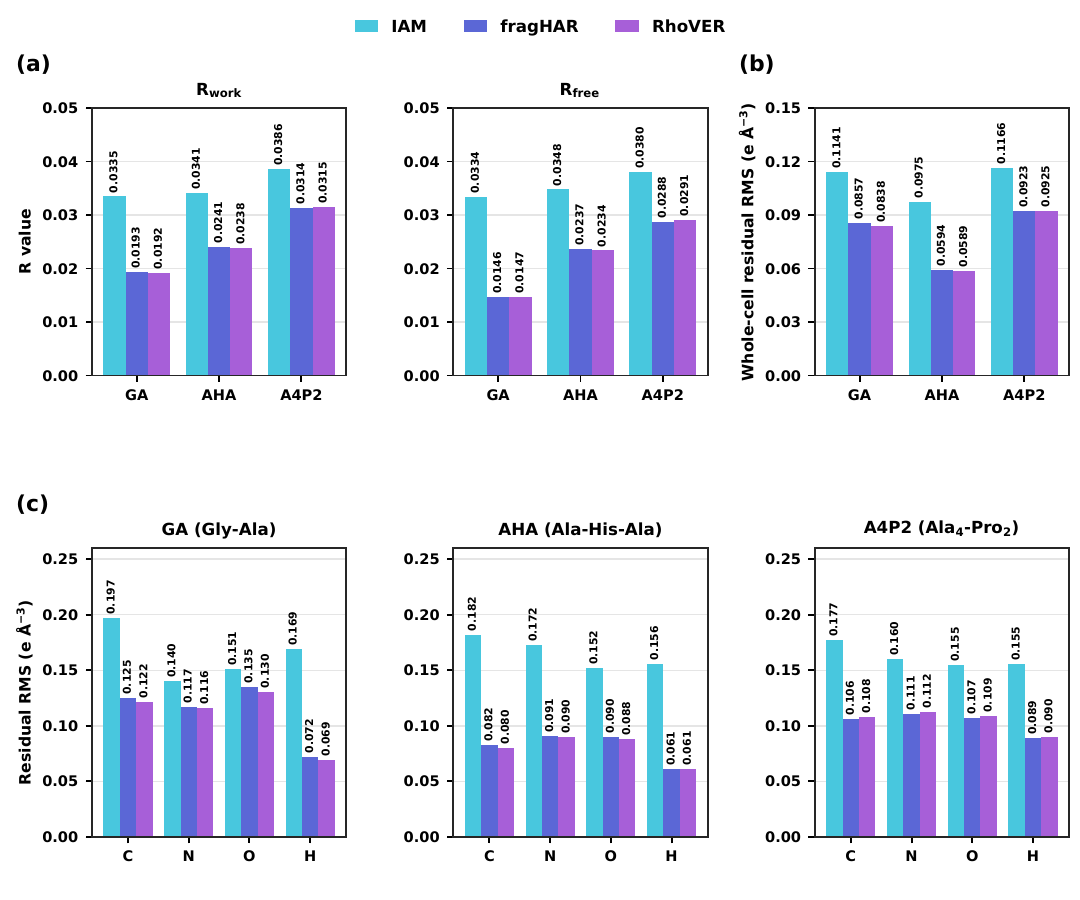}
\caption{\textbf{Oligopeptides: fixed-geometry density comparison.} All panels compare the IAM, fragHAR (the whole-molecule r2SCAN/cc-pVTZ density recomputed at the fragHAR level of theory) and RhoVER on the same HAR-refined geometry and displacement parameters, so that only the scattering density differs (Section~\ref{si:oligo-resid}). \textbf{(a)} Model $R_{\mathrm{work}}$ and $R_{\mathrm{free}}$ at fixed coordinates, with only the scale, bulk solvent and mask optimized. The test set is a deterministic $5\,\%$ hash of the reflection indices shared by all three. These are not refinement $R_1$ values. \textbf{(b)} Root-mean-square $mF_o-DF_c$ residual over the whole unit cell. \textbf{(c)} The same residual RMS resolved by element, as the mean over atoms of the RMS inside a $0.9$\,\AA{} sphere ($0.6$\,\AA{} for hydrogen). RhoVER is below the IAM for every element in all three systems and within $0.005$\,e\,\AA$^{-3}$ of the fragHAR density.}
\label{fig:extfig-oligostats}
\end{figure}

\begin{figure}[h!]
\centering
\includegraphics[width=\textwidth]{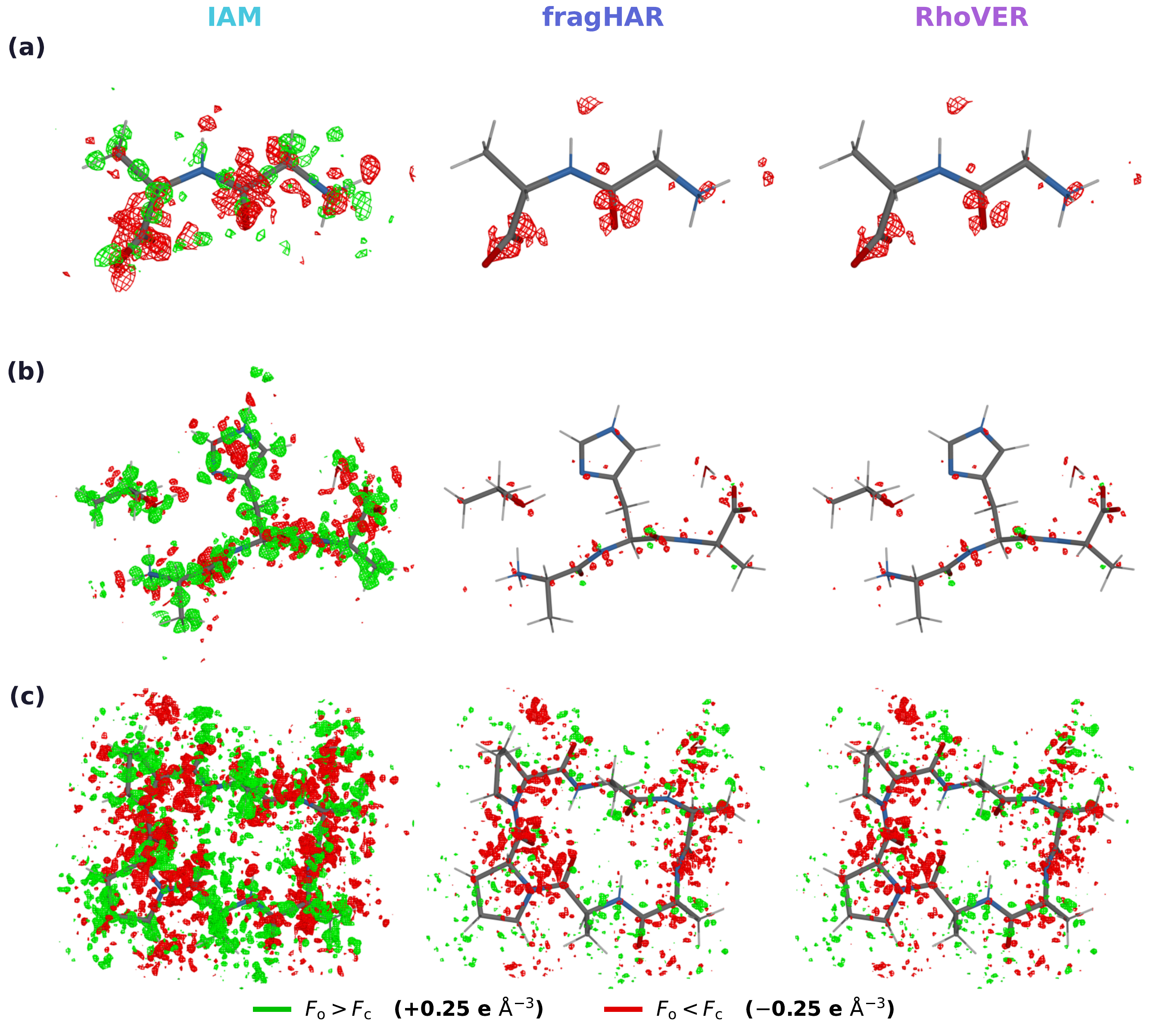}
\caption{\textbf{Oligopeptides: residual electron density under the three densities.} Rows are \textbf{(a)} GA at $0.65$\,\AA, \textbf{(b)} AHA at $0.43$\,\AA{} and \textbf{(c)} A4P2 at $0.38$\,\AA. Columns are the IAM, fragHAR and RhoVER. All nine panels are $mF_o-DF_c$ maps computed on the same HAR-refined geometry and displacement parameters, contoured at an absolute $\pm0.25$\,e\,\AA$^{-3}$ (green positive, red negative) and carved $1.6$\,\AA{} around the model, with one camera per row. The IAM leaves a dense positive shell along every covalent bond, which both aspherical densities remove. The middle and right columns are visually indistinguishable, and the mean residual at heavy-atom bond midpoints agrees between them to $\le0.008$\,e\,\AA$^{-3}$ (Supplementary Table~\ref{tab:oligo_fixedgeom}). The fragHAR column is the whole-molecule r2SCAN/cc-pVTZ density recomputed at the fragHAR level of theory, not a re-run of the fragmented fragHAR procedure.}
\label{fig:extfig-oligoresid}
\end{figure}

Across GA, AHA and A4P2, RhoVER reproduced the HAR/fragHAR $R$ factors and $e_\mathrm{gross}$ with the parameterization of HAR and separated from the IAM (Supplementary Table~\ref{tab:oligo_r}). The IAM underestimated every X--H distance, by $0.12$\,\AA{} on average, whereas RhoVER reproduced the HAR X--H distances with an RMS deviation of $\le0.008$\,\AA{} (Supplementary Table~\ref{tab:oligo_xh}). Evaluated on one fixed model, the spherical IAM left a positive residual at the covalent bond midpoints that RhoVER reduced to the level of the fragHAR density (Supplementary Table~\ref{tab:oligo_fixedgeom}; Supplementary Figs.~\ref{fig:extfig-oligostats} and~\ref{fig:extfig-oligoresid}).

\begin{table}[ht]
  \centering
  \caption{Oligopeptide refinement statistics and residual-density $e_\mathrm{gross}$ per atom (e). The IAM, HAR and fragHAR rows are the published refinements~\cite{bergmann2026linear}. The RhoVER row is refined from the HAR instruction file. The procedure used for the RhoVER $e_\mathrm{gross}$ reproduces the published IAM values ($0.157$, $0.149$ and $0.245$) from the published IAM models.}
  \label{tab:oligo_r}
  \begin{tabular}{llccccc}
    \toprule
    System & Model & $R_1(\mathrm{gt})$ & $wR_2$ & GooF & Parameters & $e_\mathrm{gross}$/atom \\
    \midrule
    GA   & IAM     & 0.0246 & 0.0651 & 1.088 & 131 & 0.157 \\
         & HAR     & 0.0149 & 0.0294 & 1.191 & 181 & 0.109 \\
         & fragHAR & 0.0146 & 0.0287 & 1.167 & 181 & 0.107 \\
         & RhoVER  & 0.0149 & 0.0298 & 1.203 & 181 & 0.109 \\
    \addlinespace
    AHA  & IAM     & 0.0290 & 0.0803 & 1.115 & 351 & 0.149 \\
         & HAR     & 0.0223 & 0.0535 & 1.161 & 496 & 0.115 \\
         & fragHAR & 0.0223 & 0.0536 & 1.158 & 496 & 0.116 \\
         & RhoVER  & 0.0223 & 0.0535 & 1.162 & 496 & 0.116 \\
    \addlinespace
    A4P2 & IAM     & 0.0350 & 0.0949 & 1.054 & 459 & 0.245 \\
         & HAR     & 0.0273 & 0.0623 & 1.191 & 639 & 0.188 \\
         & fragHAR & 0.0273 & 0.0623 & 1.192 & 639 & 0.188 \\
         & RhoVER  & 0.0272 & 0.0622 & 1.189 & 639 & 0.188 \\
    \bottomrule
  \end{tabular}
\end{table}

\begin{table}[ht]
  \centering
  \caption{RMS deviation of X--H bond lengths from HAR (\AA). Values for fragHAR-HB/-mHB (AHA, A4P2) are $0.0072$/$0.0067$ and $0.0025$/$0.0043$. The A4P2 water is excluded so that every model is compared on the same bonds.}
  \label{tab:oligo_xh}
  \begin{tabular}{lccc}
    \toprule
    System & IAM & fragHAR & RhoVER \\
    \midrule
    GA   & 0.128 & 0.0038 & 0.0025 \\
    AHA  & 0.123 & 0.0095 & 0.0078 \\
    A4P2 & 0.122 & 0.0041 & 0.0065 \\
    \bottomrule
  \end{tabular}
\end{table}

The residual-density comparison is collected in Supplementary Table~\ref{tab:oligo_fixedgeom} and Supplementary Figs.~\ref{fig:extfig-oligostats} and~\ref{fig:extfig-oligoresid}. Resolved by element on one common model, the unmodeled density is lower for RhoVER than for the IAM on carbon, nitrogen, oxygen and hydrogen in all three systems (Supplementary Fig.~\ref{fig:extfig-oligostats}c), and within $0.005$\,e\,\AA$^{-3}$ of the fragHAR density for every element. On the same model, the mean residual at the midpoints of the heavy-atom covalent bonds is positive for the IAM ($+0.33$ to $+0.49$\,e\,\AA$^{-3}$) and falls to between $-0.15$ and $+0.12$\,e\,\AA$^{-3}$ for RhoVER, within $0.008$\,e\,\AA$^{-3}$ of the fragHAR density. This residual is bonding density a spherical atom cannot produce, and the maps show it directly as the dense positive shell the IAM leaves along every covalent bond and both aspherical densities remove (Supplementary Fig.~\ref{fig:extfig-oligoresid}).

Displacement parameters are refined freely in the self-refined arms and are not treated identically between them. Hydrogens are isotropic in the IAM and anisotropic in every aspherical arm, so a spherical model can absorb part of its missing bonding density into wider atomic smearing rather than leave it in the map. Every panel of Supplementary Figs.~\ref{fig:extfig-oligostats} and~\ref{fig:extfig-oligoresid} is computed on the HAR-refined coordinates and their displacement parameters, with only the scale, bulk solvent and mask optimized, so neither the atomic positions nor the thermal smearing can adjust to the density being tested. On this fixed model (Supplementary Table~\ref{tab:oligo_fixedgeom}) RhoVER lowers $R_{\mathrm{work}}$ ($0.0335\to0.0192$, $0.0341\to0.0238$, $0.0386\to0.0315$) and the residual RMS ($0.1141\to0.0838$, $0.0975\to0.0589$, $0.1166\to0.0925$\,e\,\AA$^{-3}$) to the level of the fragHAR density, placing the improvement in the aspherical density itself rather than in the coordinates or the displacement parameters refined alongside it.

\begin{table}[htbp]
  \centering
  \small
  \caption{Fixed-geometry density comparison on the HAR-refined model of each oligopeptide. All three scattering densities (IAM; fragHAR, the whole-molecule r2SCAN/cc-pVTZ density recomputed at the fragHAR level of theory; RhoVER) are evaluated on the same coordinates and displacement parameters, with only the scale, bulk solvent and mask are optimized. $R_{\mathrm{work}}$ is the model $R$ factor at fixed coordinates, not a refinement $R_1$. $\Delta\rho$ RMS is the root-mean-square $mF_{\mathrm{o}}-DF_{\mathrm{c}}$ residual over the unit cell. The bond-midpoint value is the mean residual at the midpoints of all heavy-atom covalent bonds (9, 24 and 36 bonds).}
  \label{tab:oligo_fixedgeom}
  \begin{tabular}{llccc}
    \toprule
    System & Density & $R_{\mathrm{work}}$ & $\Delta\rho$ RMS / e\,\AA$^{-3}$ & Bond midpoint / e\,\AA$^{-3}$ \\
    \midrule
    GA   & IAM    & 0.0335 & 0.1141 & $+0.331$ \\
         & fragHAR & 0.0193 & 0.0857 & $-0.151$ \\
         & RhoVER & 0.0192 & 0.0838 & $-0.151$ \\
    \addlinespace
    AHA  & IAM    & 0.0341 & 0.0975 & $+0.486$ \\
         & fragHAR & 0.0241 & 0.0594 & $+0.009$ \\
         & RhoVER & 0.0238 & 0.0589 & $+0.010$ \\
    \addlinespace
    A4P2 & IAM    & 0.0386 & 0.1166 & $+0.383$ \\
         & fragHAR & 0.0314 & 0.0923 & $+0.114$ \\
         & RhoVER & 0.0315 & 0.0925 & $+0.122$ \\
    \bottomrule
  \end{tabular}
\end{table}

\begin{figure}[h!]
\centering
\includegraphics[width=\textwidth]{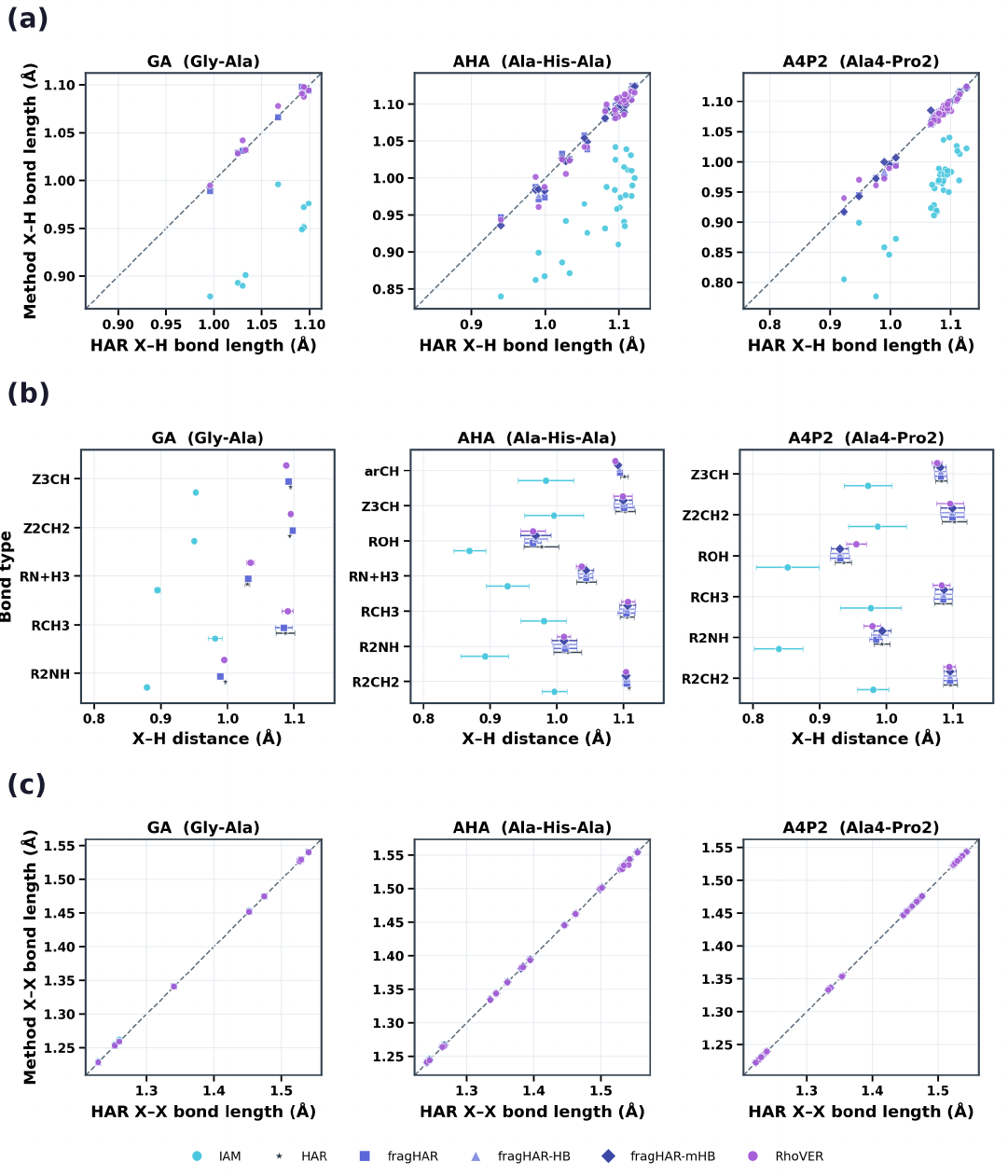}
\caption{\textbf{Oligopeptides: refined bond lengths against the HAR reference.} \textbf{(a)} X--H bond length in each arm against the HAR value, bond by bond. The diagonal is exact agreement. The IAM points lie below the diagonal for every one of the 75 bonds plotted, by $0.013$ to $0.199$\,\AA. \textbf{(b)} Mean X--H distance by bond type, with the bar showing one sample standard deviation within the type, the spread over bonds of that type, not an estimated standard deviation. \textbf{(c)} Heavy-atom bond length against the HAR value. All arms agree with HAR to within $0.003$\,\AA{} on every bond, so heavy-atom geometry is essentially method-independent. Statistics are in Supplementary Table~\ref{tab:oligo_xh}, where the A4P2 water, which is plotted here, is excluded so that every arm is compared on the same bonds.}
\label{fig:extfig-oligogeom}
\end{figure}

\paragraph{Bond geometry}
Supplementary Figure~\ref{fig:extfig-oligogeom} shows the bond-length comparison per system. For every X--H bond, the IAM falls below the HAR diagonal (Supplementary Fig.~\ref{fig:extfig-oligogeom}\textbf{(a)}). The spherical model places hydrogen too close to its parent atom, whereas fragHAR and RhoVER lie close to it. Grouped by bond type (Supplementary Fig.~\ref{fig:extfig-oligogeom}(b)), the IAM shortening is systematic across N--H, C--H and O--H groups, while RhoVER tracks HAR in each category. The heavy-atom (X--X) distances are method-independent (Supplementary Fig.~\ref{fig:extfig-oligogeom}\textbf{(c)}), so the difference is specific to hydrogen.

\begin{figure}[h!]
\centering
\includegraphics[width=\textwidth]{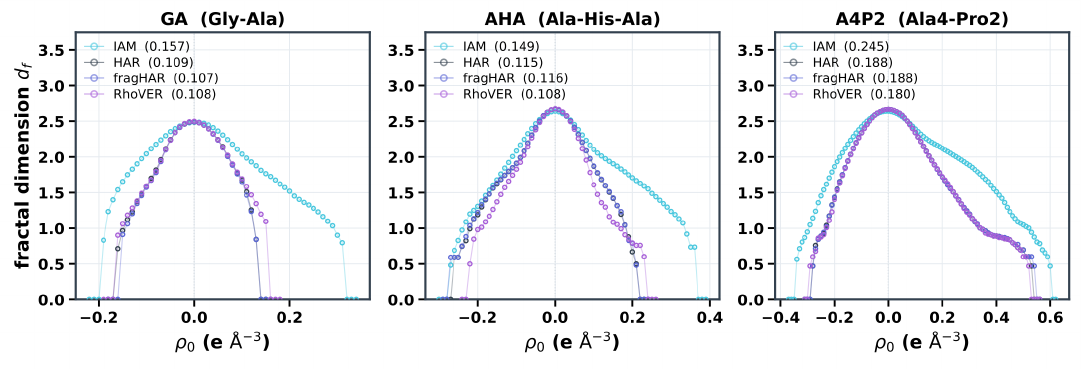}
\caption{\textbf{Oligopeptides: fractal distribution of the residual density.} Fractal dimension $d_f$ against residual density $\rho_0$ for the IAM, HAR, fragHAR and RhoVER refinements of \textbf{(a)} GA, \textbf{(b)} AHA and \textbf{(c)} A4P2. A narrower distribution means less residual density of either sign. The IAM curve is visibly broader in every system while the three aspherical arms superimpose. Legend values are $e_{\mathrm{gross}}$ in electrons per atom in the unit cell, normalized by $Z\times N$. Those of the IAM, HAR and fragHAR refinements equal the values published by Bergmann \textit{et al.}~\cite{bergmann2026linear}. The HAR and fragHAR curves are computed from the deposited structure factors. For GA and AHA, whose deposited files hold amplitudes only, the phases were calculated from the published model with the RhoVER table.}
\label{fig:extfig-oligofractal}
\end{figure}

\paragraph{Fractal dimension}
The fractal-dimension distribution $d_f(\rho_0)$ characterizes the whole residual map rather than a sampled point, and is shown for all three oligopeptides in Supplementary Fig.~\ref{fig:extfig-oligofractal}. The IAM distribution is visibly broader on every system. It extends to larger $|\rho_0|$, i.e.\ the spherical model leaves more high residual density in the cell. HAR, fragHAR and RhoVER give near-superimposable, narrower distributions. The integrated measure follows the same ordering ($e_\mathrm{gross}$ per atom, legend) with $0.157$, $0.149$ and $0.245$\,e for the IAM on GA, AHA and A4P2, against $0.109$, $0.116$ and $0.188$\,e for RhoVER, $0.109$, $0.115$ and $0.188$\,e for HAR and $0.107$, $0.116$ and $0.188$\,e for fragHAR. RhoVER is therefore level with the HAR and fragHAR references on this metric, confirming at the level of the full map what the bond-midpoint residuals show locally.

\subsection{RhoVER and fragHAR densities at one level of theory}\label{si:samelevel}

The fragHAR tables compared with RhoVER in the preceding sections were computed with r2SCAN/cc-pVTZ, whereas RhoVER-AE was trained on $\omega$B97M-V/def2-TZVPD densities, so those comparisons combine the error of fragmentation with the difference between the two functionals. Here the two methods are compared at one level of theory, $\omega$B97M-V/def2-TZVPD, against the quantity that fragHAR approximates, the Kohn--Sham density of the whole protein at that level. The comparison uses no diffraction data and no refinement.

\paragraph{Systems}
The systems are the ten smallest proteins of the mini-protein test set 
($251$--$382$ atoms, $5\,760$--$9\,212$ basis functions in def2-TZVPD, net charges $-5$ to $+3$) and crambin. The mini-proteins are PDB chains capped with acetyl and $N$-methyl groups, protonated and geometry-optimized, and contain only H, C, N, O and S. For crambin we used one conformer of the model with every X--H distance at its neutron value on which Fig.~\ref{fig:refinement}(d) is calculated.

\paragraph{Densities}
The reference density was computed for each whole protein with GPU4PySCF~\cite{sun2020pyscf, wu2024gpu4pyscf, li2025gpu4pyscf} at the all-electron $\omega$B97M-V/def2-TZVPD level~\cite{mardirossian2016wb97mv, weigend2005def2, rappoport2010property} with exact Coulomb and exchange, without density fitting, on the level-3 Becke grid of PySCF~\cite{becke1988multicenter}, to $10^{-7}$\,$E_\mathrm{h}$ in the energy and $3\times10^{-5}$ in the orbital gradient ($5\times10^{-7}$ and $5\times10^{-5}$ for crambin, $10^{-9}$\,$E_\mathrm{h}$ for 9MZ7). Every other density was evaluated on the same grid points. For fragHAR the protein was divided into one capped fragment per residue ($228$ fragments for the ten mini-proteins, $46$ for crambin) by the rule of the fragHAR study. The atoms within two covalent bonds of the residue are kept and the atoms at the third bond are replaced by hydrogen at $1.094$\,\AA{}~\cite{bergmann2020fraghar, bergmann2026linear}. The fragHAR code distributed with Olex2 1.5, run on the same structures, gives the same fragments atom for atom once the length of its capping X--H bond is corrected (the distributed code places the hydrogen at $1/1.094 = 0.914$\,\AA, which changes the protein density by an nMAE of $0.048\,\%$). Fragment charges were assigned from the Lewis structure of each fragment. The Kohn--Sham density of every fragment was computed at $\omega$B97M-V/def2-TZVPD (GPU4PySCF, density fitting), and the fragment densities were recombined as in fragHAR. Each fragment contributes $\sum_{a\in\mathrm{residue}} w_a\rho_\mathrm{fragment}$ within $7$\,\AA{} of the residue, with Hirshfeld weights $w_a$ from spherically averaged free atoms at the same level~\cite{hirshfeld1977bonded}. In fragHAR-HB, the variant recommended by the fragHAR study, every oxygen or nitrogen acceptor of another residue that lies within the sum of the van der Waals radii minus $0.4$\,\AA{} of a polar hydrogen of the residue is added to the fragment together with its bonded atoms, and the next shell is replaced by hydrogen (102 of the 228 fragments, 25 of the 46 crambin fragments, gained an acceptor; 9I9A has no hydrogen bond between residues). The fragments were generated with the Olex2 code. The code adds an acceptor once for each polar hydrogen that reaches it, and these duplicate atoms (6 fragments) were removed. Three acceptor groups carry a charge that the residue charge assigned by the code does not include, giving an odd number of electrons. Their fragments were given the closed-shell charge of their Lewis structure. RhoVER-AE predicted the density of each whole protein on the same grid in one forward pass. To separate the effect of fragmentation from the error of the model, RhoVER-AE also predicted every fragment of the fragHAR set, and these densities were recombined in the same way (RhoVER-AE, stitched). To relate the comparison to the published fragHAR settings, the fragments were also computed with ORCA 6.1.1~\cite{neese2020orca} from the input that NoSpherA2 writes for fragHAR with r2SCAN/cc-pVTZ~\cite{furness2020r2scan, dunning1989gaussian}, and compared with a whole-protein r2SCAN/cc-pVTZ density of each mini-protein.

\paragraph{Error measures}
The all-electron NMAE is dominated by the core, so it is also given over the valence points, those more than $0.5$\,bohr from every non-hydrogen nucleus, and relative to the bonding density. The deformation NMAE divides the same error by $\sum_i w_i|\rho_{\mathrm{ref},i} - \rho_{\mathrm{IAM},i}|$, where the IAM density is the sum of the spherical free atoms at $\omega$B97M-V/def2-TZVPD. Structure factors of the isolated protein were computed from each density to $d = 0.5$\,\AA{} in a P1 box with a non-uniform fast Fourier transform on the grid points~\cite{barnett2019finufft}, and compared through $R_\mathrm{amp} = \sum||F|-|F_\mathrm{ref}|| / \sum|F_\mathrm{ref}|$ and $R_\mathrm{vec} = \sum|F-F_\mathrm{ref}| / \sum|F_\mathrm{ref}|$, $F(000)$ excluded.

\begin{table}[ht]
  \centering
  \small
  \caption{Electron densities at one level of theory: error of each density against the whole-protein $\omega$B97M-V/def2-TZVPD density of the same system (\%). fragHAR and fragHAR-HB use $\omega$B97M-V/def2-TZVPD fragments. RhoVER-AE predicts the whole protein. Ratio, fragHAR NMAE divided by RhoVER-AE NMAE. 1EJG is crambin. The median is over the eleven systems. The other error measures are in Supplementary Table~\ref{tab:samelevel_measures}.}
  \label{tab:samelevel_systems}
  \setlength{\tabcolsep}{5pt}
  \begin{tabular}{lrrrcccc}
    \toprule
     & & & & \multicolumn{3}{c}{NMAE} & \\
    \cmidrule(lr){5-7}
    System & Atoms & Charge & Fragments & fragHAR & fragHAR-HB & RhoVER-AE & Ratio \\
    \midrule
    9MZ7 & 251 & $+$3 & 15 & 0.460 & 0.458 & 0.255 & 1.80 \\
    3C03 & 276 & $+$3 & 17 & 0.623 & 0.529 & 0.258 & 2.42 \\
    6HIX & 292 & 0 & 28 & 0.754 & 0.648 & 0.190 & 3.96 \\
    3C00 & 316 & $+$3 & 19 & 0.639 & 0.562 & 0.267 & 2.39 \\
    9MMJ & 325 & $+$3 & 19 & 0.534 & 0.498 & 0.238 & 2.24 \\
    2HM3 & 328 & $-$1 & 25 & 0.526 & 0.468 & 0.227 & 2.32 \\
    6EKL & 337 & $+$3 & 22 & 0.445 & 0.399 & 0.258 & 1.73 \\
    9I9A & 362 & 0 & 30 & 0.290 & 0.290 & 0.154 & 1.88 \\
    2QME & 366 & $-$5 & 24 & 0.537 & 0.491 & 0.268 & 2.00 \\
    4TTO & 382 & 0 & 29 & 0.621 & 0.547 & 0.207 & 3.00 \\
    \addlinespace
    1EJG & 642 & 0 & 46 & 0.611 & 0.545 & 0.230 & 2.66 \\
    \addlinespace
    Median (11) & & & & 0.537 & 0.498 & 0.238 & 2.32 \\
    \bottomrule
  \end{tabular}
\end{table}

\begin{table}[ht]
  \centering
  \small
  \caption{Error measures (medians, \%) and the electron count of each density minus the number of electrons ($\Delta N$, e). NMAE over all grid points and over the valence points (more than $0.5$\,bohr from every non-hydrogen nucleus). Deformation NMAE, the same error divided by $\sum w|\rho_\mathrm{ref}-\rho_\mathrm{IAM}|$, $R_\mathrm{amp}$ and $R_\mathrm{vec}$, amplitude and complex structure-factor errors to $d = 0.5$\,\AA. Recombined from capped residue fragments. Medians over the eleven systems (ten mini-proteins and crambin) for the comparisons at $\omega$B97M-V/def2-TZVPD and over the ten mini-proteins for those at r2SCAN/cc-pVTZ, for which crambin has no whole-protein density.}
  \label{tab:samelevel_measures}
  \setlength{\tabcolsep}{3.5pt}
  \begin{tabular}{lcccccc}
    \toprule
    Density & NMAE & Valence & Deformation & $R_\mathrm{amp}$ & $R_\mathrm{vec}$ & $\Delta N$ \\
    \midrule
    \multicolumn{7}{l}{\textit{Against the whole-protein $\omega$B97M-V/def2-TZVPD density}} \\
    fragHAR ($\omega$B97M-V/def2-TZVPD fragments) & 0.537 & 0.719 & 4.53 & 0.117 & 0.184 & $+$0.64 \\
    fragHAR-HB ($\omega$B97M-V/def2-TZVPD fragments) & 0.498 & 0.669 & 4.00 & 0.090 & 0.142 & $+$1.59 \\
    RhoVER-AE, stitched (same fragments) & 0.579 & 0.771 & 4.90 & 0.124 & 0.193 & $-$0.11 \\
    RhoVER-AE, whole protein & 0.238 & 0.314 & 1.95 & 0.047 & 0.071 & $-$0.80 \\
    \addlinespace
    \multicolumn{7}{l}{\textit{Against the stitched $\omega$B97M-V/def2-TZVPD density}} \\
    RhoVER-AE, stitched & 0.149 & 0.192 & 1.20 & 0.035 & 0.052 & $-$0.11 \\
    \addlinespace
    \multicolumn{7}{l}{\textit{Against the whole-protein r2SCAN/cc-pVTZ density}} \\
    fragHAR, ORCA (published settings) & 0.522 & 0.699 & 4.30 & 0.120 & 0.189 & $+$0.61 \\
    fragHAR-HB, ORCA (published settings) & 0.492 & 0.660 & 3.87 & 0.092 & 0.144 & $+$1.48 \\
    fragHAR, GPU4PySCF & 0.521 & 0.697 & 4.29 & 0.119 & 0.187 & $+$0.61 \\
    \addlinespace
    \multicolumn{7}{l}{\textit{Between the two whole-protein densities}} \\
    r2SCAN/cc-pVTZ against $\omega$B97M-V/def2-TZVPD & 0.727 & 0.907 & 5.65 & 0.164 & 0.219 & 0.00 \\
    \bottomrule
  \end{tabular}
\end{table}

\DeclareRobustCommand{\slkey}[2]{\raisebox{-0.12em}{\includegraphics[height=0.82em]{figures/ExtendedFigures/ExtFig#1/keys/#2.pdf}}}
\begin{figure}[h!]
  \centering
  \includegraphics[width=\linewidth]{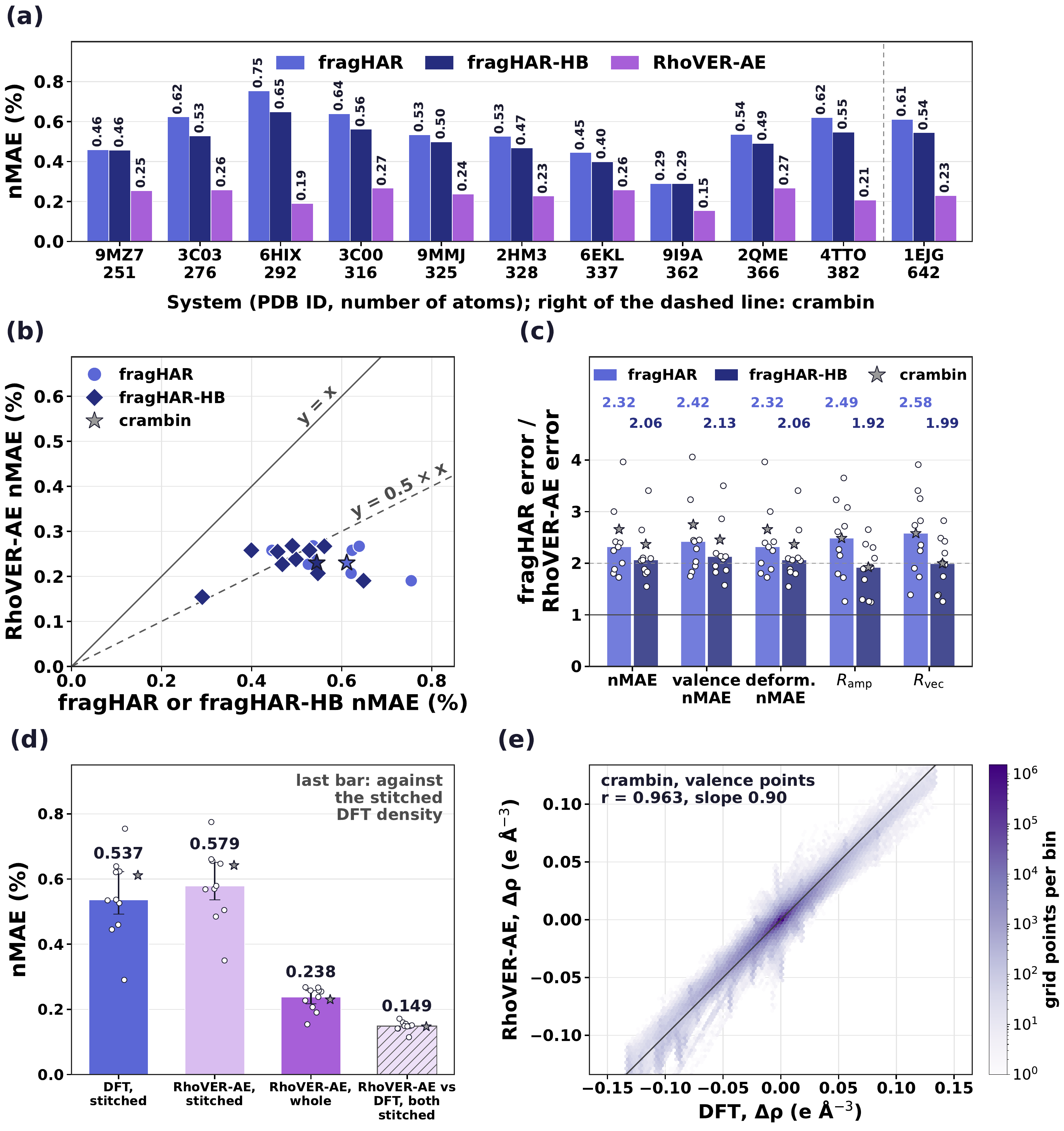}
  \caption{\textbf{RhoVER-AE and fragHAR at one level of theory.} Every density is compared with the whole-protein $\omega$B97M-V/def2-TZVPD density of the same system. \textbf{(a)}~NMAE of fragHAR~\slkey{36}{bar-fraghar} and fragHAR-HB~\slkey{36}{bar-fraghar-hb}, from capped residue fragments computed at $\omega$B97M-V/def2-TZVPD (the level of the reference) and recombined by the Hirshfeld scheme of fragHAR, and of RhoVER-AE~\slkey{36}{bar-rhover}, predicted for the whole protein. Ten mini-proteins and crambin (right of the dashed line), labeled with the PDB ID and the number of atoms. \textbf{(b)}~RhoVER-AE NMAE against that of fragHAR~\slkey{36}{circle-fraghar} and fragHAR-HB~\slkey{36}{diamond-fraghar-hb}, one point per system; crambin as stars in the color of the method (\slkey{36}{star-fraghar}, \slkey{36}{star-fraghar-hb}). Solid line~\slkey{36}{line-solid} is $y = x$, equal error. Dashed line~\slkey{36}{line-dashed} is $y = 0.5\times x$, half the fragHAR error. \textbf{(c)}~fragHAR error divided by RhoVER-AE error for five error measures. The medians over the eleven systems for fragHAR~\slkey{36}{barc-fraghar} and fragHAR-HB~\slkey{36}{barc-fraghar-hb} (bars and numbers), mini-proteins~\slkey{36}{dot-open}, crambin~\slkey{36}{star-grey}. The solid~\slkey{36}{line-one} and dashed~\slkey{36}{line-two} lines mark ratios of one and two. \textbf{(d)}~Whole and stitched densities against the whole-protein DFT density with  fragHAR~\slkey{36}{bar-fraghar} (DFT, stitched), RhoVER-AE on the same fragments recombined in the same way~\slkey{36}{bar-rhover-stitched} (stitched) and RhoVER-AE on the whole protein~\slkey{36}{bar-rhover}. The hatched bar~\slkey{36}{bar-hatched} is RhoVER-AE stitched against DFT stitched, RhoVER-AE's own error on the fragments. Medians over the eleven systems with interquartile ranges~\slkey{36}{errorbar}; mini-proteins~\slkey{36}{dot-open}, crambin~\slkey{36}{star-grey}. \textbf{(e)}~For Crambin, $\Delta\rho$, the whole minus the stitched density, for RhoVER-AE against $\Delta\rho$ for DFT at the valence grid points; color is the number of grid points per bin and the line~\slkey{36}{line-equal} marks equality.}
  \label{fig:samelevel_accuracy}
\end{figure}

\paragraph{Accuracy at one level of theory}
Against the whole-protein density, the RhoVER-AE density has a median NMAE of $0.238\,\%$ ($0.154$--$0.268\,\%$) on the eleven systems and fragHAR at the same level $0.537\,\%$ ($0.290$--$0.754\,\%$; Supplementary Table~\ref{tab:samelevel_systems}, Supplementary Fig.~\ref{fig:samelevel_accuracy}(a),(b)). RhoVER-AE is the closer of the two on all eleven systems, by a factor of $2.32$ ($1.73$--$3.96$). The ordering is the same on the valence points (factor $2.42$), relative to the bonding density ($2.32$; fragHAR misses $4.53\,\%$ of the deformation density and RhoVER-AE $1.95\,\%$) and in the structure factors ($R_\mathrm{amp}$ $2.49$, $R_\mathrm{vec}$ $2.58$), each time on all eleven systems (Supplementary Table~\ref{tab:samelevel_measures}, Supplementary Fig.~\ref{fig:samelevel_accuracy}(c)). For crambin, the largest system and the protein of the refinements above, the NMAE is $0.230\,\%$ for RhoVER-AE and $0.611\,\%$ for fragHAR (factor $2.66$). The hydrogen-bond capping of fragHAR-HB lowers the fragHAR error by a factor of $1.12$ in NMAE and $1.35$ in $R_\mathrm{amp}$ (ten of eleven systems; 9I9A is unchanged), to $0.498\,\%$. RhoVER-AE remains the closer on all eleven systems, by $2.06$ ($1.55$--$3.41$) in NMAE and $1.92$ in $R_\mathrm{amp}$ (crambin: $0.545\,\%$ for fragHAR-HB, factor $2.37$). The recombined fragHAR density contains $0.64$ more electrons than the protein (median; $1.59$ for fragHAR-HB) and the RhoVER-AE density $0.80$ fewer. Scaling each density to the correct number of electrons changes its NMAE by less than $0.03$ percentage points ($0.543$ and $0.236\,\%$), so the difference between the two methods is not an electron-count effect.

\paragraph{Whole and stitched densities}
RhoVER-AE run on the fragHAR fragments and recombined in the same way gives $0.579\,\%$, on all eleven systems slightly above fragHAR (factor $1.07$, $1.03$--$1.21$), by about its own error on the isolated fragments ($0.149\,\%$ against the fragment DFT densities; Supplementary Fig.~\ref{fig:samelevel_accuracy}(d)). Fragmentation therefore costs RhoVER-AE what it costs DFT, and the whole-protein prediction is closer than the stitched one by a factor of $2.48$ ($1.88$--$4.07$; all eleven systems). The difference between the whole and the stitched density, which contains the polarization and charge transfer between residues that the capped fragments miss, is reproduced by RhoVER-AE. Its whole-minus-stitched density correlates with that of DFT with $r = 0.963$ ($0.936$--$0.989$) on the valence points and $r = 0.952$ in the structure factors, with a slope of $0.91$, and removes $68\,\%$ ($53$--$82\,\%$) of $\sum_i w_i|\Delta\rho_\mathrm{DFT}|$, measured as $1-\sum_i w_i|\Delta\rho_\mathrm{RhoVER}-\Delta\rho_\mathrm{DFT}|/\sum_i w_i|\Delta\rho_\mathrm{DFT}|$. For crambin alone these values are $r = 0.963$, a slope of $0.90$ and $68\,\%$ (Supplementary Fig.~\ref{fig:samelevel_accuracy}(e)). The advantage of RhoVER-AE thus comes from predicting the whole molecule, not from a more accurate density of each fragment.

\paragraph{The published settings}
With the published fragHAR settings, ORCA and r2SCAN/cc-pVTZ, fragHAR and fragHAR-HB give $0.522$ and $0.492\,\%$ against the whole-protein r2SCAN/cc-pVTZ density. GPU4PySCF fragments at the same level give $0.521\,\%$, and the ORCA and GPU4PySCF fragHAR densities differ from each other by $0.016\,\%$ (Supplementary Table~\ref{tab:samelevel_measures}). Each method compared with the DFT of its own level, RhoVER-AE is the closer on all ten mini-proteins, by $2.21$ ($1.68$--$3.84$) against fragHAR and $2.01$ ($1.52$--$3.32$) against fragHAR-HB. The two whole-protein densities differ from each other by $0.727\,\%$, more than either method differs from the reference at its own level.

\begin{figure}[h!]
  \centering
  \includegraphics[width=\linewidth]{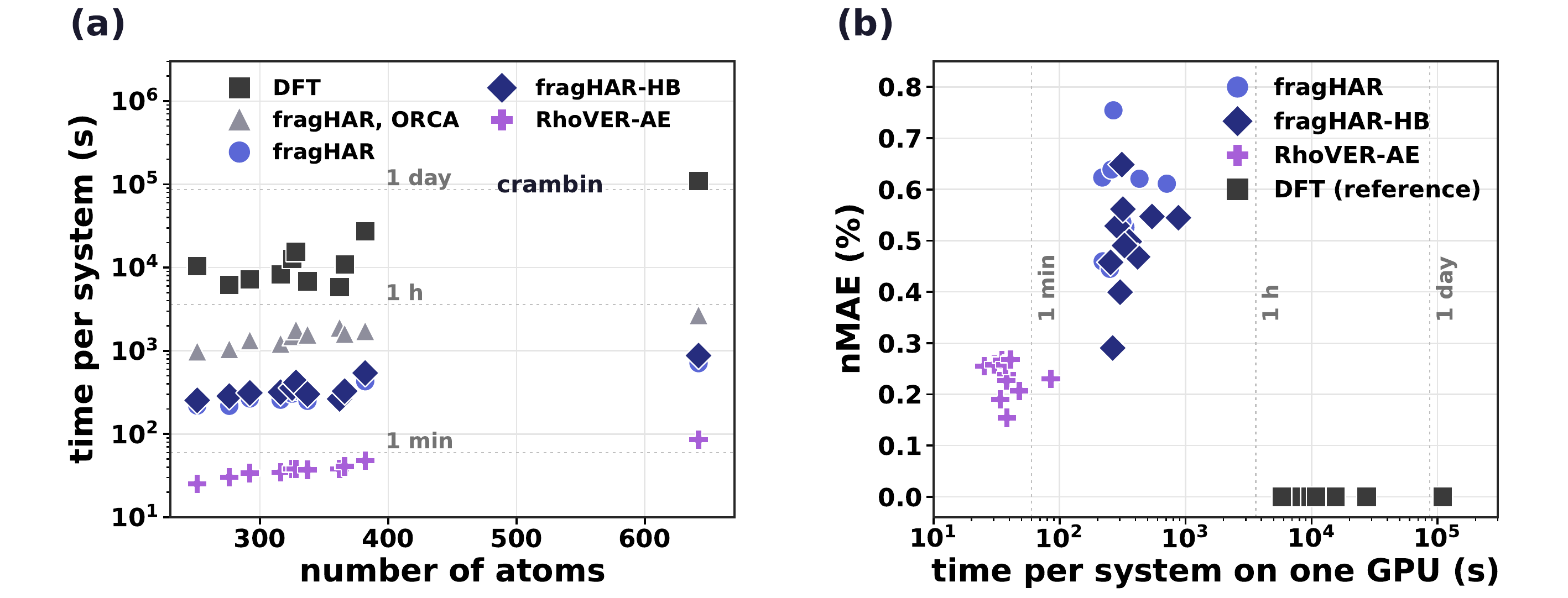}
  \caption{\textbf{Computing time.} \textbf{(a)}~Time per system against the number of atoms: the whole-protein $\omega$B97M-V/def2-TZVPD SCF~\slkey{37}{square-dft}; fragHAR~\slkey{37}{circle-fraghar} and fragHAR-HB~\slkey{37}{diamond-fraghar-hb} with $\omega$B97M-V/def2-TZVPD fragments; RhoVER-AE, grid generation and prediction~\slkey{37}{plus-rhover}, each on one NVIDIA H100 GPU. fragHAR with ORCA at the published r2SCAN/cc-pVTZ settings~\slkey{37}{triangle-orca}, in CPU core-seconds (one core per fragment). The rightmost points are crambin. The dotted lines~\slkey{37}{line-time} mark 1~min, 1~h and 1~day. \textbf{(b)}~NMAE against the whole-protein DFT density versus the time on one GPU for fragHAR~\slkey{37}{circle-fraghar}, fragHAR-HB~\slkey{37}{diamond-fraghar-hb} and RhoVER-AE~\slkey{37}{plus-rhover}. The DFT reference~\slkey{37}{square-dft} is drawn at zero error. Values in Supplementary Table~\ref{tab:samelevel_timing}.}
  \label{fig:samelevel_timing}
\end{figure}

\paragraph{Computing time}
Supplementary Table~\ref{tab:samelevel_timing} and Supplementary Fig.~\ref{fig:samelevel_timing} give the time to obtain each density. Except for ORCA, all timings were measured on one NVIDIA H100 80GB GPU. Grid generation and prediction of the whole-protein density take $25$--$85$\,s with RhoVER-AE (median $38$\,s; about $122\,000$ grid points per second), the upper end being crambin with $7.7$ million grid points. fragHAR at the same level, with all fragments on the same GPU, takes $218$--$710$\,s (median $273$\,s), $6.7$ to $9.0$ times longer than RhoVER-AE (median $7.9$), and fragHAR-HB $254$--$877$\,s. At the published settings the ORCA calculations take $48$--$84$\,s per fragment on one CPU core and $986$--$2\,693$ core-seconds per system. The whole-protein SCF took $1.6$--$30.5$\,h ($13$--$26$ cycles of $7$--$92$\,min on shared nodes. The upper end is crambin), $152$ to $1\,287$ times the RhoVER-AE time (median $267$). RhoVER-AE thus gives the closer density in about one eighth of the time of fragHAR on the same hardware (Supplementary Fig.~\ref{fig:samelevel_timing}(b)). Both methods parallelize, fragHAR over fragments, RhoVER-AE over blocks of grid points.

\begin{table}[ht]
  \centering
  \small
  \caption{Computing time per system. Whole-protein DFT: SCF of the $\omega$B97M-V/def2-TZVPD density with exact Coulomb and exchange (hours; SCF cycles in parentheses; 9MZ7 was converged to $10^{-9}$\,$E_\mathrm{h}$, the others to $10^{-7}$\,$E_\mathrm{h}$ and crambin to $5\times10^{-7}$\,$E_\mathrm{h}$). fragHAR and fragHAR-HB: all fragments in sequence at $\omega$B97M-V/def2-TZVPD, including the evaluation of each fragment density on the protein grid and its partition (s). ORCA: sum over fragments of the r2SCAN/cc-pVTZ calculation, one CPU core per fragment, as NoSpherA2 runs it (core-seconds). RhoVER-AE: grid generation and prediction of the whole-protein density (s; loading the model, about $30$\,s once per job, excluded). Ratio, fragHAR time divided by RhoVER-AE time. Basis, number of def2-TZVPD basis functions; 1EJG is crambin. Except for ORCA, every time is on one NVIDIA H100 80GB GPU.}
  \label{tab:samelevel_timing}
  \setlength{\tabcolsep}{4.5pt}
  \begin{tabular}{lrrrrrrrr}
    \toprule
    System & Atoms & Basis & DFT (h) & fragHAR & fragHAR-HB & ORCA & RhoVER-AE & Ratio \\
    \midrule
    9MZ7 & 251 & 5760 & 2.9 (26) & 220 & 254 & 986 & 25 & 8.7 \\
    3C03 & 276 & 6171 & 1.7 (13) & 218 & 286 & 1049 & 30 & 7.2 \\
    6HIX & 292 & 6775 & 2.0 (13) & 267 & 312 & 1340 & 34 & 7.9 \\
    3C00 & 316 & 7075 & 2.3 (14) & 258 & 318 & 1218 & 35 & 7.4 \\
    9MMJ & 325 & 7629 & 3.5 (14) & 306 & 357 & 1509 & 38 & 8.1 \\
    2HM3 & 328 & 8017 & 4.3 (14) & 333 & 416 & 1788 & 38 & 8.8 \\
    6EKL & 337 & 7762 & 1.9 (14) & 251 & 302 & 1571 & 37 & 6.7 \\
    9I9A & 362 & 8531 & 1.6 (13) & 273 & 264 & 1897 & 38 & 7.1 \\
    2QME & 366 & 8790 & 3.0 (14) & 314 & 327 & 1604 & 41 & 7.7 \\
    4TTO & 382 & 9212 & 7.6 (14) & 430 & 542 & 1734 & 48 & 9.0 \\
    \addlinespace
    1EJG & 642 & 15\,180 & 30.5 (20) & 710 & 877 & 2693 & 85 & 8.3 \\
    \bottomrule
  \end{tabular}
\end{table}

\paragraph{Consequence for the crambin refinement}
To test whether the whole-molecule density changes the crambin refinement, a RhoVER-AE table was built from whole-protein predictions, one for each of the four conformer sets that the 65 fragments use for their neighbors, with every other setting of the stitched table unchanged. Both tables were computed at the converged geometry of the riding RhoVER refinement of Supplementary Table~\ref{tab:crambin_neutron}, and that refinement was continued from its converged model with each table. $R_1(\mathrm{gt})$ is $0.05341$ with the whole-molecule table and $0.05342$ with the stitched one (paired bootstrap $-5\times10^{-6}$, $95\,\%$ interval $(-27$ to $+18)\times10^{-6}$), and $e_\mathrm{gross}$ is $0.3184$ and $0.3187$\,e per atom (Supplementary Table~\ref{tab:crambin_whole_table}). The residual density at the fragment boundaries (the peptide C--N midpoints) and at the hydrogen bonds is the same with both tables, the non-hydrogen atoms move by $0.0003$\,\AA{} (r.m.s.), and the per-fragment renormalization of the stitched table makes no difference either. The difference between the whole and the stitched density, about $0.5\,\%$ in NMAE, is therefore below what the crambin data resolve, and the refinements above are not affected by the fragmentation.

\begin{table}[ht]
  \centering
  \caption{Crambin refined with a stitched and with a whole-molecule RhoVER-AE table: ten Gauss--Newton cycles with the fragHAR weighting and solvent mask and every X--H at its neutron distance. The 65 capped fragments stitched together in 'Stitched', each renormalized to its electron count as in the tables above, and the same without renormalization; both tables are at the converged geometry of the riding RhoVER refinement of Supplementary Table~\ref{tab:crambin_neutron}, from which each refinement starts. 'Whole molecule' one prediction of the whole protein per conformer set. $R_1$ to five decimals from the structure factors; $e_\mathrm{gross}$ per atom (e).}
  \label{tab:crambin_whole_table}
  \begin{tabular}{lccccc}
    \toprule
    RhoVER-AE table & $R_1(\mathrm{gt})$ & $R_1(\mathrm{all})$ & $wR_2$ & GooF & $e_\mathrm{gross}$ \\
    \midrule
    Stitched, renormalized per fragment & 0.05342 & 0.05928 & 0.1595 & 0.9588 & 0.3187 \\
    Stitched, not renormalized & 0.05341 & 0.05928 & 0.1595 & 0.9588 & 0.3186 \\
    Whole molecule & 0.05341 & 0.05928 & 0.1594 & 0.9586 & 0.3184 \\
    \bottomrule
  \end{tabular}
\end{table}

\subsection{6KJ1 refinement}\label{si:6kj1}

The FUS(37--42) SYSGYS hexapeptide (PDB~6KJ1) was determined by 200\,kV microcrystal electron diffraction at $0.65$\,\AA{} in space group $P2_1$~\cite{zhou2019programming}. The asymmetric unit holds one peptide and one ordered water, 88 atoms of which 48 are non-hydrogen, and all refinements used the same 5475 reflections (6.478--0.650\,\AA). The deposited model was refined with \texttt{olex2.refine} (Olex2 1.5, NoSpherA2) against $F^{2}$ with \texttt{WGHT 0.1 0}, ten least-squares cycles per round and no solvent mask, under two scattering models that were otherwise identical (68 constraints, 859 restraints, 475 parameters; byte-identical starting model and reflection file). The independent-atom model (IAM) used tabulated spherical electron scattering factors. For RhoVER, the all-electron density of the whole molecule was predicted in a single forward pass (88 atoms, no fragmentation) on a PySCF level-3 grid, Hirshfeld-partitioned into atomic form factors, and converted to electron scattering factors through the Mott--Bethe relation, $f_e(s)=0.023934\,[Z-f_x(s)]/s^{2}$. The density was re-predicted on the updated geometry in each of ten outer rounds, and the refinement was continued until converged, $R_1$ and the hydrogen-bond geometry being unchanged from the third round onward. A refinement against the converged DFT density of the asymmetric unit ($\omega$B97M-V/def2-TZVPD, the level of theory of the RhoVER-AE training data), taken through the same partitioning and conversion, was run in the same way. Hydrogen directions were generated by \texttt{AFIX} groups with X--H distances restrained to neutron internuclear values, except for the Tyr38 hydroxyl proton, which was free-positional with only its O--H distance restrained ($0.983$\,\AA), so that its angle and torsion were determined by the data. The deposited REFMAC model and an AQuaRef refinement (\texttt{qr.refine} with AIMNet2 restraints~\cite{zubatyuk2025aquaref}) served as references.

\begin{figure}[h!]
  \centering
  \includegraphics[width=\linewidth]{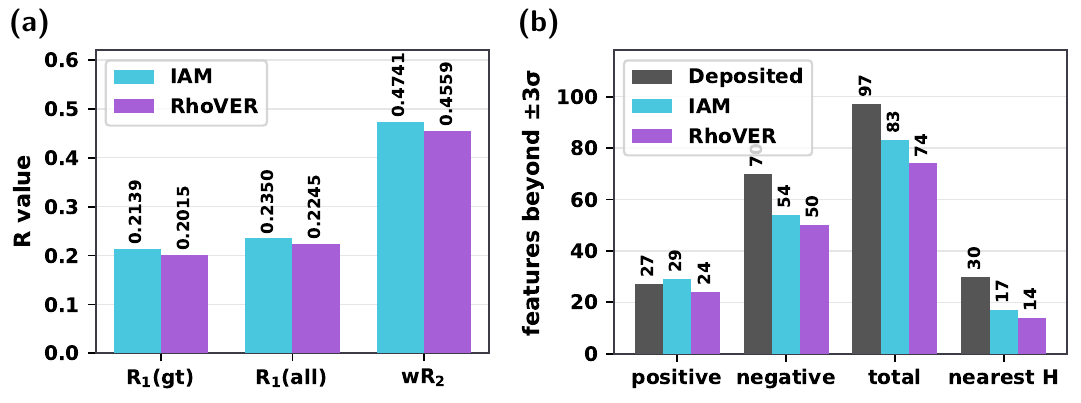}
  \caption{Refinement metrics and residual density for 6KJ1.
  \textbf{(a)}~Olex2 agreement factors $R_1$ for observed reflections ($I>2\sigma(I)$), $R_1$ for all reflections and $wR_2$ for the IAM and RhoVER refinements, each computed with that model's own scattering factors; both refinements use the same data, weighting scheme, restraints and parameterization. \textbf{(b)}~Connected features of the $mF_\mathrm{o}-DF_\mathrm{c}$ map beyond $\pm3\,\sigma$, counted once per molecule, for the deposited model, the IAM refinement and the RhoVER refinement: positive and negative features, their total, and the number whose nearest atom is a hydrogen. Each map is phased by its own model and calculated with spherical electron scattering factors.}
  \label{fig:6kj1_metrics}
\end{figure}

Refined against the same data with the same restraints and parameterization, RhoVER fits the diffraction data better than the IAM on every agreement factor (Supplementary Table~\ref{tab:6kj1_short_stats}; Supplementary Fig.~\ref{fig:6kj1_metrics}(a)). $R_1$ for the observed reflections falls from $0.2139$ to $0.2015$ ($-0.0124$), $R_1$ over all reflections from $0.2350$ to $0.2245$ ($-0.0105$) and the weighted $wR_2$ from $0.4741$ to $0.4559$ ($-0.0182$), and the goodness of fit moves from $2.808$ to $2.681$, closer to unity. The improvement is consistent across the three factors, $1.0$--$1.8$ percentage points, and comes only from the scattering model, since the data, weighting scheme, restraints and number of parameters are identical in the two refinements. A paired bootstrap over reflections gives a difference in $R_1(\mathrm{gt})$ of $-0.0123$ ($95\,\%$ interval $-0.0147$ to $-0.0098$). The refinement against the converged DFT density gives the same agreement factors as RhoVER (difference in $R_1(\mathrm{gt})$ $-0.00006$; $-0.0002$ to $+0.0001$). In a 20-fold cross-validation, $R_1(\mathrm{gt})$ on the held-out reflections is $0.2248$ for the IAM and $0.2139$ for RhoVER, a difference of $-0.0107$ ($-0.0133$ to $-0.0082$), against $-0.0126$ on the working reflections ($0.2139$ and $0.2013$). The improved fit comes at no cost in model quality: both structures have no steric clashes, $100\,\%$ of residues in the favored Ramachandran region, no non-positive-definite displacement parameters, X--H angles within $2.3^\circ$ RMS of ideal and X--H lengths on their neutron targets, with bond and angle deviations of $0.0407$\,\AA{} and $2.125^\circ$ (RhoVER) and $0.0376$\,\AA{} and $2.078^\circ$ (IAM).

\begin{table}[h!]
  \centering
  \small
  \caption{Olex2 agreement factors for the IAM and RhoVER refinements and for the refinement against the
  converged DFT density ($\omega$B97M-V/def2-TZVPD), each computed with that model's own scattering factors. $\Delta$ is RhoVER minus IAM.}
  \label{tab:6kj1_short_stats}
  \begin{tabular}{lcccc}
    \toprule
    Model & $R_1$(gt) & $R_1$(all) & $wR_2$ & GooF \\
    \midrule
    IAM             & 0.2139 & 0.2350 & 0.4741 & 2.808 \\
    \textbf{RhoVER} & \textbf{0.2015} & \textbf{0.2245} & \textbf{0.4559} & \textbf{2.681} \\
    DFT             & 0.2015 & 0.2244 & 0.4558 & 2.680 \\
    \midrule
    $\Delta$        & $-0.0124$ & $-0.0105$ & $-0.0182$ & $-0.127$ \\
    \bottomrule
  \end{tabular}
\end{table}

RhoVER also leaves the least unmodeled density (Supplementary Table~\ref{tab:6kj1_short_resid}; Supplementary Fig.~\ref{fig:6kj1_metrics}(b)). Counting each connected region of the $mF_\mathrm{o}-DF_\mathrm{c}$ map beyond $\pm3\,\sigma$ once per molecule, RhoVER leaves 74 features against 83 for the IAM and 97 for the deposited model. The maps of this census are calculated with spherical electron scattering factors for every model, so the counts compare the refined coordinates and displacement parameters. The deposited model's excess lies at its hydrogens. $31\,\%$ of its features are nearest a hydrogen, against $19\,\%$ (RhoVER) and $20\,\%$ (IAM), and 14 of its 23 extra features are negative density at a hydrogen. Paired over the same 40 hydrogens, a negative feature lies within $0.8$\,\AA{} of 11 deposited hydrogens and 3 RhoVER hydrogens (exact $p=0.0078$), reflecting the X-ray riding X--H lengths of the deposited model, $0.08$--$0.14$\,\AA{} shorter than the quantum values (RMS deviation $0.103$\,\AA, against $0.014$\,\AA{} for RhoVER).

\begin{table}[h!]
  \centering
  \small
  \caption{Residual features beyond $\pm3\,\sigma$, counted once per molecule.}
  \label{tab:6kj1_short_resid}
  \begin{tabular}{lccccc}
    \toprule
    Model & positive & negative & total & nearest atom H & deepest hole \\
    \midrule
    \textbf{RhoVER} & 24 & 50 & \textbf{74} & 14 (19\,\%) & $-6.58\,\sigma$ \\
    IAM             & 29 & 54 & 83 & 17 (20\,\%) & $-7.37\,\sigma$ \\
    deposited       & 27 & 70 & 97 & 30 (31\,\%) & $-6.20\,\sigma$ \\
    \bottomrule
  \end{tabular}
\end{table}

\begin{table}[h!]
  \centering
  \small
  \caption{Covalent bond critical points at the RhoVER geometry (means per bond type;
  $\rho$ in e\,\AA$^{-3}$, $\nabla^{2}\rho$ in e\,\AA$^{-5}$). QM: $\omega$B97M-V/def2-TZVPD; IAM: superposition of spherical atoms.}
  \label{tab:6kj1_short_bcp}
  \begin{tabular}{lcccccc}
    \toprule
    Bond & $n$ & $\rho$(QM) & $\rho$(IAM) & $\Delta\rho$ & $\nabla^{2}\rho$(QM) & $\nabla^{2}\rho$(IAM) \\
    \midrule
    C--H & 25 & 1.909 & 1.214 & $+0.695$ & $-24.0$ & $-2.1$ \\
    N--H &  8 & 2.149 & 1.490 & $+0.659$ & $-39.0$ & $-10.5$ \\
    O--H &  7 & 2.286 & 1.683 & $+0.604$ & $-54.0$ & $-25.8$ \\
    C--C & 25 & 1.809 & 1.249 & $+0.560$ & $-17.1$ & $+0.4$ \\
    C--O & 12 & 2.216 & 1.863 & $+0.353$ & $-16.4$ & $-4.5$ \\
    C--N & 11 & 1.856 & 1.544 & $+0.312$ & $-18.8$ & $-1.7$ \\
    \bottomrule
  \end{tabular}
\end{table}

\begin{figure}[h!]
  \centering
  \includegraphics[width=\linewidth]{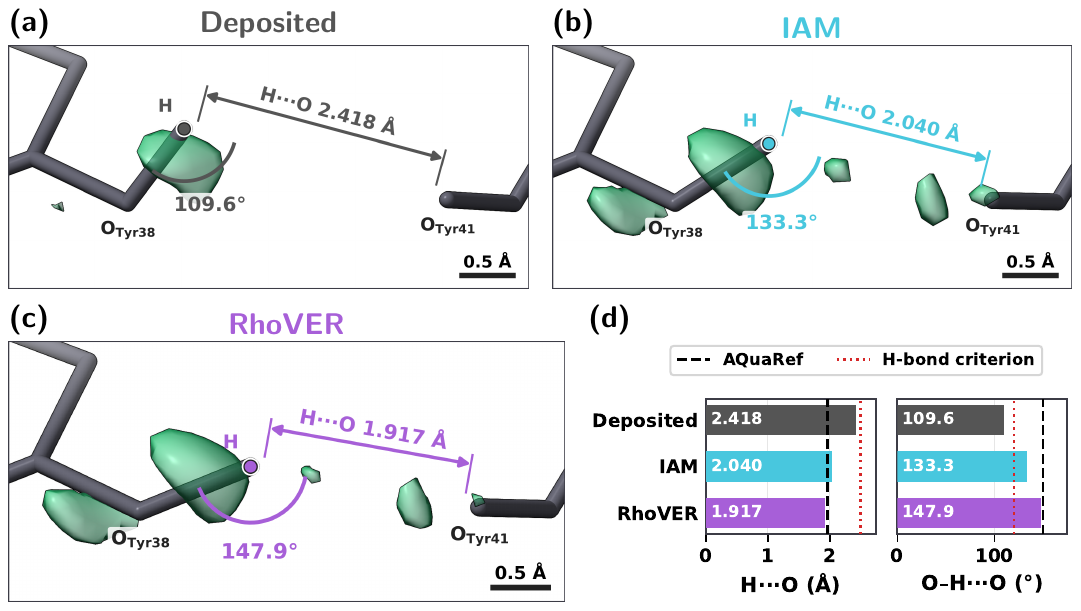}
  \caption{Geometry of the Tyr38\,O--H$\cdots$O$=$C\,Tyr41 hydrogen bond in \textbf{(a)}~the deposited model, \textbf{(b)}~the IAM refinement and \textbf{(c)}~the RhoVER refinement. Each panel shows the same volume, orthographic projection on the mean O--H$\cdots$O plane and scale, drawn over that model's own $mF_\mathrm{o}-DF_\mathrm{c}$ omit map (green, $+3.0\,\sigma$) computed with the Tyr38 hydroxyl hydrogen deleted before phasing. The arrow gives the H$\cdots$O distance and the arc the O--H$\cdots$O angle; both are measured in three dimensions. \textbf{(d)}~H$\cdots$O distance and O--H$\cdots$O angle for the three models, with the AQuaRef values (dashed) and the hydrogen-bond criteria H$\cdots$O $<2.5$\,\AA{} and O--H$\cdots$O $>120^\circ$ (dotted). Only the deposited model fails the angle criterion.}
  \label{fig:6kj1_hbond}
\end{figure}

In the deposited model the Tyr38 hydroxyl proton points away from the Tyr41 backbone carbonyl (C$\varepsilon$1--C$\zeta$--O--H torsion $+41.1^\circ$), giving H$\cdots$O $2.418$\,\AA{} and O--H$\cdots$O $109.6^\circ$, too bent for a hydrogen bond (Supplementary Table~\ref{tab:6kj1_short_hbond}; Supplementary Fig.~\ref{fig:6kj1_hbond}(a)). The converged RhoVER refinement rotates the proton toward the acceptor (torsion $+3.8^\circ$) and forms the hydrogen bond (Supplementary Fig.~\ref{fig:6kj1_hbond}(c)), with H$\cdots$O $1.917$\,\AA, O--H$\cdots$O $147.9^\circ$ and O--H $0.984$\,\AA, within $0.052$\,\AA{} and $2.1^\circ$ of AQuaRef ($1.969$\,\AA, $150.0^\circ$). The IAM also forms the contact but places the proton at $2.040$\,\AA{} and $133.3^\circ$ (Supplementary Fig.~\ref{fig:6kj1_hbond}(b)), $16.7^\circ$ less linear than the reference, and the refinement against the converged DFT density places it at $1.917$\,\AA{} and $148.1^\circ$. The standard uncertainty of the refined proton position, $0.04$--$0.06$\,\AA{} along each axis, corresponds to about $0.05$\,\AA{} in H$\cdots$O and $4^\circ$ in the angle, so the RhoVER and DFT refinements are not distinguished by this geometry, while the IAM proton differs from theirs by $0.12$\,\AA{} and $15^\circ$ (Supplementary Fig.~\ref{fig:6kj1_hbond}(d)). The donor--acceptor distance is essentially the same in all models (O$\cdots$O $2.800$--$2.847$\,\AA), so the heavy-atom framework is fixed by the data and the difference lies in the position of the proton. The unbiased density supports the RhoVER placement. With the Tyr38 proton deleted before phasing and the density read at a common O--H distance of $0.97$\,\AA, the deposited model's own map is $2.0\,\sigma$ higher toward the RhoVER proton direction than toward the one it built, and its density maximum lies $34.5^\circ$ from the built torsion. The electron density at the hydrogen-bond critical point was computed for each refined geometry with DFT ($\omega$B97M-V/def2-TZVPD) and read at the critical point of the contact, located as the minimum of the density along the H$\cdots$O line. The covalent bond critical points of the RhoVER geometry, where this density exceeds that of the spherical-atom model by $0.31$ to $0.70$\,e\,\AA$^{-3}$, are listed by bond type in Supplementary Table~\ref{tab:6kj1_short_bcp}. It is $0.1673$\,e\,\AA$^{-3}$ at the RhoVER geometry and $0.1310$ at the IAM geometry, and $0.1184$\,e\,\AA$^{-3}$ at both geometries for the Ser39 hydroxyl--water hydrogen bond, both contacts show $\nabla^{2}\rho>0$, as expected for closed-shell interactions. This result is specific to the Tyr38 hydroxyl and should not be generalized to the other hydroxyl groups of the peptide.

\begin{table}[h!]
  \centering
  \small
  \setlength{\tabcolsep}{4pt}
  \caption{Tyr38\,O--H$\cdots$O$=$C\,Tyr41 hydrogen bond. The contact is intramolecular in
  every model; $\Delta$ is the deviation from AQuaRef; $\rho_\mathrm{BCP}$ is the DFT
  density ($\omega$B97M-V/def2-TZVPD) at the hydrogen-bond critical point (e\,\AA$^{-3}$).}
  \label{tab:6kj1_short_hbond}
  \begin{tabular}{lcccccccc}
    \toprule
    Model & O--H & H$\cdots$O & O$\cdots$O & O--H$\cdots$O & torsion
      & $\Delta$H$\cdots$O & $\Delta$angle & $\rho_\mathrm{BCP}$ \\
     & (\AA) & (\AA) & (\AA) & ($^\circ$) & ($^\circ$) & (\AA) & ($^\circ$) & \\
    \midrule
    \textbf{RhoVER} & 0.984 & \textbf{1.917} & 2.800 & \textbf{147.9} & $+3.8$  & $-0.052$ & $-2.1$  & 0.1673 \\
    DFT             & 0.983 & 1.917 & 2.800 & 148.1 & $+3.7$  & $-0.052$ & $-1.9$  & 0.1677 \\
    IAM             & 0.982 & 2.040 & 2.807 & 133.3 & $+11.3$ & $+0.071$ & $-16.7$ & 0.1310 \\
    deposited       & 0.858 & 2.418 & 2.824 & 109.6 & $+41.1$ & $+0.449$ & $-40.4$ & --     \\
    AQuaRef         & 0.966 & 1.969 & 2.847 & 150.0 & $-6.9$  & --       & --      & --     \\
    \bottomrule
  \end{tabular}
\end{table}

The single-shot Kohn--Sham energy was used to test the refined position of the Tyr38 hydroxyl proton (Fig.~\ref{fig:refinement}(e),(f)). The proton was rotated about the C$\zeta$--O bond of the RhoVER-refined model through 35 orientations with every other atom fixed, in a 95-atom model containing the capped Tyr38--Tyr41 segment and the part of the neighboring $\beta$-strand that packs against the hydrogen bond. For each orientation the valence electron density was predicted with RhoVER-VE, the Kohn--Sham Hamiltonian was built from that density and diagonalized once, and the energy of the resulting orbitals was taken as the single-shot Kohn--Sham energy, with no self-consistent-field iteration (Methods). The energy has a single deep minimum, in the hydrogen-bonded orientation, at a C$\varepsilon$1--C$\zeta$--O--H torsion of $-0.4^\circ$, where H$\cdots$O is $1.892$\,\AA{} and O--H$\cdots$O is $152^\circ$. The RhoVER-refined proton (torsion $+3.8^\circ$) and the AQuaRef proton ($-6.9^\circ$) lie $4.2^\circ$ and $6.5^\circ$ of torsion from it, on either side, and $0.05$ and $0.13$\,kcal\,mol$^{-1}$ above it. The deposited proton ($+41.1^\circ$) lies $3.1$\,kcal\,mol$^{-1}$ above it. The AQuaRef proton enters the scan through its torsion alone, since its own distance and angle ($1.969$\,\AA, $150.0^\circ$) belong to a model with other heavy-atom positions. The minimum falls inside the range of torsion, about $20^\circ$ wide, in which the omit density is within $0.6\,\sigma$ of its peak (shaded in Fig.~\ref{fig:refinement}(f)). Converged DFT calculations on the same 35 structures give the same minimum and agree with the single-shot energy to within $0.16$\,kcal\,mol$^{-1}$, each measured from its own minimum (open circles in Fig.~\ref{fig:refinement}(f)). Two parts of the environment change the result. Without the neighboring strand (the capped segment alone, 72 atoms) the minimum lies $15^\circ$ from the RhoVER-refined proton, outside the omit range. The hydroxyl proton of Ser42 in the neighboring molecule (Ser42$'$), which is part of the 95-atom model and donates to the Tyr38 oxygen in the deposited and AQuaRef models, is not determined by the refinement. With that proton at its own energy minimum the Tyr38 minimum stays in the hydrogen-bonded orientation, $9.6^\circ$ from the RhoVER-refined proton (H$\cdots$O $1.866$\,\AA, O--H$\cdots$O $158^\circ$), the RhoVER-refined proton lies $0.30$\,kcal\,mol$^{-1}$ above it and the deposited proton $4.3$, and the minimum falls $0.8^\circ$ outside the omit range.

\paragraph{The other hydroxyl protons}
The reported protocol releases the Tyr38 proton alone. To see what the data determine at the other hydroxyl groups, the protons of Ser37, Ser39, Tyr41 and Ser42 were released as well, each with its O--H distance and its C--O--H angle restrained and its torsion free, and every refinement was repeated to convergence. $R_1$ and the Tyr38 geometry of the RhoVER and DFT refinements are unchanged by this ($R_1(\mathrm{gt}) = 0.2016$ and $0.2015$; $0.2078$ for the IAM). The Ser37 and Ser39 protons stay in their hydrogen bonds under every scattering model (Supplementary Table~\ref{tab:6kj1_other_oh}), but Tyr41 and Ser42 protons do not. They refine to H$\cdots$O $2.56$\,\AA{} at $95^\circ$ and $2.46$--$2.52$\,\AA{} at $105$--$109^\circ$, away from the hydrogen bonds of the AQuaRef model ($1.98$\,\AA{} at $153^\circ$ and $2.05$\,\AA{} at $175^\circ$), and the Ser42 proton does so although it starts in the hydrogen-bonded orientation of the deposited model. The three scattering models agree on this, so the positions of these two protons reflect the diffraction data and the restraints and not the density model.

Rotation scans of these protons with the single-shot energy, each in a cluster that contains its hydrogen-bond partners, give a different answer. The Ser42 proton has its minimum in the hydrogen bond to the Tyr38 hydroxyl oxygen of the neighboring molecule, $7$--$9$\,kcal\,mol$^{-1}$ below its refined position, and the Tyr41 and water protons form an ordered hydrogen-bonded chain, about $20$\,kcal\,mol$^{-1}$ per Tyr41--water pair below the refined arrangement, close to the AQuaRef model. Converged DFT gives the same minima. The clusters are isolated and the rotations rigid, so these energy differences are upper bounds. The agreement between refinement and energy found for Tyr38 therefore does not extend to the other hydroxyl protons.

\begin{table}[h!]
  \centering
  \small
  \setlength{\tabcolsep}{4pt}
  \caption{Hydroxyl hydrogen bonds of 6KJ1 with all five hydroxyl protons released: H$\cdots$O distance (\AA) and O--H$\cdots$O angle ($^\circ$) to the nearest acceptor. A prime marks an acceptor in a neighboring molecule. The deposited and AQuaRef models are given for reference.}
  \label{tab:6kj1_other_oh}
  \begin{tabular}{lccccc}
    \toprule
    Donor and acceptor & deposited & AQuaRef & IAM & RhoVER & DFT \\
    \midrule
    Ser37 O$\gamma$--H$\cdots$O$^{\mathrm{XT}}$ Ser42$'$ & 1.886, 147.3 & 1.628, 174.3 & 1.708, 153.3 & 1.761, 146.2 & 1.764, 145.8 \\
    Tyr38 O--H$\cdots$O$=$C Tyr41 & 2.418, 109.6 & 1.969, 150.0 & 1.922, 146.3 & 1.918, 147.9 & 1.917, 148.1 \\
    Ser39 O$\gamma$--H$\cdots$O water & 2.079, 172.8 & 2.073, 159.5 & 2.043, 149.4 & 2.058, 146.7 & 2.058, 146.7 \\
    Tyr41 O--H$\cdots$O water$'$ & 2.683, 92.1 & 1.981, 153.4 & 2.571, 94.5 & 2.556, 95.4 & 2.555, 95.5 \\
    Ser42 O$\gamma$--H$\cdots$O Tyr38$'$ & 2.123, 172.9 & 2.046, 174.5 & 2.522, 105.0 & 2.459, 108.9 & 2.460, 108.9 \\
    \bottomrule
  \end{tabular}
\end{table}

\subsection{Cryo-EM: apoferritin and the three-fold channel site}

\begin{figure}[h!]
  \centering
  \includegraphics[width=\linewidth]{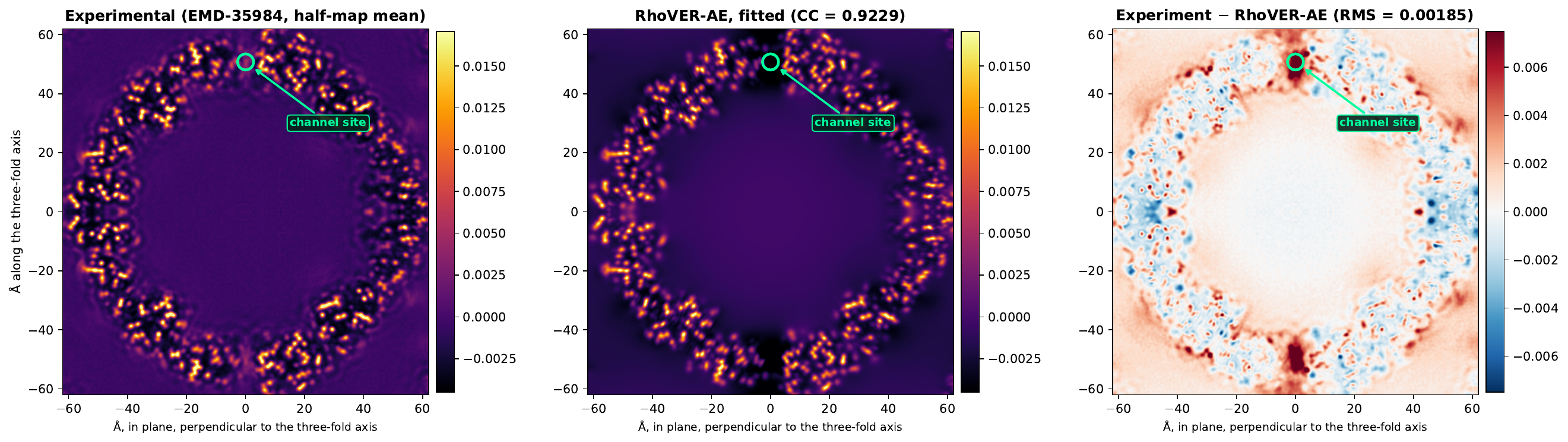}
  \caption{Whole-particle fit of the RhoVER-AE potential. Central section through the apoferritin 24-mer containing a three-fold axis; mean of the two half maps, full band to $1.19$\,\AA. Left: experimental potential (EMD-35984). Center: RhoVER-AE potential with the formal charge imposed, after fitting scale, offset and global $B$ ($\mathrm{CC}=0.9229$ over the particle mask). Right: residual, experiment minus RhoVER-AE (RMS $1.85\times10^{-3}$ in experimental map units). The first two panels share one color scale. The circle marks the three-fold channel site. The IAM potential of the deposited model, fitted in the same way, gives $\mathrm{CC}=0.9307$ and RMS $1.76\times10^{-3}$.}
  \label{fig:cryoem_whole}
\end{figure}

We tested RhoVER-AE on a single-particle cryo-EM map of mouse heavy-chain apoferritin (EMD-35984, PDB~8J5A), reconstructed at $1.19$\,\AA{} with octahedral symmetry~\cite{maki2023measurement}. Because the 24 subunits are symmetry copies, every site-level comparison rests on a single independent measurement, and the shape of a feature on a symmetry axis is imposed. All densities were predicted with RhoVER-AE, used as predicted, and converted to potentials (Methods). Each model potential was fitted to the mean of the two half maps with a scale, an offset and one global $B$ factor over the full band to $1.19$\,\AA. Over the whole particle the IAM correlates better with the map than RhoVER-AE, $0.9307$ against $0.9229$ (Supplementary Fig.~\ref{fig:cryoem_whole}). The largest residuals of the RhoVER-AE fit lie in the three-fold channels, where six carboxylates per channel carry their charge and no counter-ion is modeled. Local analyses used the capped 204-atom cluster around the channel and two IAM references, one with neutral atoms and one with charged Glu134 carboxylates and an ionic cation (ionic IAM).

\begin{figure}[h!]
  \centering
  \includegraphics[width=\linewidth]{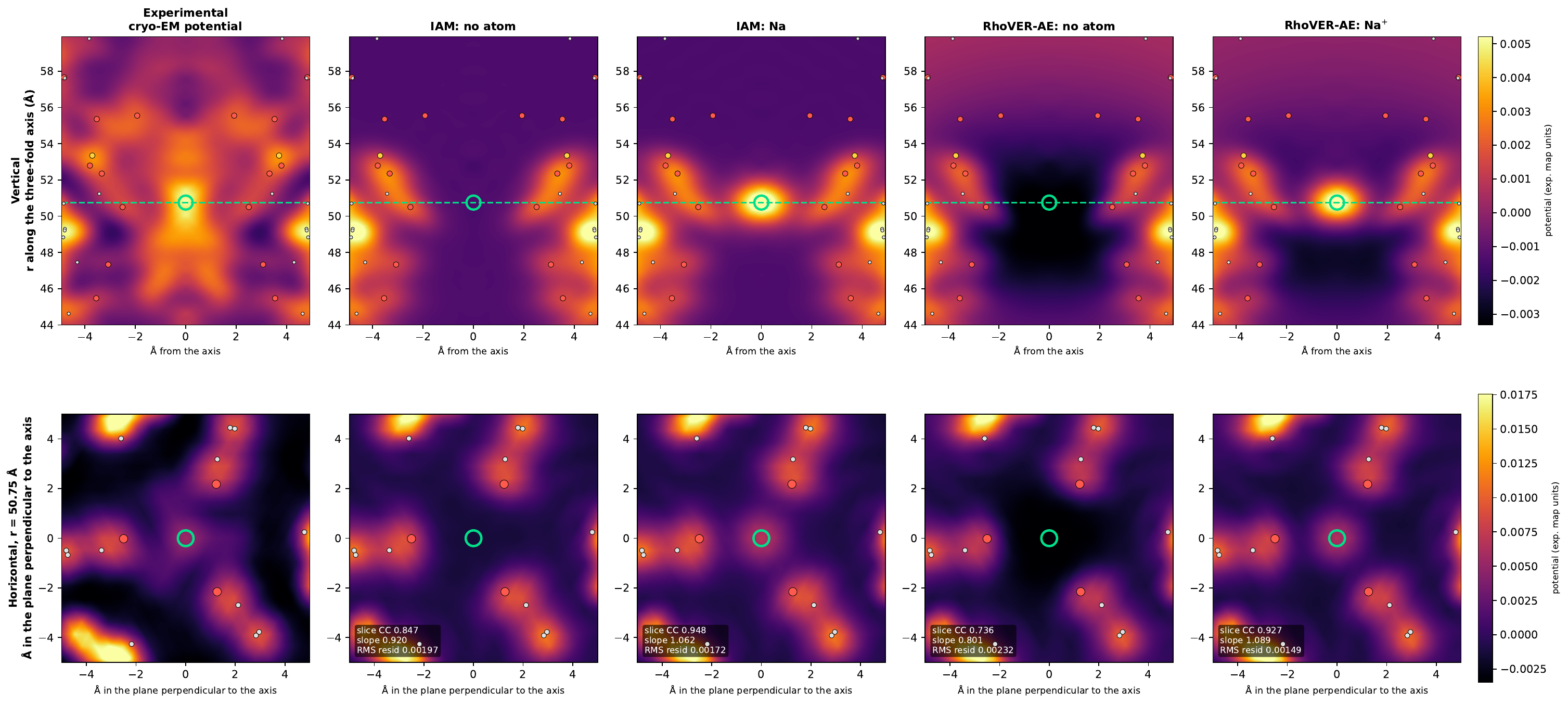}
  \caption{Fitted potential at the channel site (mean of the two half maps, full band, $320^{3}$ grid). Top: vertical sections, averaged over 72 azimuths about the three-fold axis and mirrored about it, for $r=44$--$60$\,\AA. Bottom: horizontal sections through the site plane at $r=50.75$\,\AA. Columns: experimental potential, and the IAM and RhoVER-AE cluster potentials without an atom at the site and with a Na (IAM) or a Na$^{+}$ (RhoVER-AE) there, each fitted to the experimental map, each row shares one color scale. The dashed line and circle mark the site, $2.51$\,\AA{} from the three Glu134 O$\varepsilon$1 atoms. Non-hydrogen atoms of the deposited model are drawn (O red, N blue, S yellow, C light gray), within $5$\,\AA{} of the axis at their distance from it (top), or within $1.6$\,\AA{} of the section plane (bottom). Insets: per-slice correlation, regression slope of experiment on model, and RMS residual over the disc within $5$\,\AA{} of the axis.}
  \label{fig:cryoem_sections}
\end{figure}

\begin{figure}[h!]
  \centering
  \includegraphics[width=\linewidth]{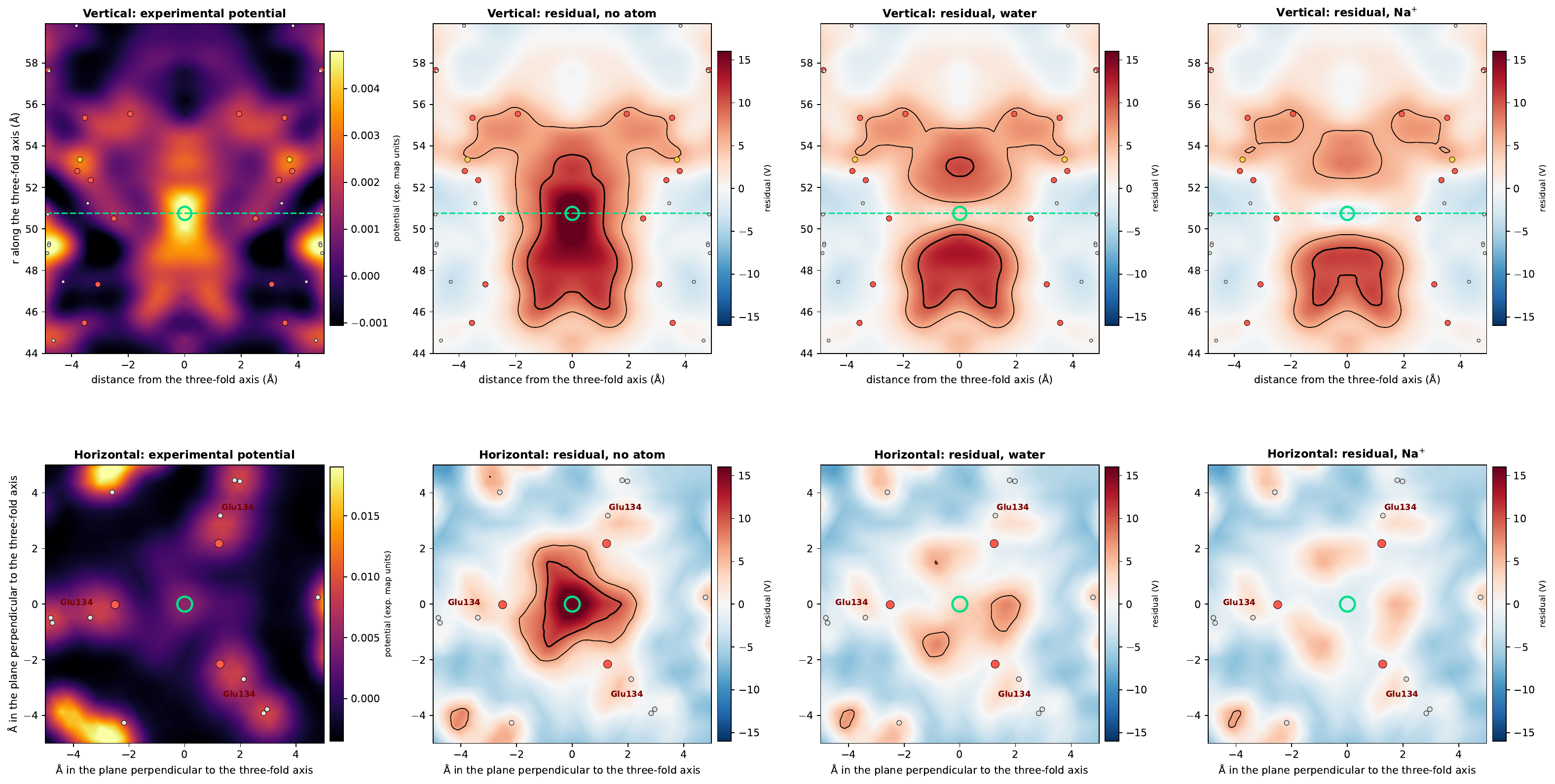}
  \caption{RhoVER-AE residual around the channel site (mean of the two half maps, full band, $320^{3}$ grid). Top: vertical sections, azimuthally averaged as in Supplementary Fig.~\ref{fig:cryoem_sections}. Bottom: horizontal sections through the site plane. Left: experimental potential. Then the residual, experiment minus fitted RhoVER-AE, without an atom at the site, with a water and with a Na$^{+}$ at $r=50.75$\,\AA{} ($2.51$\,\AA{} from the three Glu134 O$\varepsilon$1 atoms). Residuals are in volts on the scale of the fitted model, on a common color scale centered on zero, with contours at $+6$ and $+10$\,V, averaged over the $1.0$-\AA{} sphere at the site they are $+14.5$\,V, $+4.3$\,V and $+0.1$\,V. Atoms as in Supplementary Fig.~\ref{fig:cryoem_sections}.}
  \label{fig:cryoem_resid_sections}
\end{figure}

\begin{figure}[h!]
  \centering
  \includegraphics[width=\linewidth]{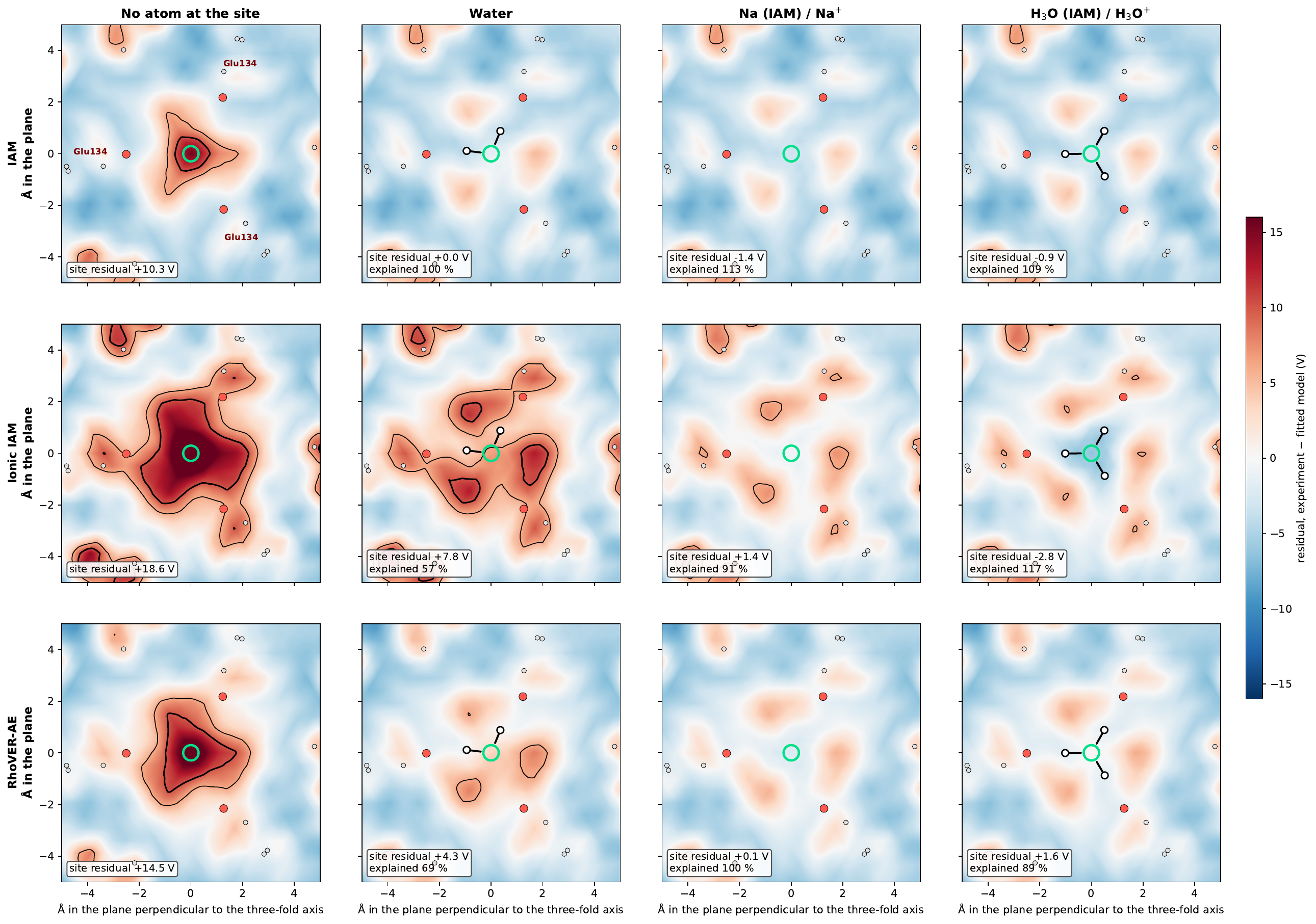}
  \caption{Residual in the plane through the channel site for the three scattering models (mean of the two half maps, full band). Rows: IAM with neutral atoms, ionic IAM (Glu134 carboxylates charged) and RhoVER-AE. Columns: no atom at the site, a water, a Na (neutral in the IAM, Na$^{+}$ in the other two) and a hydronium (a neutral H$_3$O group in the IAM, H$_3$O$^{+}$ in the other two), the added atom $2.51$\,\AA{} from the three Glu134 O$\varepsilon$1 atoms. The small white circles are the hydrogens of the water and of the hydronium. Residuals, experiment minus fitted model, in volts on a common color scale centered on zero, with contours at $+6$ and $+10$\,V. The boxes give the residual averaged over the $1.0$-\AA{} sphere at the site (circle) and the share of the no-atom residual that the added atom removes. Atoms as in Supplementary Fig.~\ref{fig:cryoem_sections}.}
  \label{fig:cryoem_three_models}
\end{figure}

\begin{figure}[h!]
  \centering
  \includegraphics[width=\linewidth]{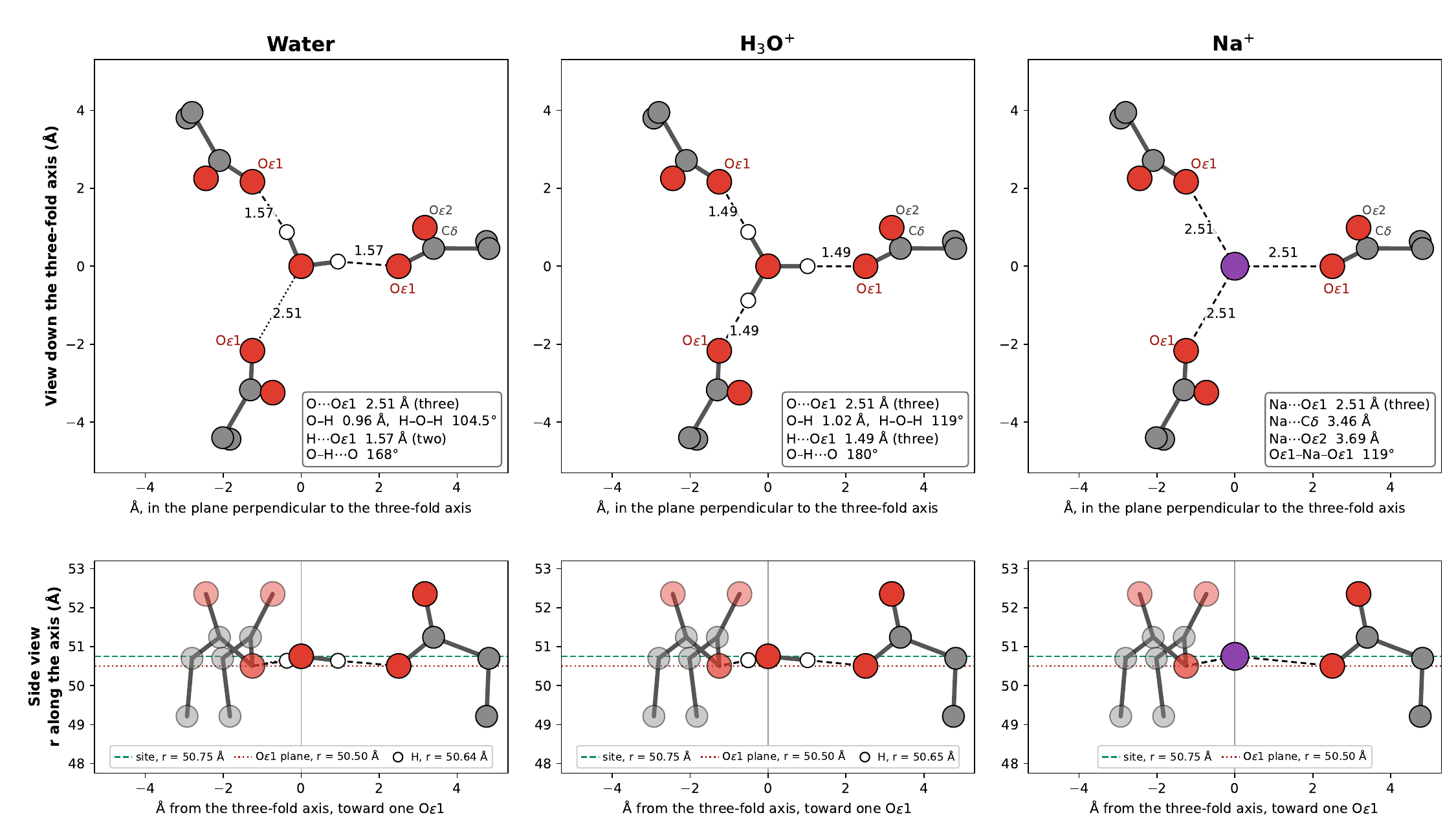}
  \caption{Placement of the water, the hydronium ion and the Na$^{+}$ at the channel site ($r=50.75$\,\AA), as modeled. Top: view down the three-fold axis with the three Glu134 side chains (C gray, O red, H white, Na purple). Bottom: side view, the axis vertical, in the plane through the axis and one O$\varepsilon$1. The two other Glu134 are faded. The oxygen of the water or of the hydronium, or the Na$^{+}$, is $2.51$\,\AA{} from each O$\varepsilon$1 and $0.25$\,\AA{} outboard of their plane. Dashed lines: H$\cdots$O$\varepsilon$1 ($1.57$\,\AA{} for the two hydrogens of the water, $1.49$\,\AA{} for the three of the hydronium) and Na$\cdots$O$\varepsilon$1. The dotted line leads to the O$\varepsilon$1 atom that receives no hydrogen from the water. Distances in \AA.}
  \label{fig:cryoem_site_geometry}
\end{figure}

After the fit, all three models leave a positive residual on the three-fold axis (Supplementary Figs.~\ref{fig:cryoem_sections}, \ref{fig:cryoem_resid_sections} and \ref{fig:cryoem_three_models}). A missing atom raises the experimental potential above the model. We placed an atom at $r=50.75$\,\AA{} from the particle center, the on-axis maximum of the deposited map at full resolution, and modeled it as one water or one Na$^{+}$ with unit occupancy and $B=40$\,\AA$^{2}$, predicting the cluster density again with each (Supplementary Fig.~\ref{fig:cryoem_site_geometry}). The atom is $2.51$\,\AA{} from each of the three Glu134 O$\varepsilon$1 atoms and $0.25$\,\AA{} outboard of the plane those atoms form at $r=50.50$\,\AA. The distance alone does not identify the species. Any atom on the axis is at least $2.50$\,\AA{} from the three O$\varepsilon$1 atoms, which form a ring of that radius, and three oxygens at this distance give a Na$^{+}$ a bond-valence sum of $0.44$, so a Na$^{+}$ would need further ligands that are not in the model.

Supplementary Table~\ref{tab:cryoem_site_metrics} collects the site metrics. The site residual is the mean residual over the voxels within $1.0$\,\AA{} of the site, in volts. Its noise, from half the difference of the two half maps along the axis, is about $0.1$\,V, a lower bound because the half maps share systematic errors. Without an atom, the site residual is $+10.3$\,V (IAM), $+18.6$\,V (ionic IAM) and $+14.5$\,V (RhoVER-AE), $100$--$160$ times the noise, and it is positive in every resolution shell ($+0.9$\,V at $2.5$--$1.19$\,\AA{} for RhoVER-AE, about $11$ times the noise of that shell in all three models). In the two models that carry the carboxylate charge a water removes $57\,\%$ and $69\,\%$ of the residual, and the Na$^{+}$ $91\,\%$ and $100\,\%$. RhoVER-AE with the Na$^{+}$ has the highest correlation of the nine fits ($0.8061$). The IAM with neutral atoms does not separate the two ($100\,\%$ and $113\,\%$). The percentages depend on the radius of the sphere and on the map (deposited map: $78\,\%$ and $110\,\%$ for RhoVER-AE), but the Na$^{+}$ is the closer to complete in every case for the two charged models. The discrimination comes from low resolution, where the potential is most sensitive to charge. With the Na$^{+}$ the RhoVER-AE residual is $+7.5$\,V at $100$--$5$\,\AA{} and $-5.2$\,V at $5$--$2.5$\,\AA, so one ion of unit occupancy is an approximate description.

A hydronium ion at the same position (Supplementary Fig.~\ref{fig:cryoem_site_geometry}), which a symmetry-averaged map cannot tell from a water that shares a proton with one Glu134, removes $117\,\%$ of the residual in the ionic IAM, against $91\,\%$ for the Na$^{+}$. The RhoVER-AE value, $89\,\%$, is not validated against DFT. On a fragment of the site its error is $31\,\%$ of the difference between H$_3$O$^{+}$ and water at the all-electron PBE level, against $22\,\%$ for Na$^{+}$ and water. The map thus calls for a monovalent cation rather than a water at the site, but it does not distinguish a Na$^{+}$ from a hydronium-like species. The Na$^{+}$ is the simplest assignment. The buffer is $20$\,mM HEPES pH~$7.5$ with $300$\,mM NaCl~\cite{maki2023measurement}, and a Na$^{+}$ is modeled at this ring in human apoferritin. Neither assignment is established.

\begin{table}[h!]
  \centering
  \footnotesize
  \setlength{\tabcolsep}{3pt}
  \caption{Site residual and fit correlation at the three-fold channel site ($r=50.75$\,\AA, $2.51$\,\AA{} from the three Glu134 O$\varepsilon$1 atoms; mean of the two half maps, $100$--$1.19$\,\AA, $320^{3}$ grid). Net charge of the cluster potential in e, without an atom at the site. Residual: mean over the $1.0$-\AA{} sphere at the site, in volts; in parentheses, in units of the half-map noise. Removed: share of the no-atom residual removed by a water, by a Na$^{+}$ (a neutral Na in the IAM) or by a H$_3$O$^{+}$ (a neutral H$_3$O group in the IAM). CC: correlation over the cluster mask. $^{\ast}$Not validated against DFT (see text).}
  \label{tab:cryoem_site_metrics}
  \begin{tabular}{lcccccccccccc}
    \toprule
    & & \multicolumn{4}{c}{Residual at the site (V)} & \multicolumn{3}{c}{Removed (\%)} & \multicolumn{4}{c}{CC} \\
    \cmidrule(lr){3-6}\cmidrule(lr){7-9}\cmidrule(lr){10-13}
    Model & Net charge & no atom & water & Na$^{+}$ & H$_3$O$^{+}$ & water & Na$^{+}$ & H$_3$O$^{+}$ & no atom & water & Na$^{+}$ & H$_3$O$^{+}$ \\
    \midrule
    IAM        & $0$     & $+10.3$ (101) & $+0.0$ & $-1.4$ & $-0.9$ & 100 & 113 & 109 & 0.7963 & 0.7992 & 0.7999 & 0.7992 \\
    Ionic IAM  & $-3$    & $+18.6$ (159) & $+7.8$ & $+1.4$ & $-2.8$ & 57 & 91 & 117 & 0.7583 & 0.7651 & 0.7883 & 0.7888 \\
    RhoVER-AE     & $-3.25$ & $+14.5$ (150) & $+4.3$ & $+0.1$ & $+1.6$ & 69 & 100 & 89$^{\ast}$ & 0.7889 & 0.7997 & 0.8061 & 0.8032 \\
    \bottomrule
  \end{tabular}
\end{table}

\begin{figure}[h!]
  \centering
  \includegraphics[width=\linewidth]{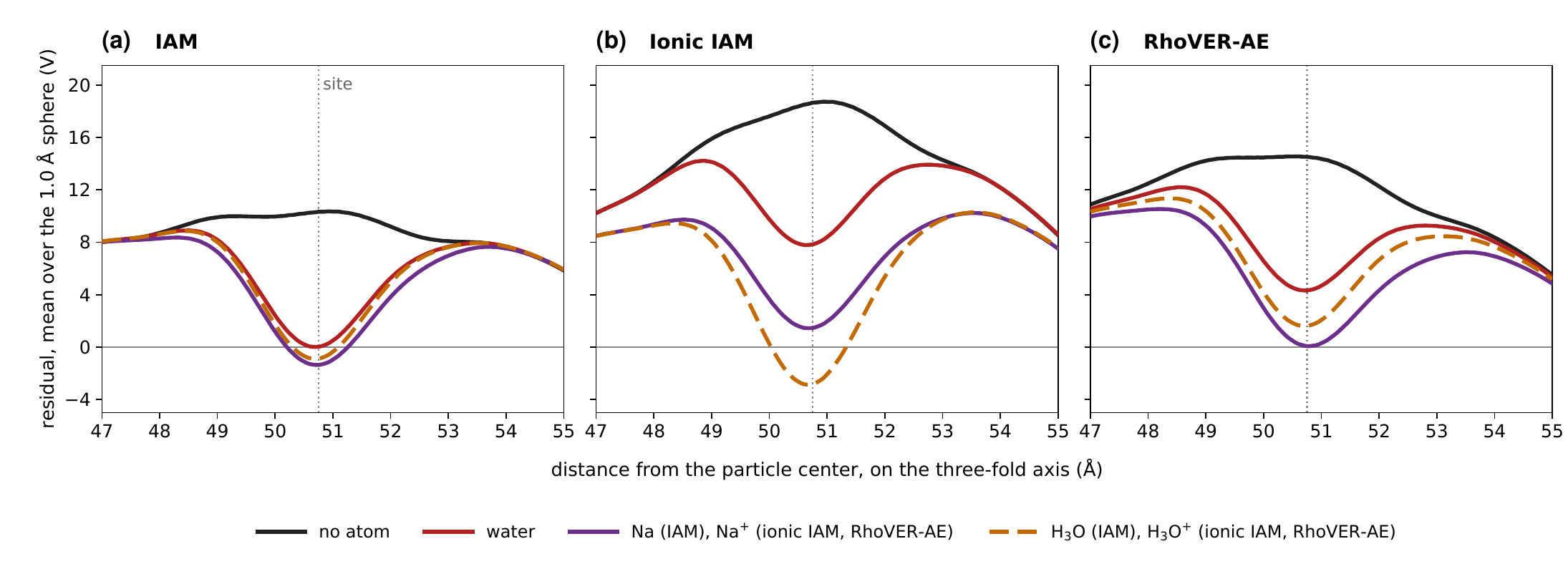}
  \caption{Residual along the three-fold axis for the three scattering models (channel cluster; mean of the two half maps, full band). Mean of the residual, experiment minus fitted model, over the $1.0$-\AA{} sphere, in volts on the scale of the fitted model, against the distance of the sphere from the particle center. \textbf{(a)}~IAM with neutral atoms. \textbf{(b})~Ionic IAM. \textbf{(c)}~RhoVER-AE. Each without an atom at the site and with a water, a Na (neutral in the IAM, Na$^{+}$ in the other two) or a hydronium (a neutral H$_3$O group in the IAM, H$_3$O$^{+}$ in the other two) at $r=50.75$\,\AA{} (dotted line). The added species lowers the residual at the site; on either side of it the residual remains.}
  \label{fig:cryoem_axis_residual}
\end{figure}

\begin{figure}[h!]
  \centering
  \includegraphics[width=\linewidth]{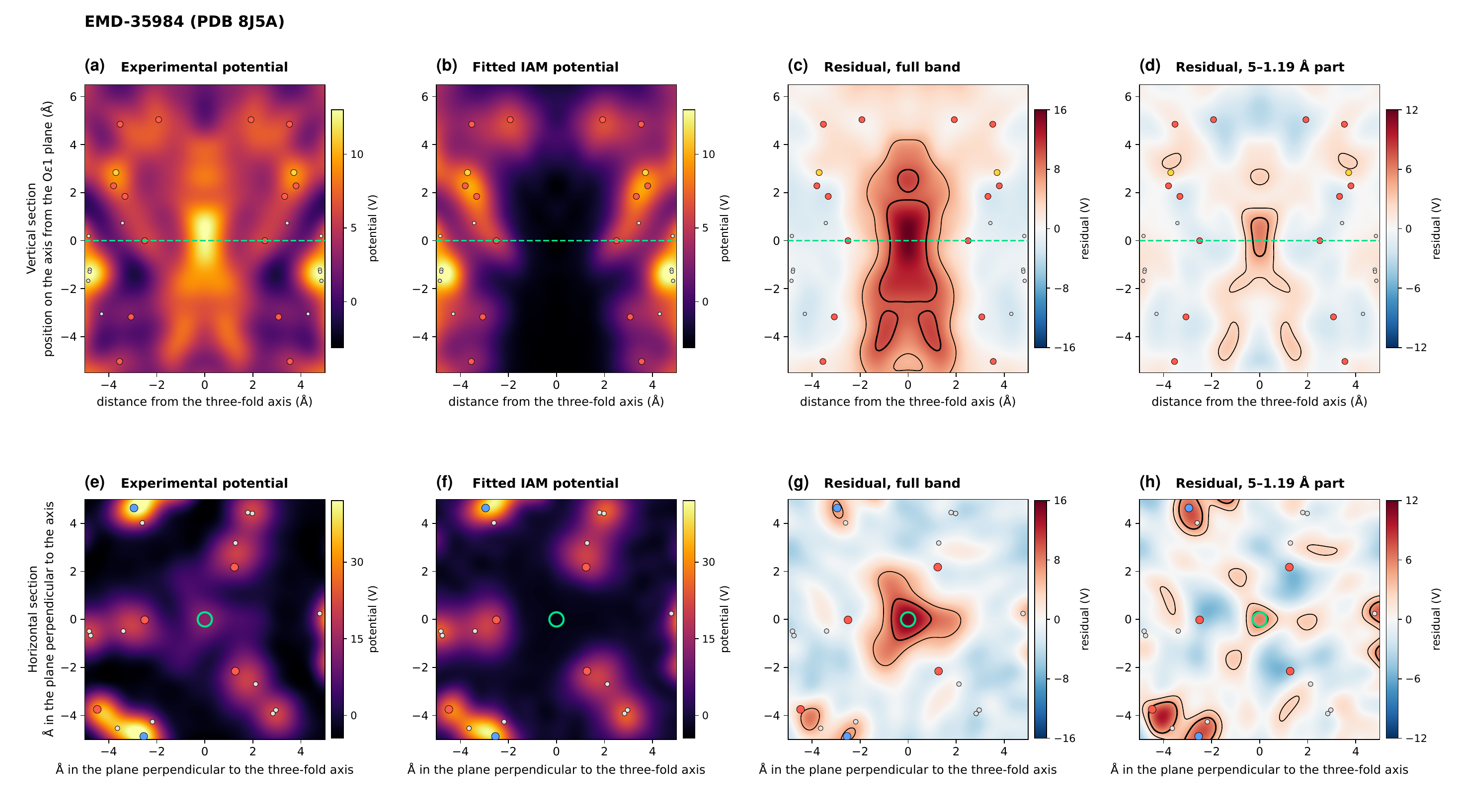}
  \caption{Sections through the channel site of EMD-35984 (PDB~8J5A) with the IAM of the whole particle, Cys130 in its two deposited conformers, and no atom at the site (mean of the two half maps). Top (\textbf{(a)}--\textbf{(d)}): vertical sections, averaged over 72 azimuths about the three-fold axis and mirrored about it, drawn with the same scale on both axes. Positions on the axis are relative to the plane of the three Glu134 O$\varepsilon$1 atoms (dashed line), positive away from the particle center. Bottom (\textbf{(e)}--\textbf{(h)}): horizontal sections through the site, $0.25$\,\AA{} outside that plane (circle: the axis). \textbf{(a)},\,\textbf{(e)}~Experimental potential, in volts on the scale of the fitted model. \textbf{(b)},\,\textbf{(f)}~Fitted IAM potential, on the color scale of the experimental potential. \textbf{(c)},\,\textbf{(g)}~Residual, experiment minus model, over the full band $100$--$1.19$\,\AA, contours at $+6$ and $+10$\,V. \textbf{(d)},\,\textbf{)h)}~The part of the residual carried by the data between $5$ and $1.19$\,\AA, contours at $+2.5$ and $+5$\,V. Non-hydrogen atoms of the deposited model are drawn as in Supplementary Fig.~\ref{fig:cryoem_sections}. In the full band the residual fills the channel. In its $5$--$1.19$\,\AA{} part the feature at the site is longer on the axis than across it, and a weaker maximum lies $2.6$\,\AA{} outside the O$\varepsilon$1 plane. The feature beside the sulfur of the second conformer of Cys130 (yellow) in \textbf{(d)} is a maximum of $14$\,V at no atom of the deposited model, lowered here by the average over azimuths.}
  \label{fig:cryoem_sections_wp}
\end{figure}

A single ion describes the occupant only approximately. With the Na$^{+}$ in place, a residual remains on the axis on both sides of the site (Supplementary Fig.~\ref{fig:cryoem_axis_residual}), near $r=48.5$\,\AA, inside the Glu134 ring ($+10.6$\,V over a $1.0$-\AA{} sphere with the Na$^{+}$), where the model of human apoferritin has its cation, and near $r=53.5$\,\AA{} ($+7.4$\,V). A second occupant inside the ring is not excluded. No model contains the solvent of the channel, and in the full band the whole channel carries a positive residual, $8.2$--$10.0$\,V on and off the axis at $r=47.5$\,\AA{} against $16.0$\,V at the site (IAM of the whole particle; Supplementary Fig.~\ref{fig:cryoem_sections_wp}). The part of the residual carried by the data between $5$ and $1.19$\,\AA, which is free of that background, has a maximum of $6.3$\,V (noise on the axis $0.5$\,V) that is $2.4$\,\AA{} long on the axis and $1.2$\,\AA{} across (full widths at half height) and extends to both sides of the O$\varepsilon$1 plane (Supplementary Fig.~\ref{fig:cryoem_sections_wp}(d)); one ordered atom with $B=40$\,\AA$^{2}$ would be $12.7$\,V (water) to $13.2$\,V (Na) high and $1.7$\,\AA{} wide in every direction.

\subsection{Construction and Preparation of Large-Scale Viral Assemblies}

\paragraph{HK97 capsid--DNA and solvated systems}

An archived, hydrogen-containing, all-atom HK97 capsid--DNA model
served as the starting structure. The assembly comprised 420 capsid
protein subunits (1,804,020 atoms) and two DNA strands containing
39,732 nucleotides each (2,523,065 atoms). Sodium, chloride, and
hydrated magnesium species present in the inherited model were removed
using VMD, while retaining the existing protein and DNA coordinates,
including their hydrogen atoms. The resulting capsid--DNA model
contained 4,327,085 atoms and no retained ions.

A solvated counterpart was prepared in VMD using the Solvate plugin
and CHARMM TIP3P water in a cubic 660-\AA{} simulation domain.
Water molecules occupied both the capsid interior and the surrounding
region. The prepared system contained 7,380,209 water molecules
(22,140,627 water atoms), giving a total of 26,467,712 atoms,
with no ions retained. Solvent coordinates underwent 2,000 steps of
energy minimization in NAMD with all protein and DNA atoms held fixed.

For density prediction, the non-water structure and the relaxed water
component were converted to separate Cartesian element--coordinate
inputs. Coordinates were translated and periodically wrapped into the
simulation domain as required by the archived preparation workflow.
Both components were processed using spatially decomposed RhoVER
inference followed by assembly of the corresponding density grids.
Inference resources are summarized in Supplementary
Table~5.

\paragraph{HIV-1 capsid--nuclear pore complex assemblies}

The HIV-1 capsid structural model was obtained from Gerhard Hummer's
group, whose investigation of capsid passage through the nuclear pore
is reported by Kreysing et al.~\cite{kreysing2025passage}. 
The nuclear pore complex
(NPC) was prepared from the structural assembly associated with
PDB~7R5J. The prepared NPC contained 808 protein chains, organized
into 38 molecular topology types. The NPC and capsid models comprised
9,875,248 and 3,971,553 atoms, respectively. Molecular topologies
were prepared in GROMACS using the AMBER99SB-ILDN protein force field,
with hydrogen coordinates reconstructed during topology generation.
The NPC preparation additionally included automated histidine-protonation
assignments. The capsid was positioned relative to the NPC through
rigid-body principal-axis alignment and centroid registration, yielding
a combined non-water assembly of 13,846,801 atoms. The resulting
structure was placed in a cubic simulation box with an edge length
of 173~nm.

The combined capsid--NPC assembly was explicitly solvated using
GROMACS, with the standard solvent-coordinate placement template
and the TIP3P water topology. Initial solvation introduced
165,561,815 water molecules, corresponding to 496,685,445 water
atoms, and produced a common precursor containing 510,532,246 atoms.
This precursor underwent steepest-descent energy minimization with
particle-mesh Ewald electrostatics, 1.0-nm real-space Coulomb and
van der Waals cutoffs, periodic boundary conditions, and LINCS
constraints involving hydrogen atoms. The calculation terminated
at machine precision after 660 minimization steps, with a potential
energy of $-7.7299476\times10^{9}$~kJ~mol$^{-1}$ and maximum force
of $1.3217295\times10^{6}$~kJ~mol$^{-1}$~nm$^{-1}$. Although energy
minimization was performed, the final maximum force exceeded the
requested convergence threshold of $10^{3}$~kJ~mol$^{-1}$~nm$^{-1}$.
The calculation therefore represents a completed minimization attempt
rather than a force-converged structural relaxation. 

Both final large-scale systems were constructed from this common
post-minimization precursor. For the 510-million-atom configuration,
six atoms associated with the side chain of GLU1111 were removed
during coordinate processing, yielding 510,532,240 atoms, including
496,685,445 water atoms. The resulting structure occupied a cubic
domain with an edge length of 1,730~\AA{}. The billion-atom
configuration was constructed separately from the intact
510,532,246-atom precursor, retaining the six atoms removed from
the smaller configuration. Its simulation box was expanded to
approximately 217.661~nm, and an additional 163,155,918 water
molecules were introduced. The resulting system contained exactly
1,000,000,000 atoms, comprising 13,846,801 non-water atoms and
986,153,199 water atoms, within a cubic domain of approximately
2,176.608~\AA{}. Thus, the difference between the final system
sizes reflects both the additional solvent and the six non-water
atoms retained in the billion-atom configuration.

\begin{table}[h!]
\centering
\footnotesize
\refstepcounter{table}
\label{tab:supp-computational}
\vspace{0.8em}
\renewcommand{\arraystretch}{1.4}
\setlength{\tabcolsep}{4pt}

\begin{tabular}{@{}p{3.3cm}p{2.0cm}p{3.7cm}p{1.5cm}p{2.1cm}p{1.3cm}@{}}
\toprule

System &
Atom count &
Production GPU allocation &
No. of super-chunks &
Wall time &
GPU-hours \\

\midrule

all-atom HK97 &
4,327,085 &
8 NVIDIA H100 GPUs &
32 &
3,077s (51.3 min) &
6.84 \\

\addlinespace[0.6em]

solvated all-atom HK97 &
26,467,712 &
8 NVIDIA H100 GPUs &
32 &
9,286s (2.58 h) &
20.64 \\

\addlinespace[0.6em]

Solvated HIV capsid--NPC &
510,532,240 &
16 H100 GPUs for 252 super-chunks; 8 H100 GPUs for the remaining four &
256 &
126,700s (35.19 h) &
546.54 \\

\addlinespace[0.6em]

1B HIV capsid--NPC &
1,000,000,000 &
16 NVIDIA H100 GPUs &
256 &
213,737s (59.37 h) &
949.94 \\

\bottomrule
\end{tabular}

\caption{All calculations used the same underlying RhoVER inference framework
and globally registered three-dimensional density representation.
Wall time denotes the verified cumulative production time.
GPU-hours account for the number of GPUs used during each production
segment. The 510.53-million-atom calculation used 16 GPUs for 252
of the 256 super-chunks and eight GPUs for the remaining four
super-chunks.}
\label{tab:supp-computational}

\end{table}

The final structures were converted into extended Cartesian
coordinate representations using streaming procedures designed
for exceptionally large molecular datasets. Periodic coordinate
wrapping was applied during conversion. Both structures served as
fixed-coordinate inputs to spatially decomposed RhoVER electron-density
inference. The available preparation records establish the
energy-minimization history of their common precursor but do not
independently establish completed additional minimization after the
final billion-atom solvent expansion or the six-atom modification
of the smaller system. Similarly, no completed positive-duration
molecular-dynamics equilibration or production trajectory was
established for either final configuration. Accordingly, these
structures are described as explicitly solvated computational models
rather than independently validated equilibrium solvent ensembles.


\raggedbottom

\setlength{\floatsep}{12pt plus 2pt minus 2pt}
\setlength{\textfloatsep}{12pt plus 2pt minus 2pt}
\setlength{\intextsep}{12pt plus 2pt minus 2pt}

\makeatletter
\setlength{\@fptop}{0pt}
\setlength{\@fpsep}{15pt}
\setlength{\@fpbot}{0pt plus 1fil}
\makeatother

\subsection{Noncovalent-Interaction Validation}
\label{sec:si_nci}

To complement the noncovalent-interaction (NCI) analysis of the
538-atom HIV-1 capsid--lenacapavir complex presented in the main
text (Fig.~5), we examined the corresponding capped, ligand-free
binding pocket containing 442 atoms
(C$_{127}$H$_{240}$N$_{37}$O$_{37}$S).
The PBE, RhoVER-VE, and promolecular electron-density representations
were evaluated for the same molecular geometry using the NCI
procedure described in Methods. The corresponding NCI fingerprints
are presented in Supplementary Fig.~\ref{fig:si_nci_442}.

The PBE and RhoVER fingerprints exhibit closely corresponding
distributions of the reduced density gradient and signed electron
density, whereas the promolecular approximation produces a
substantially different distribution
(Supplementary Fig.~\ref{fig:si_nci_442}).
The normalized attractive--repulsive balances, $N(A-R)$, are
$-0.615561$ and $-0.613445$ for PBE and RhoVER, respectively,
compared with $-0.181178$ for the promolecular density.
The integrated attractive ($Q_A$), van der Waals-like
($Q_{\mathrm{vdW}}$), and repulsive ($Q_R$) electron populations
show similarly close correspondence between PBE and RhoVER,
as reported in the figure insets. These results extend the
agreement observed for the ligand-bound complex to the ligand-free
pocket, indicating that the correspondence between RhoVER and PBE
NCI features is not restricted to the presence of lenacapavir.

\begin{figure}[H]
    \centering
    \includegraphics[width=\linewidth]
    {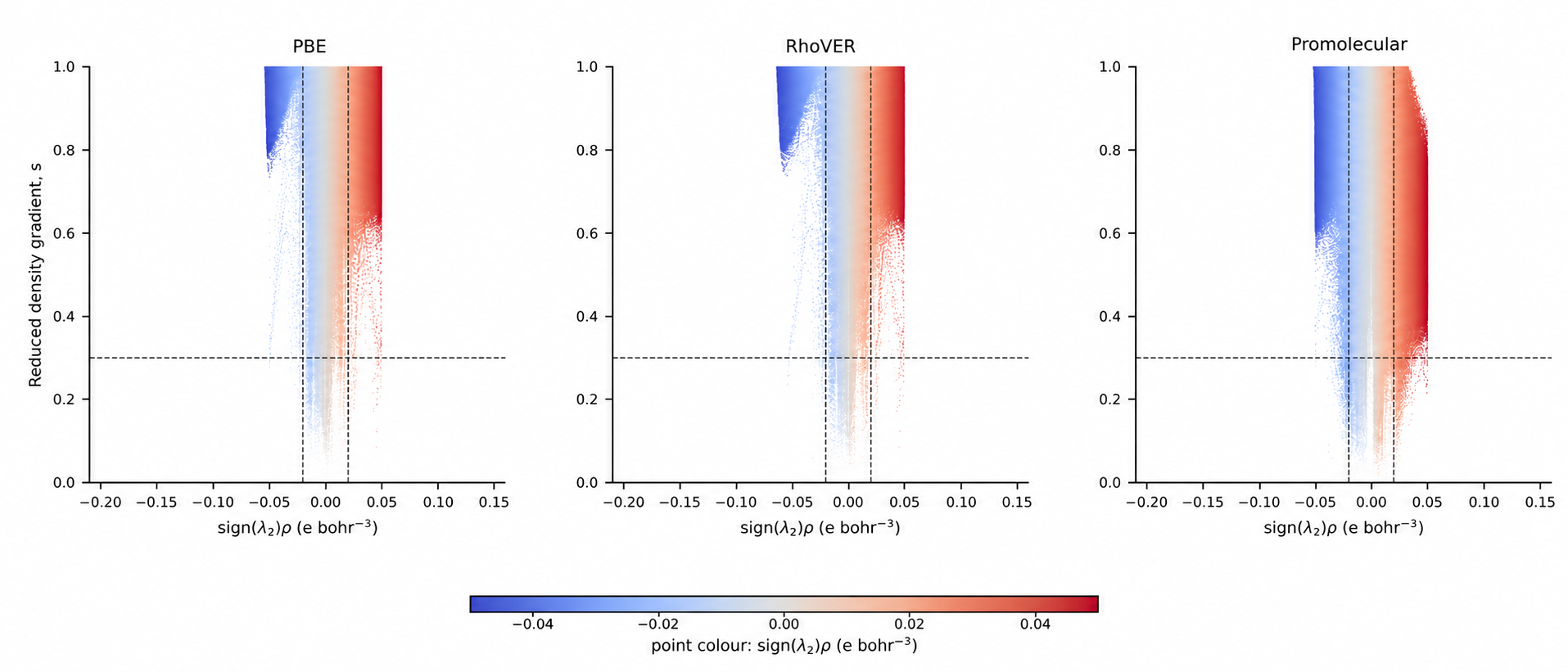}
    \caption{\textbf{NCI fingerprints of the ligand-free HIV-1
    capsid binding pocket.}
    (a) PBE, (b) RhoVER, and (c) promolecular electron densities
    for the 442-atom capped pocket. The reduced density gradient
    is plotted against $\mathrm{sign}(\lambda_2)\rho$, with point
    colors indicating the signed electron density. The insets
    report the integrated attractive ($Q_A$), van der Waals-like
    ($Q_{\mathrm{vdW}}$), and repulsive ($Q_R$) electron populations
    and their normalized attractive--repulsive balance, $N(A-R)$.
    Identical axis limits and color scales are used across the
    three density representations.}
    \label{fig:si_nci_442}
\end{figure}

To evaluate the numerical reliability of the density derivatives
entering the NCI descriptors, fourth-order finite-difference
calculations were performed using small local displacements around
a 0.30~\AA{} Cartesian sampling grid. Comparisons against reference
derivatives yielded relative Hessian root-mean-square (RMS) errors
of $1.6\times10^{-9}$ for PBE and $4.5\times10^{-10}$ for
promolecular densities at a displacement of 0.003~\AA{}.
For RhoVER, a larger displacement of 0.030~\AA{} and
double-precision (FP64) evaluation were employed to reduce
numerical precision and model-cutoff effects, resulting in a
relative Hessian RMS error of $7.1\times10^{-4}$ (0.071\%).
These results establish the accuracy of the local derivative
evaluations under the tested numerical conditions, independently
of the spatial resolution used to sample the NCI fields.

The sensitivity of the integrated NCI descriptors to grid
resolution was further examined for both systems by comparing
reference calculations on a 0.10~\AA{} grid with evaluations on
a coarser 0.30~\AA{} grid using locally computed derivatives.
For PBE, the coarse-grid calculation employed fourth-order local
finite differences, whereas the corresponding RhoVER calculation
used automatic differentiation. The integrated attractive,
van der Waals-like, and repulsive electron populations, together
with their total values and relative changes, are summarized in
Supplementary Table~\ref{tab:si_nci_grid}.

\begin{table}[H]
    \centering
    \small
    \setlength{\tabcolsep}{5pt}
    \renewcommand{\arraystretch}{1.05}

    \begin{tabular}{llrrrr}
        \hline
        Density & Grid / method
        & $Q_A$ & $Q_{\mathrm{vdW}}$
        & $Q_R$ & Total \\
        \hline
        PBE & 0.10~\AA{} reference
        & 9.3235 & 11.3933 & 53.9300 & 74.6468 \\
        & 0.30~\AA{} + local FD
        & 9.3137 & 11.3216 & 53.4554 & 74.0908 \\
        & Change (\%)
        & $-0.105$ & $-0.629$ & $-0.880$ & $-0.745$ \\
        \hline
        RhoVER & 0.10~\AA{} reference
        & 9.4734 & 11.4193 & 54.1465 & 75.0392 \\
        & 0.30~\AA{} + autograd
        & 9.2484 & 11.3511 & 53.8274 & 74.4270 \\
        & Change (\%)
        & $-2.375$ & $-0.597$ & $-0.589$ & $-0.816$ \\
        \hline
    \end{tabular}

    \caption{\textbf{Grid-resolution sensitivity of the integrated
    NCI descriptors for the 538-atom HIV-1 capsid--lenacapavir
    complex.}
    The integrated attractive ($Q_A$), van der Waals-like
    ($Q_{\mathrm{vdW}}$), and repulsive ($Q_R$) electron populations
    and their totals are expressed in electrons. Percentage changes
    are calculated relative to the corresponding 0.10~\AA{}
    reference values. FD denotes finite differences.}
    \label{tab:si_nci_grid}
\end{table}

The total integrated NCI populations vary by less than 1\%
between the two evaluated grid resolutions for both PBE and
RhoVER. The individual van der Waals-like and repulsive
contributions also exhibit variations below 1\%, while the
attractive contribution shows somewhat greater sensitivity
for RhoVER (2.375\%). The corresponding 0.30~\AA{} promolecular
integrals were not available for this comparison. Although these
results do not establish asymptotic grid convergence, they
demonstrate limited resolution sensitivity of the total integrated
descriptors under the evaluated numerical conditions. Together
with the local derivative-validation results, this analysis
provides complementary numerical support for the density-derived
NCI comparisons presented in the main text.

\par


\end{document}